\documentclass[11pt]{article}
\usepackage[T1]{fontenc}
\usepackage{bm}
\usepackage{lmodern,microtype}
\usepackage{braket}
\usepackage[numbers,sort&compress]{natbib}
\usepackage[letterpaper,margin=1.04in,top=.94in,bottom=.96in]{geometry}
\usepackage{amsmath,amssymb,mathtools,booktabs,array}
\usepackage{enumitem,caption}
\usepackage[dvipsnames]{xcolor}
\usepackage[colorlinks=true,linkcolor=MidnightBlue,citecolor=MidnightBlue,urlcolor=MidnightBlue,
  pdftitle={The Landscape of Rational Conformal Field Theories I: Bootstrapping Characters},
  pdfauthor={Yu-Ping Wang, Yu-tin Huang, Sungjay Lee}]{hyperref}
\numberwithin{equation}{section}
\newcommand{\e}{\mathrm{e}}
\newcommand{\Z}{\mathbb Z}
\newcommand{\C}{\mathbb C}
\newcommand{\tr}{\operatorname{Tr}}
\newcommand{\diag}{\operatorname{diag}}

\newcommand{\pd}{\partial}

\newcommand{\Q}{\mathbb Q}
\newcommand{\datum}[2]{$#2$~(\texttt{#1})}
\newcommand{\atlasid}[1]{\texttt{#1}}
\usepackage{tikz}

\newtheorem{thm}{Theorem}[section]
\newtheorem{lem}[thm]{Lemma}

\newtheorem{prop}{Proposition}[section]

\newcommand{\qed}{\newline\phantom{a}\hfill$\blacksquare$}
\renewcommand{\[}{\begin{equation}}
\renewcommand{\]}{\end{equation}}

\newcommand{\papertitle}{The Landscape of Rational Conformal Field Theories I: Bootstrapping Characters}
\newcommand{\paperauthors}{Yu-Ping Wang$^{1}$, Yu-tin Huang$^{2,3,4}$, and Sungjay Lee$^{5}$}
\title{\papertitle}
\author{\paperauthors}
\date{}

\begin{document}

\begin{center}
	{\LARGE\bfseries\papertitle\par}
	\vspace{0.85em}
	{\large\paperauthors\par}
	\vspace{0.65em}
	{\small\itshape
		$^{1}$String Theory Group, National Taiwan University, Taipei 106, Taiwan\\
		$^{2}$Department of Physics and Center for Theoretical Physics, National Taiwan University,\\
		Taipei 10617, Taiwan\\
		$^{3}$Physics Division, National Center for Theoretical Sciences, Taipei 10617, Taiwan\\
		$^{4}$Max Planck-IAS-NTU Center for Particle Physics, Cosmology and Geometry,\\
		Taipei 10617, Taiwan\\
		$^{5}$School of Physics, Korea Institute for Advanced Study, Seoul 02455, Korea\par}
\end{center}

\begin{abstract}
We explore the landscape of unitary two-dimensional rational conformal
field theories by enumerating character vectors at fixed central charge
and modular data. Semidefinite bounds on low-lying degeneracies and the
Riemann--Hilbert reconstruction reduce the spectral bootstrap to a finite
enumeration of integer points. An exact construction from Eisenstein
series gives a finite test of the reconstructed fundamental matrix.
Modular covariance of the second moments of charges further constrains
the current algebra, generalizing Schellekens' relation to theories
with multiple characters. Requiring these moments to be integral
tests whether the states can form representations of the proposed current algebra.
We survey ranks two through twelve for $1<c<24$. Of the $542$ sets of
modular data at $1<c\le8$, $107$ admit no candidate character.
Increasing the central charge by eight yields candidates for all $107$,
with proposed vertex operator algebra (VOA) realizations for $84$.
We complete the enumeration of admissible characters in both
higher windows, $8<c<16$ and $16\le c<24$.
In Part~II~\cite{VOAClassification:2026},
we exclude ten of the $596$ candidates at $1<c\le8$ that pass
the partner tests and construct VOAs for the remaining $586$,
including examples associated with twisted Haagerup--Izumi categories.
Some constructions require additional hypotheses.
Assuming the proposed identifications hold, the catalogue matches
and their tensor products with the holomorphic $(E_8)_1$ theory
together account for at least $6{,}020$ inequivalent character vectors
on at least $581$ of the $613$ modular data at $16\le c<24$.
The catalogue is available at \mbox{\url{https://voawiki.org}}.
\end{abstract}

\tableofcontents
\section{Introduction}
\label{sec:intro}
Two-dimensional rational conformal field theories (RCFTs) are among the most important objects in high-energy, statistical and mathematical physics. Their infinite-dimensional chiral symmetry makes them particularly tractable as quantum field theories, and many exact results are known. They describe a variety of universality classes of critical phenomena, such as those of the Ising and Potts models, and appear as worldsheet theories in string compactifications. At the same time, their rigid structure lends itself to an axiomatic treatment. The chiral algebra of an RCFT is a vertex operator algebra (VOA), and the study of VOAs reveals deep connections between infinite-dimensional Lie algebras, modular forms, sporadic finite simple groups through monstrous moonshine, and the theory of modular tensor categories (MTCs).

The classification of RCFTs has two layers. The modules of a strongly rational VOA form a modular tensor category \cite{Huang:2008}, and their characters form a vector-valued modular function for the representation of $SL(2,\Z)$ determined by the modular data $(S,\Theta)$ and the central charge~\cite{Zhu:1996}. Here $\Theta$ is the diagonal matrix of twists. One may therefore first classify the possible modular data and then ask which VOAs realize a given datum. A natural way to organize this problem is by the rank $N_P$, the number of irreducible modules of the chiral algebra. At fixed rank there are only finitely many modular tensor categories up to equivalence \cite{BruillardEtAl:2013}.

On the categorical side, Ng, Rowell, Wang and Wen reconstructed modular data from representations of $SL(2,\Z)$ up to rank six \cite{NgRowellWangWen2023}, and Ng, Rowell and Wen extended this approach to rank twelve \cite{NgRowellWen2025}. Integral modular data have been classified up to rank thirteen \cite{AlekseyevBrunsPalcouxPetrov2026}, and the categorifiable ones, those that belong to a modular tensor category, up to rank fourteen \cite{DongPalcoux2025}. Modular categories with at most three distinct twists have been classified up to braided equivalence \cite{Schopieray2026}, and exotic modular data have been realized from the centres of near-group categories \cite{YuZhang2026}. There has also been progress in determining the $F$- and $R$-symbols of low-rank multiplicity-free fusion categories \cite{VercleyenSlingerland2026} and in computing them from modular data \cite{BereanDutcher:2026}, although inequivalent categories can share the same modular data \cite{MignardSchauenburg2021}. The Anyon Atlas \cite{AnyonAtlas} has refined the low-rank catalogue and extended the search to higher ranks \cite{LearningAnyonAtlas:2026}. It collects the modular data in exact form, together with their known realizations and condensable algebras.

On the VOA side, complete classifications are available in a few regimes. These include unitary VOAs with $c<1$ \cite{DongLin:2015,KawahigashiLongo:2004}, strongly rational VOAs with $c=1$ \cite{GannonRayhaun:2026,CarpiGaudioGiorgetti:2026}, holomorphic VOAs of central charge $8$ and $16$ \cite{DongMason:holomorphic}, and holomorphic VOAs of central charge $24$ with $V_1\neq0$ \cite{Schellekens:1993,vanEkerenMoellerScheithauer:2020,vanEkerenLamMoellerShimakura:2021,MoellerScheithauer:2023,BetsumiyaLamShimakura:2023}. More generally, the central charge and the representation category together specify the bulk genus of a VOA \cite{MoellerRayhaun:genus,Rayhaun:2023}, a notion due to H\"ohn \cite{Hoehn:2003}. A basic question, raised by the conjecture of Tener and Wang \cite{TenerWang:2016}, is whether every unitary modular tensor category admits a chiral realization at some central charge.

The modular bootstrap approaches the same problem through the characters. The modular linear differential equations (MLDEs) introduced by Mathur, Mukhi and Sen \cite{MathurMukhiSen:1988} played an important role in the classification of unitary RCFTs with two primaries and $c<25$ \cite{Mukhi:2022bte}. The MLDEs and the integrality of the characters have also been used to classify fermionic RCFTs with few characters \cite{Bae:2020xzl,Bae:2021mej,Duan:2022kxr}. 
Cosets of meromorphic theories organize the case of three characters \cite{GaberdielHampapuraMukhi:2016,DasGowdigereMukhi:2022}, and the holomorphic modular bootstrap has been revisited and extended \cite{KaidiLinParraMartinez:2021,GovindarajanSadanandan:2026}. The theory of vector-valued modular functions developed by Bantay and Gannon \cite{BantayGannon:2007,Gannon:2013jua} describes the solutions of the modular constraints for a given datum all at once. More recently, half-indices of three-dimensional theories have been used to construct characters with exotic modular data \cite{GangKimLee:2024}.

Classifying modular data still leaves considerable freedom in the spectrum. The $S$-matrix determines the fusion rules through the Verlinde formula \cite{Verlinde:1988}, and the twists fix the conformal weights modulo integers. One must still determine the lowest weight in each sector, the dimension of its ground-state space and the degeneracies at all higher levels. Even at fixed central charge, a datum can admit several distinct character vectors or none at all. In this paper we ask which character vectors are compatible with modularity, positivity and integrality, and which of them survive the further necessary conditions imposed by the chiral algebra.

Our main observation is that one can address these questions by combining the numerical modular bootstrap \cite{Hellerman:2009bu,Hellerman:2010qd,FriedanKeller:2013,CollierLinYin:2016,Bae:2017kcl} with the Riemann--Hilbert construction of vector-valued modular functions \cite{BantayGannon:2007,Gannon:2013jua,Cheng:2020srs}. For a fixed modular representation, the states of conformal weight $h\leq c/24$ determine the entire character vector. For $c<16$ we bound their degeneracies using positivity of the Virasoro multiplicities at all levels. For $16\le c<24$ the first few coefficients already give finite bounds in every space we study. Modular covariance then determines the rest of the spectrum for each choice of their degeneracies. In this way the search over an infinite collection of multiplicities reduces to a finite enumeration of integer points.

Verifying individual vectors establishes their admissibility. To
establish completeness one must also show that the parametrization
contains every possible vector. We reduce this question to finitely
many identities between the reconstructed fundamental matrix and a
matrix constructed from Eisenstein series. We verified these
identities in all $1{,}120$ character spaces below $c=16$,
including those in which the search found no admissible vector.
For $16\le c<24$ we use the Eisenstein construction directly.

\subsection{Overview}
\label{sec:overview}

Our starting point is the rank-twelve classification of Ng, Rowell and Wen \cite{NgRowellWen2025}, with the additions and exclusions of the Anyon Atlas \cite{AnyonAtlas}. We take the exact $S$-matrices and twists from the Atlas. Restricting to ranks $2\leq N_P\leq12$ and positive quantum dimensions gives $613$ modular data.\footnote{We compared the ancillary files of Ref.~\cite{NgRowellWen2025} (version 2) with the Atlas export \cite{AtlasData:2026}, matching the fusion coefficients and twists under a common relabelling of the sectors. Of the $608$ entries with positive quantum dimensions in the former, $605$ appear in both catalogues. The Atlas adds eight rank-twelve entries with $\mathcal D^2=16$ and excludes one rank-eight and two rank-twelve entries that violate the bound on the third Frobenius--Schur indicator \cite{NgSchauenburg:2007,AnyonAtlas}.} Following the Atlas, we refer to these data as \emph{pseudo-unitary}. Positivity of the quantum dimensions alone does not guarantee the existence of a unitary modular tensor category.

Since the modular data determine the chiral central
charge only modulo eight, a natural question is how
large a central charge is required to realize a given
modular datum. Tensoring with the holomorphic
$(E_8)_1$ theory increases the central charge by eight
while preserving the modular data. Thus, once a
realization exists, realizations at all subsequent
shifts by eight follow automatically. It is less
clear when the first realization occurs or how many
additional character vectors become possible at
each shift.

A \emph{character space} consists of a modular datum and a choice of central charge.
We study $542$ such spaces at $1<c\le8$, $578$ at $8<c<16$ and $613$ at $16\le c<24$.
The $35$ data with $c\equiv0\bmod8$ occur at $c=8$ in the first window and at $c=16$ in the third.
We set aside $c\le1$ in view of the classifications cited above.

\begin{figure}[htbp]
\centering
\begin{tikzpicture}[
  x=1cm,y=1cm,font=\small,align=center,
  panel/.style={rounded corners=2pt,line width=.55pt,inner sep=4pt,
    draw=MidnightBlue!65,fill=MidnightBlue!4},
  route/.style={panel,minimum width=7.6cm,minimum height=1.54cm},
  stage/.style={panel,minimum width=11.8cm,minimum height=1.02cm},
  result/.style={panel,minimum width=7.6cm,minimum height=1.15cm},
  link/.style={draw=MidnightBlue!85!black,line width=.65pt,rounded corners=2pt},
  flow/.style={link,->,>=stealth}]
\tikzset{titlepanel/.style={fill=MidnightBlue,text=white}}
\node[panel,titlepanel,minimum width=13.3cm,
  minimum height=.72cm] (input) at (0,0)
  {\textbf{Part~I\quad$\vert$\quad Bootstrap at fixed modular datum and central charge $c$}};
\node[route] (low) at (-3.98,-1.76)
  {\textbf{$1<c<16$}\\
   Riemann--Hilbert reconstruction of $\Xi$\\
   Exact comparison with Eisenstein series\\
   Certified semidefinite bounds};
\node[route] (high) at (3.98,-1.76)
  {\textbf{$16\le c<24$}\\
   Direct construction of $\Xi$\\
   from Eisenstein series\\
   Bounds from exact linear inequalities};
\draw[link] (input.south) -- (0,-.68);
\foreach \side in {low,high}
  \draw[flow] (0,-.68) -| (\side.north);
\node[stage,minimum height=1.37cm] (adm) at (0,-3.83)
  {Enumerate integer points and form $\chi=\Xi P$\\
   Check integrality and Virasoro positivity at every order\\[2pt]
   \textbf{Admissible characters}};
\foreach \side in {low,high}
  \draw[flow] (\side.south) -- (\side.south |- adm.north);
\node[stage,draw=TealBlue!85!black,fill=TealBlue!6] (cand) at (0,-5.52)
  {Apply current algebra constraints, including charge second moments\\[2pt]
   \textbf{Candidate characters}};
\node[stage,draw=RawSienna!85!black,fill=RawSienna!6] (viable) at (0,-7.04)
  {Apply gluing and commutant tests where applicable\\[2pt]
   \textbf{Viable candidates}};
\draw[flow] (adm) -- (cand);
\draw[flow] (cand) -- (viable);
\node[result,draw=ForestGreen!60!black,fill=ForestGreen!6] (second)
  at (-3.98,-8.85)
  {\textbf{Part~II}\quad $1<c\le8$\\[2pt]
   VOA identification or exclusion};
\node[result] (first) at (3.98,-8.85)
  {\textbf{Part~I}\quad $8<c<24$\\[2pt]
   Comparison with the VOA catalogue};
\draw[link] (viable.south) -- (0,-7.91);
\foreach \side in {second,first}
  \draw[flow] (0,-7.91) -| (\side.north);
\end{tikzpicture}
\caption{Part~I enumerates the admissible characters for $1<c<24$
and applies the current algebra and partner tests to obtain the viable
candidates. For $1<c\le8$, Part~II~\cite{VOAClassification:2026}
identifies VOAs for $586$ viable candidates, subject in some cases to additional hypotheses, and excludes the other $10$.
For $8<c<24$, Part~I reports the catalogue matches and
derives lower bounds by tensoring with $(E_8)_1$.}
\label{fig:bootstrap}
\end{figure}
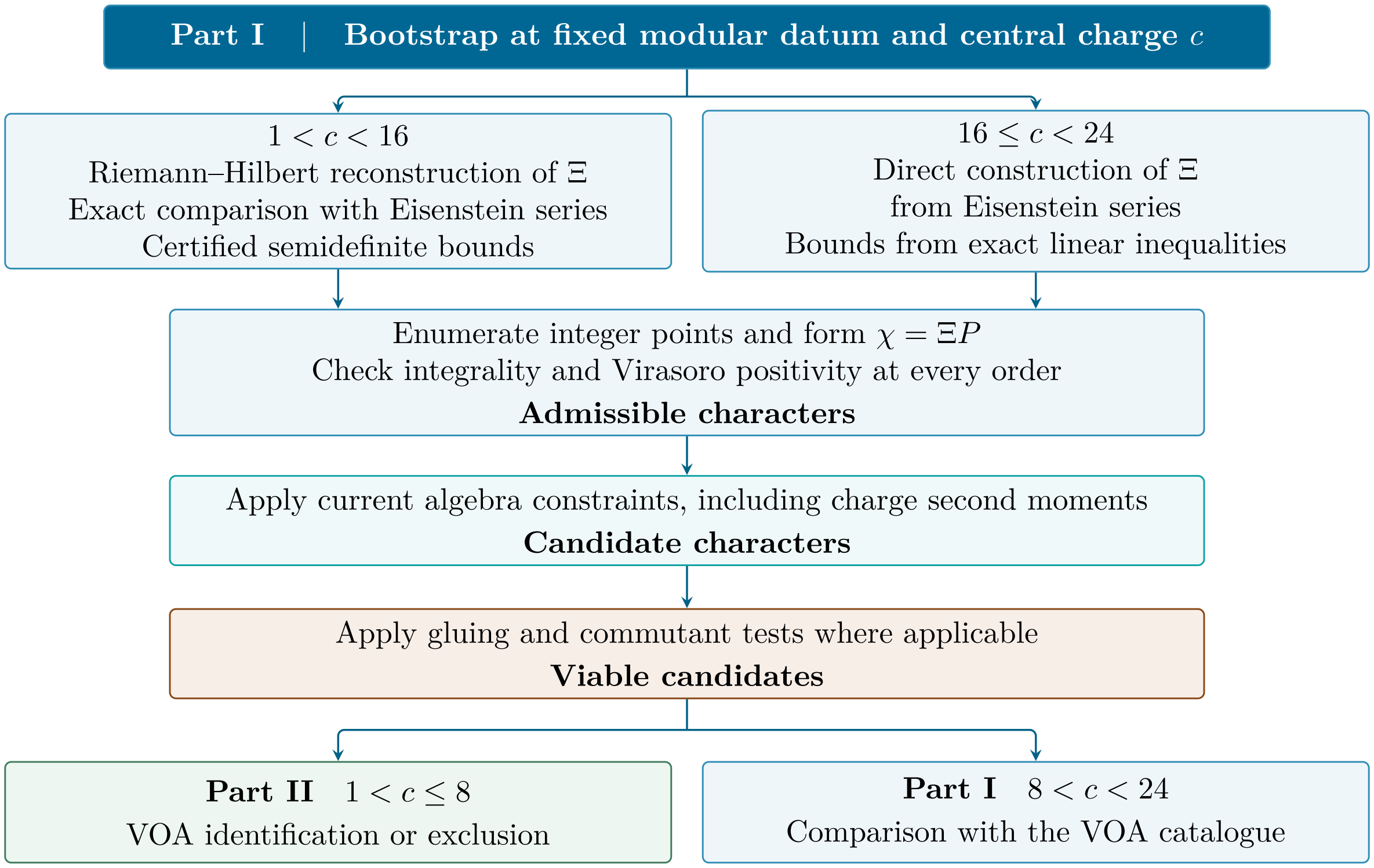

The first question is which characters are consistent with the modular data.
For $c<24$ the \emph{principal part} of a character vector, comprising the nonpositive powers of $q$, can receive contributions only from ground states.
We write $\chi=\Xi P(x)$, where $\Xi$ is a fundamental matrix of vector-valued modular functions and $x$ consists of integer coefficients in the principal part.
Once we fix the vacuum normalization, all state counts are affine functions of $x$.
Figure~\ref{fig:bootstrap} shows how we construct $\Xi$ and bound $x$ in the two ranges of central charge.

We next ask which characters can arise from a chiral algebra.
The modular transformation of the second moments of charges~\cite{KrauelMason:2015,KrauelMiyamoto:2015} gives a constraint on current algebras that generalizes Schellekens' relation~\cite{Schellekens:1993} to several characters.
For each simple factor, the same weight-two modular form must give
integral indices in all modules. This links the representation content
of different sectors, even when their state counts separately allow
the proposed algebra.
Table~\ref{tab:terminology} distinguishes the tests intrinsic to a character vector from comparisons with known theories.
Table~\ref{tab:overview-totals} gives the results in each window.

\begin{table}[!htbp]
\centering\small
\renewcommand{\arraystretch}{1.15}
\setlength{\tabcolsep}{4pt}
\begin{tabular}{@{}p{.145\linewidth}p{.555\linewidth}p{.24\linewidth}@{}}
\toprule
Term & Criterion & Counting convention \\
\midrule
Admissible & The modular vector has a unique vacuum, non-negative integer state counts and non-negative integer Virasoro multiplicities at every order. & Individual vectors \\
Candidate & An admissible vector passes the current-algebra, weight-two and integer-index tests, as well as the applicable bounds on currents. & One per orbit \\
Viable & A candidate passes all applicable gluing and commutant tests. & One per orbit \\
Matched & The catalogue associates a VOA construction with the orbit, subject to the qualifications in Section~\ref{sec:partner-comparison}. & One per orbit \\
Unmatched & The catalogue lists no match for this viable orbit and Part~II~\cite{VOAClassification:2026} has not excluded it. & One per orbit \\
\bottomrule
\end{tabular}
\caption{Terminology used in the survey. An orbit consists of vectors related by permutations of the modules preserving $S$ and the twists. More than one VOA can realize the same vector.}
\label{tab:terminology}
\end{table}

\begin{table}[!htbp]
\centering\small
\renewcommand{\arraystretch}{1.15}
\setlength{\tabcolsep}{5pt}
\begin{tabular}{@{}lrrrr@{}}
\toprule
Central charge & Character spaces & Admissible vectors & Candidate orbits & Viable orbits \\
\midrule
$1<c\le8$ & 542 & 971 & 597 & 596 \\
$8<c<16$ & 578 & 1,090,897 & 6,863 & 5,582 \\
$16\le c<24$ & 613 & 87,968,840,637,098,027 & 22,475,435,821 & 22,262,058,151 \\
\bottomrule
\end{tabular}
\caption{Survey of ranks two through twelve. Table~\ref{tab:statistics} gives the breakdown by central charge.}
\label{tab:overview-totals}
\end{table}

When we infer a categorical pairing from the matrices, we assume that the modular datum determines the category.
Some VOA constructions require additional hypotheses, as detailed in Section~\ref{sec:survey} and in Part~II~\cite{VOAClassification:2026}.
These assumptions do not enter the enumeration of admissible vectors or the intrinsic tests for candidates.

The rank-six example of Section~\ref{sec:rank6} illustrates how the number of candidates can grow with $c$. At $c=58/13$ we find a unique character vector. Raising the central charge by eight brings the weight $6/13$ below the threshold $c/24$, so that its multiplicity now enters the principal part. At $c=162/13$ there are $28$ admissible characters. The tests from the currents leave five candidates, and all five are viable. One of them is obtained by tensoring the original theory with $(E_8)_1$.

Of the $542$ modular data studied at $1<c\leq8$,
$107$ admit no candidate character. After increasing
the central charge by eight, all $107$ admit viable
candidates. For $84$ of them the catalogue gives VOA
constructions at the shifted central charge, subject to the
qualifications in Section~\ref{sec:partner-comparison}. For the
other $23$ the catalogue records no match at that charge.

More generally, every one of the $578$ modular data
at $8<c<16$ admits a viable candidate. The same
holds for the $35$ modular data at $c=16$.
Of the $6{,}863$ candidates at $8<c<16$,
$5{,}582$ are viable. The catalogue records matches for $2{,}280$
of these orbits on $546$ of the $578$ modular data.

The number of candidates grows rapidly as more sectors contribute to the principal part and the bounds on their degeneracies widen.
For $16\le c<24$ we complete the enumeration on all $613$ modular data (Table~\ref{tab:overview-totals}). Including the rank-two classification of Mukhi and Rayhaun~\cite{Mukhi:2022bte}, the catalogue records $5{,}876$ matches on $437$ modular data.
Assuming the proposed identifications hold, tensoring the
theories at $8\le c<16$ with $(E_8)_1$ adds at least $144$ data
to this coverage. Together the two sources give at least $6{,}020$
orbits on at least $581$ data (Table~\ref{tab:window-matches}).

The rank cutoff reflects the scope of our survey. The same method
applies to higher-rank data, such as those in~\cite{LearningAnyonAtlas:2026},
when the fundamental matrix and the bounds on the principal coordinates
can be certified.

In Part~II~\cite{VOAClassification:2026} we study the realization of the viable candidates for $1<c\leq8$. We derive further exclusions using commutants and higher moments of charges, which remove ten of the $596$ viable candidates. For the other $586$ we give new constructions or identify VOAs in the literature, subject in some cases to hypotheses stated there. An existence proof need not establish uniqueness. For the candidate that belongs to the Drinfeld centre of the Haagerup category, two different VOAs are known (Section~\ref{sec:haagerup}). The $586$ include two theories at $c=8$ with the same modular data, associated with the centre of a twisted Haagerup--Izumi category, but with nine and twenty-two currents, respectively. We outline their construction in Section~\ref{sec:haagerup}.

Among the candidates without spin-one currents, a particularly intriguing example occurs at $c=5$.
The VOA constructed in Part~II~\cite{VOAClassification:2026} is generated by fifteen Ising vectors.
Its weight-two states form the twenty-dimensional Majorana algebra of $\mathrm{Alt}_5$ that also occurs in the Monster (Section~\ref{sec:currentless}).

Section~\ref{sec:review} reviews RCFT characters and modular data and develops the semidefinite programs, the gluing principle, the Riemann--Hilbert completion and the exclusion tests. We also give an exact construction of the fundamental matrix from Eisenstein series and describe conditions under which integrality and positivity at every order reduce to finite checks. Section~\ref{sec:results} reports the survey rank by rank, discusses the growth of the number of characters at large central charge, works out three examples in detail, and outlines the constructions for the Haagerup family. Section~\ref{sec:currentless} lists the viable candidates at $c\le8$ without currents and describes an exotic one at $c=5$. Section~\ref{sec:code} describes the code and the website that accompany this paper. The appendices give the details of the
semidefinite programs for real and complex modular
data (Appendix~\ref{appendix:2}), the modular linear
differential equations (Appendix~\ref{app:mlde}),
and the Riemann--Hilbert reconstruction and its
exact verification (Appendix~\ref{sec:algorithm}).
Appendix~\ref{app:highlevels} derives the bound on Virasoro multiplicities at high levels, and Appendix~\ref{app:integrality} proves the finite integrality test.

\paragraph{Note added}
Concurrent work by Ning Su on RCFT bootstrap has some overlap with the content of this paper~\cite{Ning}.

\section{Review and methods}
\label{sec:review}
\subsection{Rational conformal field theories}
\label{sec:review-rcft}
We study the chiral algebra $V$ of a unitary rational CFT. Its
$N_P$ irreducible modules $\mathcal H_i$ label the primary sectors,
with $\mathcal H_0=V$ the vacuum module. We call $N_P$ the rank.
The lowest eigenvalue of $L_0$ on $\mathcal H_i$ is $h_i^{\mathrm{phys}}$, with
$h_0^{\mathrm{phys}}=0$ and $h_i^{\mathrm{phys}}>0$ for $i\ne0$. The Virasoro algebra generated
by the stress tensor acts on each module with central charge $c$.

For a torus with $\operatorname{Im}\tau>0$, set $q=\e^{2\pi i\tau}$.
The decomposition into left and right modules with multiplicities
$Z_{ij}\in\Z_{\ge0}$ gives
\begin{equation}
	Z(\tau,\bar\tau)=\sum_{i,j=0}^{N_P-1}Z_{ij}\,\chi_i(\tau)\,\bar\chi_j(\bar\tau),\qquad \chi_i(\tau)=\tr_{{\cal H}_i}q^{L_0-c/24},
\end{equation}
with $\bar\chi_j$ the analogous trace over $\overline{\cal H}_j$. The function $\chi_i$ is the \emph{character} of the module ${\cal H}_i$. To index the coefficients before this weight is known, choose $h_0=0$ and, for $i\ne0$, the representative $0<h_i\le1$ of $h_i^{\mathrm{phys}}$ modulo one.
With this convention the character has the expansion
\begin{equation}
	\chi_i(\tau)=q^{h_i-c/24}\sum_{n\ge0}a_{i,n}\,q^n,
	\label{eq:q}
\end{equation}

where $a_{i,n}$ counts states of weight $h_i+n$, which we call level $n$.
The level-zero coefficient $a_{i,0}$ can vanish.
If $n_i^{(0)}=\min\{n\ge0:a_{i,n}>0\}$, then
\begin{equation*}
 h_i^{\mathrm{phys}}=h_i+n_i^{(0)},\qquad
 \dim {\cal H}_i^{\mathrm{ground}}=a_{i,n_i^{(0)}}.
\end{equation*}
All state counts are non-negative integers, and the unique vacuum has $a_{0,0}=1$.

The modular group is generated by $\tau\mapsto\tau+1$ (the $T$ transformation) and $\tau\mapsto-1/\tau$ (the $S$ transformation). The characters transform as follows.
\begin{equation}
	\chi_i(\tau+1)=\sum_{j=0}^{N_P-1}T_{ij}\chi_j(\tau),\qquad \chi_i\Big(-\frac1\tau\Big)=\sum_{j=0}^{N_P-1}S_{ij}\chi_j(\tau).
	\label{eq:mod}
\end{equation}
For a modular invariant pairing of the same left and right chiral algebras we require $S^\dagger ZS=Z$ and $T^\dagger ZT=Z$, where $Z$ also denotes the matrix $(Z_{ij})$. The matrices $S$ and $T$ generate a representation of $SL(2,\Z)$.

A vector of functions $(\chi_0,\dots,\chi_{N_P-1})$ that is holomorphic on the upper half-plane $\mathbb H$ and transforms as in~\eqref{eq:mod} is a vector-valued modular form of weight zero, or vector-valued modular function\footnote{Strictly speaking, characters are \emph{weakly} holomorphic vector-valued modular functions: they may have poles at the cusp $\tau\to i\infty$, from the negative powers of $q$ in~\eqref{eq:q}.}. Classifying the vector-valued modular functions with non-negative integer coefficients is therefore a first step in classifying RCFTs, and it is the step this paper addresses. The next subsection states the conditions on such a vector precisely.

\subsection{Modular data}
\label{sec:review-data}
We now state the same structure in the language of vertex operator algebras, which fixes our conventions. Let $V$ be a unitary, strongly rational VOA of CFT type, with unitary simple modules ${\cal H}_i$, $i=0,\dots,N_P-1$, and ${\cal H}_0=V$. Its characters~\eqref{eq:q} transform as in~\eqref{eq:mod} \cite{Zhu:1996}, with
\begin{equation}
  \Theta_{ij}=\delta_{ij}\,\e^{2\pi i h_i^{\mathrm{phys}}}
  =\delta_{ij}\,\e^{2\pi i h_i},\qquad
  T\equiv T_{\mathrm{char}}=\e^{-2\pi i c/24}\Theta,
	\label{eq:T}
\end{equation}
where $\Theta$ records the twists and $T$ acts on the characters.
The twist fixes $h_i$ but leaves the integer lift $n_i^{(0)}$ undetermined.
A nonvacuum module with trivial twist has lowest allowed weight $h_i=1$, since only the vacuum can have weight zero. In the physical normalization $S$ is symmetric and unitary with $S_{0i}>0$, and $S^2=(ST)^3=C$, where $C_{ij}=\delta_{i,\bar j}$ is the charge conjugation and $\bar j$ labels the module conjugate to ${\cal H}_j$. The quantum dimensions $d_i$, the total quantum dimension $\mathcal D$ and the fusion coefficients are \cite{Verlinde:1988}
\begin{equation}
	d_i=\frac{S_{0i}}{S_{00}},\qquad
	\mathcal D^2=\sum_id_i^2=\frac{1}{S_{00}^2},\qquad
	N_{ij}{}^k=\sum_l\frac{S_{il}S_{jl}\overline{S_{kl}}}{S_{0l}}\ \in\Z_{\geq0}.
	\label{eq:verlinde}
\end{equation}
We use $(S,\Theta)$ for the \emph{modular datum}.
The Gauss sum $\mathcal D^{-1}\sum_i d_i^2\Theta_{ii}=\e^{2\pi i c/8}$ fixes $c$ modulo eight.
Under $c\mapsto c+8$ the datum stays fixed while the character matrix $T$ acquires the phase $\e^{-2\pi i/3}$. Indeed, tensoring with the lattice VOA $V_{E_8}$ of the root lattice of $E_8$, also written $(E_8)_1$, raises $c$ by eight and multiplies every character by its single character $j(\tau)^{1/3}$, where $j(\tau)=q^{-1}+744+196884\,q+\dots$ is the modular invariant. A datum is therefore realized, if at all, on a ladder of central charges $c,c+8,c+16,\dots$, and we treat each datum at the central charge of its ladder in each of the windows $(1,8]$, $(8,16)$ and $[16,24)$ whenever such a charge exists.

The categorical input to our survey is the classification of modular data up to rank twelve by Ng, Rowell and Wen \cite{NgRowellWen2025}, which extends the rank-six analysis of Ng, Rowell, Wang and Wen \cite{NgRowellWangWen2023}. We take the matrices $S$ and the twists in exact form from the records of the Anyon Atlas \cite{AnyonAtlas}, whose identifiers have the form \texttt{B}$rr$\texttt{-}$nnnnn$ with $rr$ the rank. We refer to a datum by its name in the Atlas, when it has one, followed by its identifier, as in \datum{B05-00011}{\mathrm{PSp}(24)_1}. The names are those of Chern--Simons theories or products that realize the datum, and are quoted verbatim; a bar denotes the complex conjugate datum. For each datum and central charge, the character bootstrap asks which integer lifts $n_i^{(0)}$ and which non-negative integer coefficients in~\eqref{eq:q} are compatible with these matrices.

The number of independent characters can be smaller than $N_P$. The element $-I\in SL(2,\Z)$ fixes $\tau$ and acts by $S^2=C$, so every character vector satisfies $C\chi=\chi$: conjugate modules have equal characters. Write $N_P=N_r+2N_c$, with $N_r$ self-conjugate modules (the vacuum among them) and $N_c$ conjugate pairs. We order the modules as follows: the vacuum, the other self-conjugate modules by increasing $h$, one representative of each pair by increasing $h$, and then the conjugates of the representatives in the same order. The characters are determined by the first $d=N_r+N_c$ of them, the \emph{reduced rows}, on which $S$ acts through the real matrix
\begin{equation}
	S'_{jk}=\sum_{l\in\{k,\bar k\}}S_{jl},\qquad S'^2=1,
	\label{eq:reduction}
\end{equation}
that is $S'_{jk}=S_{jk}$ for a self-conjugate $k$ and $S'_{jk}=2\operatorname{Re}S_{jk}$ for a pair representative $k$. Its symmetric form
\begin{equation}
	S_{\rm red}=WS'W^{-1},\qquad W=\diag(\mu_0,\dots,\mu_{d-1}),\quad \mu_j=\begin{cases}1,& j\text{ self-conjugate},\\ \sqrt2,& j\text{ a pair},\end{cases}
	\label{eq:Sred}
\end{equation}
is the matrix that enters the semidefinite programs (Appendix~\ref{app:complex}). The fusion formula~\eqref{eq:verlinde} still uses the full matrix $S$.

\subsection{Semidefinite programming for the character bootstrap}
\label{sec:sdp}
In this subsection we set up the semidefinite programs that constrain the Virasoro multiplicities of a character vector when a modular datum and a central charge, $(c,h_i,S_{ij})$, are given. We take $S$ real and symmetric with $S^2=1$; complex data reduce to this case by~\eqref{eq:Sred} (Appendix~\ref{app:complex}).

\paragraph{Lowest allowed weights} In~\eqref{eq:q} the twists specify where a row may start.
The bootstrap determines where it actually starts by testing the coefficients $a_{i,n}$ at the allowed weights $h_i+n$.
In particular, setting $a_{i,0}=0$ raises the lowest possible weight of that row by at least one.

We assume $c>1$. Then every Verma module of the Virasoro algebra with $h>0$ is irreducible, and the vacuum module has a single null vector at level one, $L_{-1}\ket0$. Each character is therefore a sum of Virasoro characters,
\begin{equation}
	\chi_i(\tau)=\sum_{n\ge0}b_{i,n}\,\hat\chi_{h_i+n}(\tau),\qquad
	\hat{\chi}_{h}(\tau)=
	\begin{dcases}
		q^{h-\frac{c-1}{24}}\,\eta(\tau)^{-1}, & h\neq0, \\
		q^{-\frac{c-1}{24}}\,(1-q)\,\eta(\tau)^{-1}, & h=0,
	\end{dcases}
	\qquad \eta(\tau)=q^{\frac1{24}}\prod_{n\ge1}(1-q^n).
	\label{eq:vir}
\end{equation}
The \emph{Virasoro multiplicities} $b_{i,n}$ are non-negative integers, with $b_{0,0}=1$ for a unique vacuum. We call the pair $(i,n)$, or the Virasoro character $\hat\chi_{h_i+n}$ in the expansion of $\chi_i$, a \emph{block}. The multiplicities and the state counts of~\eqref{eq:q} determine each other: $\sum_na_{i,n}q^n=\prod_{m\ge1}(1-q^m)^{-1}\sum_nb_{i,n}q^n$, where on the vacuum row the term $b_{0,0}$ carries an extra factor $(1-q)$. The vacuum block $\hat\chi_0$ differs from the generic block by this null-vector factor $(1-q)$, which we keep track of below.

For $S^2=1$ the $S$ transformation~\eqref{eq:mod} can be written as
\begin{equation}
	\chi_i(\tau)=\sum_{j=0}^{N_P-1}S_{ij}\chi_j\Big(-\frac1\tau\Big),
	\label{eq:crossing}
\end{equation}
which we call the \emph{crossing equation}. It is our main physical constraint. There are $N_P$ such conditions. To use all of them we take an arbitrary linear combination with Lagrange multipliers $\lambda_i$,
\begin{equation}
	\sum_{i=0}^{N_P-1}\lambda_i\Big\{\chi_i(\tau)-\sum_{j=0}^{N_P-1}S_{ij}\chi_j\Big(-\frac1\tau\Big)\Big\}=0.
\end{equation}
Inserting~\eqref{eq:vir}, and using $S_{ij}=S_{ji}$ to relabel the double sum, we obtain
\begin{equation}
	\sum_{n\ge0}\sum_{i=0}^{N_P-1}b_{i,n}F_{i,n}(\lambda,\tau)=0,\qquad
	F_{i,n}(\lambda,\tau)=\lambda_i\,\hat\chi_{h_i+n}(\tau)-\sum_{j=0}^{N_P-1}\lambda_jS_{ij}\,\hat\chi_{h_i+n}\Big(-\frac1\tau\Big).
	\label{eq:crossingF}
\end{equation}
The $F_{i,n}$ are functions on $\C^{N_P}\times\mathbb H$, linear in $\lambda=(\lambda_0,\dots,\lambda_{N_P-1})$.

The crossing equation now states that a combination of the $F_{i,n}$ with non-negative coefficients vanishes. This problem can be attacked by the positivity methods of the conformal bootstrap~\cite{Hellerman:2009bu,Hellerman:2010qd,FriedanKeller:2013,CollierLinYin:2016,Bae:2017kcl}.  Consider linear functionals $\alpha$ on the space of functions on $\C^{N_P}\times\mathbb H$, and suppose that some $\alpha$ satisfies
\begin{equation}
	\alpha\big(F_{0,0}\big)>0,\qquad \alpha\big(F_{i,n}\big)\geq0\quad\text{for all }(i,n)\neq(0,0).
\end{equation}
Applying $\alpha$ to~\eqref{eq:crossingF} gives
\begin{equation}
	0=\alpha\big(F_{0,0}\big)+\sum_{(i,n)\neq(0,0)}b_{i,n}\,\alpha\big(F_{i,n}\big)>0,
\end{equation}
a contradiction: no character vector with non-negative multiplicities realizes the datum. This is the dual approach of the bootstrap, in which inconsistent data are ruled out rather than consistent ones ruled in.

The same idea bounds individual multiplicities. Suppose that we know, or assume, the value $b_{0,1}=\bar b$, and want to bound $b_{1,0}$. Take the target function $\Phi=F_{0,0}+\bar b\,F_{0,1}$ and functionals with
\begin{equation}
	\alpha\big(F_{1,0}\big)=1,\qquad \alpha\big(F_{i,n}\big)\geq0\quad\text{for }(i,n)\notin\{(0,0),(0,1),(1,0)\}.
\end{equation}
The crossing equation then implies
\begin{equation}
	\alpha(\Phi)+b_{1,0}+\sum_{(i,n)\notin\{(0,0),(0,1),(1,0)\}}b_{i,n}\,\alpha\big(F_{i,n}\big)=0\quad\Rightarrow\quad b_{1,0}\leq-\alpha(\Phi),
\end{equation}
and the best upper bound on $b_{1,0}$ is obtained by maximizing $\alpha(\Phi)$. With the normalization $\alpha(F_{1,0})=-1$ instead, the same argument gives $b_{1,0}\geq\alpha(\Phi)$, and maximizing $\alpha(\Phi)$ again gives the best lower bound.

Generalizing this prescription, semidefinite programming answers the following question:
\begin{center}
	\fbox{\parbox{14cm}{\centering Given the modular datum $(S,\Theta)$ and the central charge $c$, a set $\Sigma$ of blocks whose multiplicities have assumed values $\bar b_{i,n}$, and a target block $(i_0,n_0)\notin\Sigma$, what bounds does crossing put on $b_{i_0,n_0}$?}}
\end{center}
The vacuum always belongs to $\Sigma$, with $\bar b_{0,0}=1$, and the target function is
\begin{equation}
	\Phi=\sum_{(i,n)\in\Sigma}\bar b_{i,n}F_{i,n}.
\end{equation}
For the upper bound we maximize $\alpha(\Phi)$ subject to $\alpha(F_{i_0,n_0})=1$ and $\alpha(F_{i,n})\ge0$ for every block $(i,n)$ that is neither in $\Sigma$ nor the target; then $b_{i_0,n_0}\le-\max_\alpha\alpha(\Phi)$. For the lower bound we maximize $\alpha(\Phi)$ subject to $\alpha(F_{i_0,n_0})=-1$ and the same positivity conditions; then $b_{i_0,n_0}\ge\max_\alpha\alpha(\Phi)$. Since the $b_{i,n}$ are integers, a finite interval leaves finitely many values. It suffices to bound the principal coordinates introduced in Section~\ref{sec:review-rh}. Each integer point in the resulting box determines at most one character vector.

To make the programs finite we restrict the functionals to the ansatz
\begin{equation}
	\alpha(f)=\sum_{m=0}^{M_{\max}}\sum_{k=0}^{N_P-1}A_{m,k}\left.\frac{\pd}{\pd\lambda_k}\Big(\tau\frac{d}{d\tau}\Big)^mf(\lambda,\tau)\right|_{\tau=i,\ \lambda=0},
	\label{eq:ansatz}
\end{equation}
where $M_{\max}$ is a cutoff on the number of derivatives. Since the $F_{i,n}$ are linear in $\lambda$, no other $\lambda$-derivatives contribute, and the search over functionals becomes a search over the real coefficients $A_{m,k}$. In Appendix~\ref{appendix:2} we show that $\alpha(F_{i,n})=\bm w\cdot\bm C_{(i,n)}$, where $\bm w\in\mathbb R^{N_w}$ collects $N_w$ independent combinations of the $A_{m,k}$ and the vectors $\bm C_{(i,n)}\in\mathbb R^{N_w}$ are given explicitly by~\eqref{eq:Cvec}. With $\bm\Phi=\sum_{(i,n)\in\Sigma}\bar b_{i,n}\bm C_{(i,n)}$ and $\bm\nu=\bm C_{(i_0,n_0)}$, the bounds are
\begin{equation}
	\begin{dcases}
		b_{\max}=\min_{\bm w}\big(-\bm\Phi\cdot\bm w\big) & \text{subject to}\quad \bm\nu\cdot\bm w=1,\quad \bm C_{(i,n)}\cdot\bm w\geq0\ \text{ for }(i,n)\in{\cal U}, \\
		b_{\min}=\max_{\bm w}\big(\bm\Phi\cdot\bm w\big) & \text{subject to}\quad \bm\nu\cdot\bm w=-1,\quad \bm C_{(i,n)}\cdot\bm w\geq0\ \text{ for }(i,n)\in{\cal U},
	\end{dcases}
	\label{eq:bounds}
\end{equation}
where ${\cal U}$ is the set of blocks that are neither in $\Sigma$ nor the target. The \emph{exclusion program}
\begin{equation}
	\text{find }\bm w\text{ with }\bm\Phi\cdot\bm w=1\quad\text{and}\quad\bm C_{(i,n)}\cdot\bm w\geq0\ \text{ for every block }(i,n)\notin\Sigma
	\label{eq:ex}
\end{equation}
asks whether the assumed values are consistent at all: a solution proves that they are not.

The set ${\cal U}$ is infinite. For each row $i$, however, $\bm C_{(i,n)}\cdot\bm w$ is an explicit exponential $\e^{-y_{i,n}}$, with $y_{i,n}$ linear in $n$, times a polynomial in $n$ (Appendix~\ref{appendix:2}). The infinitely many inequalities of a row can therefore be replaced by the positivity of one polynomial on a half-line. The result is a polynomial matrix program, which can be solved numerically to high precision~\cite{SimmonsDuffin:2015,LandrySimmonsDuffin:2019}. Positivity at every real point of the half-line is stronger than positivity at the integer levels, so the bounds remain valid but can be weaker; we therefore impose the first few levels of each row one by one. Finally, the programs are monotone: adding an assumed value never loosens a bound, because the feasible set grows and the objective can only increase on it (Appendix~\ref{appendix:2}). This monotonicity is what makes the searches below sound.

\subsection{The gluing principle}
\label{sec:gluing}
\paragraph{Non-uniqueness of the character vector}
The modular crossing equations and positivity need
not determine a unique character vector. At a fixed
central charge and modular datum, several distinct
integer spectra can satisfy these conditions exactly.
Increasing the number of derivatives in the
semidefinite program cannot distinguish such solutions.

For example, consider the datum
\datum{B02-00007}{\mathrm{U}(1)_2},
with $h=(0,\frac14)$, at $c=17$. The character vectors form a one-parameter family labelled by the level-zero coefficient $t=b_{1,0}$.
When $t=0$, the nonvacuum row starts above the weight $1/4$ allowed by the twist.
The number of weight-one states in the vacuum
module is
\[
 n_1=323+88t.
\]
The six integer points $t=0,\ldots,5$ satisfy
positivity and integrality. Further information
is therefore needed to distinguish them.

\paragraph{The gluing principle} Additional information comes from known theories. Let $V$ be a VOA with the given datum at central charge $c$, and let $\widetilde V$ be a known VOA whose modules realize the complex conjugate datum at a central charge $\tilde c$ with $c+\tilde c=8s$, $s\in\{1,2,3\}$; we call $\widetilde V$ a \emph{partner}. If the datum determines its modular tensor category, which we assume, the category of $\widetilde V$-modules is the reverse of that of $V$, and $V\otimes\widetilde V$ extends along the diagonal to a holomorphic VOA of central charge $8s$ \cite{CreutzigKanadeMcRae:gluing}. Its character gives the identity
\begin{equation}
	\sum_{i=0}^{N_P-1}\chi_i(\tau)\,\tilde\chi_{p(i)}(\tau)=
	\begin{cases}
		j(\tau)^{1/3}, & s=1,\\
		j(\tau)^{2/3}, & s=2,\\
		J(\tau)+N, & s=3,
	\end{cases}
	\label{eq:glue}
\end{equation}
where $\tilde\chi$ are the characters of $\widetilde V$, $p$ matches each module of $V$ with a module of $\widetilde V$ of opposite twist, $J=j-744$, and $N$ is the number of weight-one states of the holomorphic VOA. At $s=3$, $N$ must be one of the 30 values of $\dim V_1$ on Schellekens' list of the 71 possible Lie algebras of the currents of a holomorphic VOA of central charge 24 \cite{Schellekens:1993,vanEkerenMoellerScheithauer:2020,vanEkerenLamMoellerShimakura:2021}. Multiplied by $q^{s/3}$ and expanded in $q$, \eqref{eq:glue} is a sequence of linear equations in the multiplicities $b_{i,n}$ with non-negative integer coefficients, one for each power $q^L$, and the equation for $q^L$ involves only blocks of weight at most $L$.

For an exact character vector, the left-hand side
of~\eqref{eq:glue} transforms as a scalar modular
function with the prescribed multiplier and pole
at the cusp. For $s=1,2$ these properties determine
the function uniquely. For $s=3$ they determine it
up to the constant term $N$, which must belong to
Schellekens' list. This gives an additional
constraint on the character vector.

In the example above, gluing with $(E_7)_1$
at $\tilde c=7$ gives $N=456+144t$. Only
$t=0$ and $t=2$ survive, corresponding to
$N=456$ and $744$, respectively. They are
realized by the simple-current extension
$\mathrm{SU}(18)_1/\Z_3$ and by
$\mathrm{SU}(2)_1\otimes V_{E_8}\otimes V_{E_8}$.

This example illustrates why we introduce gluing at this stage.
In the survey we first enumerate the character vectors and apply the intrinsic constraints from the current algebra.
Only then do we compare the surviving candidates with known partners.

The partners we use are the tensor products of at most three \emph{known theories}: the unitary minimal models and their extensions, the rational VOAs of central charge one, the affine VOAs of every simple Lie algebra $\mathfrak g$ at every level $k$ with $c\le24$ (written $\mathrm{SU}(2)_k$, $(E_7)_1$ and so on), their simple-current extensions, free fermions and parafermions, the holomorphic VOAs of central charge $8$, $16$ and $24$, and further extensions, commutants and orbifolds, which include VOAs studied in Part~II~\cite{VOAClassification:2026}. The viability counts in Section~\ref{sec:survey} refer to the
fixed set of partners at $24-c$ used in the original survey. At $16\le c<24$ these are the VOAs studied in Part~II with $1<c\le8$ and the known theories with $c\le1$. At $8<c<16$ we use the partner constructions associated with the $2{,}280$
recorded character orbits in that window. Several VOAs can realize the same orbit. The tensor products counted in Table~\ref{tab:window-matches}
are a subsequent inference. We have not recomputed viability with an
enlarged partner list. For any exclusion using a conditional or provisional
partner, the conclusion requires that partner to have the proposed
characters and category.

\paragraph{Lagrangian algebras}
A holomorphic extension can also arise within a single theory.
A Lagrangian algebra $A=\bigoplus_a n_a\,a$ is a connected, separable,
commutative algebra in the modular category whose only simple local
module is $A$ itself. In the category of $V$-modules it gives a
holomorphic extension $\bigoplus_a n_a{\cal H}_a$ of $V$.
For each such algebra listed as certain in the Atlas and verified
exactly by us, we check the character $\sum_a n_a\chi_a$.
In our survey this applies only at $c=8$ and $16$.
As in~\eqref{eq:glue} for $s=1,2$, modular covariance and the
vacuum pole fix the character to $j^{1/3}$ and $j^{2/3}$,
respectively. This check requires no partner and excludes no
additional vectors. At $c=24$ the undetermined constant in $J+N$
would again be subject to Schellekens' list.

\subsection{Riemann--Hilbert completion of a character vector}
\label{sec:review-rh}

At fixed central charge and modular data, the theory of vector-valued
modular functions expresses every character vector in terms of finitely
many low-lying degeneracies. We first establish uniqueness for a given
principal part and then construct the corresponding vector whenever
it exists.

\paragraph{Principal parts} Let $\rho$ be the representation of $SL(2,\Z)$ on the $d$ reduced rows, with $\rho(S)=S'$ from~\eqref{eq:reduction} and $\rho(T)=\diag(\e^{2\pi i\epsilon_0},\dots,\e^{2\pi i\epsilon_{d-1}})$, where
\begin{equation}
	\epsilon_j=h_j-\frac c{24}
\end{equation}
and $h_j$ is the lowest weight allowed by the twist. A character vector is a weight-zero vector-valued modular function for $\rho$, holomorphic on $\mathbb H$, whose component $j$ is $q^{\epsilon_j}$ times a power series in $q$. Its \emph{principal part} consists of its terms $q^{\epsilon_j+n}$ with $\epsilon_j+n\le0$: the polar terms and the constant terms.

\begin{lem}\label{lem:principal}
	A weight-zero vector-valued modular function for a unitary representation $\rho$ of $SL(2,\Z)$, holomorphic on $\mathbb H$, is determined by its principal part.
\end{lem}
\noindent\emph{Proof.} Let $g$ be the difference of two such functions with the same principal part. Its components contain only positive powers of $q$, so $g\to0$ at the cusp. Since $\rho$ is unitary, $\|g(\tau)\|^2=\sum_j|g_j(\tau)|^2$ is invariant under $SL(2,\Z)$: it is a continuous function on the compactified modular curve that vanishes at the cusp. It is also subharmonic. If it were not identically zero, it would attain a positive maximum at an interior point, hence be constant, which contradicts $g\to0$ at the cusp. On the reduced rows the same argument applies to the invariant norm $\sum_j\mu_j^2|g_j|^2$.\qed

For $c<24$, a term with $n\ge1$ necessarily has positive exponent.
The principal part therefore consists of the level-zero coefficients $a_{j,0}$ in rows with $h_j\le c/24$, including $a_{0,0}=1$.
In the first window every such row satisfies $h_j\le c/24\le1/3$.

\paragraph{The fundamental matrix} Bantay and Gannon \cite{BantayGannon:2007,Gannon:2013jua} describe all such functions at once. Choose an exponent matrix $\Lambda=\diag(\Lambda_0,\dots,\Lambda_{d-1})$ with $\e^{2\pi i\Lambda}=\rho(T)$, that is $\Lambda_j=\epsilon_j-s_j$ with integers $s_j$. The weakly holomorphic vector-valued modular functions for $\rho$ form a free module of rank $d$ over the ring $\C[J]$ of polynomials in $J=j-744$. The exponent matrix $\Lambda$ is \emph{bijective} when this module has a basis given by the columns of a matrix of the form
\begin{equation}
	\Xi(\tau)=q^{\Lambda}\Big(1+\mathcal Xq+\sum_{n\ge2}\Xi[n]\,q^n\Big),\qquad \Xi(-1/\tau)=S'\,\Xi(\tau),
	\label{eq:frame}
\end{equation}
the \emph{fundamental matrix}. Its column $j$ is the unique such function whose component $j$ starts with $q^{\Lambda_j}$ and whose other components $k$ have no term $q^{\Lambda_k}$ and no lower term; the constant matrix $\mathcal X$ is the \emph{characteristic matrix}. Every vector-valued modular function for $\rho$ is then $\Xi P(J)$ for a vector $P(J)$ of polynomials in $J$. A bijective $\Lambda$ satisfies the trace condition
\begin{equation}
	\tr\Lambda=-\Big(\frac{a_-}{2}+\frac{b_1+2b_2}{3}\Big),
	\label{eq:trace}
\end{equation}
where $a_-$ is the multiplicity of the eigenvalue $-1$ of $S'$, and $b_k$ the multiplicity of the eigenvalue $\e^{2\pi ik/3}$ of $S'\rho(T)^{-1}$; Appendix~\ref{sec:algorithm} uses it to choose $\Lambda$. Conversely, the trace condition and the existence of $\Xi$ suffice:

\begin{lem}\label{lem:bijective}
	Suppose that $\Lambda$ satisfies~\eqref{eq:trace}, and that a matrix $\Xi$ of the form~\eqref{eq:frame} exists whose columns are vector-valued modular functions for $\rho$, holomorphic on $\mathbb H$. Then $\Lambda$ is bijective.
\end{lem}
\noindent\emph{Proof.} The determinant $\det\Xi=q^{\tr\Lambda}(1+O(q))$ is a scalar modular function with the character $\det\rho$, holomorphic on $\mathbb H$. At $\tau=i$, which $S$ fixes, the components of $\Xi$ in the $-1$ eigenspace of $S'$ are odd under the stabilizer of $i$ and vanish there. At $\tau=\e^{\pi i/3}$, which $ST^{-1}$ fixes and which is equivalent to $\e^{2\pi i/3}$ under $\tau\mapsto\tau+1$, the components in the eigenspace of $S'\rho(T)^{-1}$ with eigenvalue $\e^{2\pi ik/3}$, $k=0,1,2$, vanish to order at least $k$. So $\det\Xi$ vanishes to order at least $a_-$ at $i$ and at least $b_1+2b_2$ at $\e^{\pi i/3}$. The valence formula, $\tr\Lambda+\frac12\operatorname{ord}_i+\frac13\operatorname{ord}_{\e^{\pi i/3}}+\sum_p\operatorname{ord}_p=0$ with the last sum over the other points of a fundamental domain, together with~\eqref{eq:trace}, forces these orders to be exact and $\det\Xi$ to have no other zeros. Now let $g$ be a vector-valued modular function for $\rho$ whose component $j$ lies in $q^{\Lambda_j+1}\C[[q]]$ for every $j$. The vector $u=\Xi^{-1}g$ is invariant under $SL(2,\Z)$. It is holomorphic away from the elliptic points, and also at them, because the components of $g$ vanish there in the same way as those of $\Xi$ and the orders of $\det\Xi$ are exact. At the cusp, $u=(1+O(q))^{-1}q^{-\Lambda}g=O(q)$. So $u$ is a bounded modular function that vanishes at the cusp; hence $u=0$ and $g=0$. The map from vector-valued modular functions to their terms of exponent at most $\Lambda_j$ in each component is therefore injective, and the columns of $\Xi$, multiplied by polynomials in $J$, show that it is onto. Hence every vector-valued modular function for $\rho$ is $\Xi P(J)$ for a unique vector $P(J)$ of polynomials, and the columns of $\Xi$ form a basis over $\C[J]$.\qed

\paragraph{Characters as $\Xi P$} Take first the \emph{standard} exponent matrix, $-1<\Lambda_j\le0$: it has $s_j=0$ for the principal rows, those with $\epsilon_j\le0$, and $s_j=1$ for the others. Suppose that its fundamental matrix exists. Let $\chi$ be a character vector, and let $P$ have the entries $P_j=a_{j,0}$ for the principal rows and $P_j=0$ for the others. In every component, $\chi-\Xi P$ has no term $q^{\Lambda_j}$ and no lower term; its exponents are therefore at least $\Lambda_j+1>0$, and it vanishes by Lemma~\ref{lem:principal}:
\begin{equation}
	\chi=\Xi P,\qquad P=e_0+\sum_{j\neq0,\ \epsilon_j\le0}a_{j,0}\,e_j,
	\label{eq:XiP}
\end{equation}
with $e_j$ the unit vectors. The integers $x=(a_{j,0})_{j\neq0,\ \epsilon_j\le0}$ are the \emph{principal coordinates} of the character space. Every character coefficient is an affine function of $x$, so the character vectors of the space are the images of integer points under the map $x\mapsto\Xi P(x)$. When the standard matrix fails the trace condition, a nearby exponent matrix is used instead; this is the case for $338$ of the $542$ spaces at $1<c\le8$ and for $352$ of the $578$ spaces at $8<c<16$, and for $298$ of the $613$ spaces at $16\le c<24$. Its rows can have $s_j=1$ although they are principal, or $s_j\ge2$; such a row has $P_j=0$, its level-zero coefficient is determined by the other coordinates, as in Section~\ref{sec:38}, and the rows with $s_j\ge2$ impose linear constraints on $x$ (Appendix~\ref{sec:algorithm}). For these spaces the factorization $\chi=\Xi P$ follows from Lemma~\ref{lem:bijective}. The explicit formula for $P$ in~\eqref{eq:XiP} applies to the standard exponents. Appendix~\ref{sec:algorithm} gives the general formula.

\begin{table}[!htbp]
\centering\small
\renewcommand{\arraystretch}{1.15}
\setlength{\tabcolsep}{4pt}
\begin{tabular}{@{}p{.22\linewidth}p{.75\linewidth}@{}}
\toprule
Symbol & Meaning in the character bootstrap \\
\midrule
$N_P,\ d$ & Number of simple modules and number of rows after identifying conjugate pairs. \\
$S,\ S',\ S_{\rm red}$ & Full matrix used in fusion, action on the reduced rows, and its symmetric form used in the semidefinite programs. \\
$\Theta,\ T$ & Twist matrix and character transformation $T=\e^{-2\pi i c/24}\Theta$. \\
$h_i,\ h_i^{\mathrm{phys}}$ & Lowest allowed weight and first occupied weight $h_i+n_i^{(0)}$. \\
$a_{i,n},\ b_{i,n}$ & Numbers of states and Virasoro primaries at weight $h_i+n$. \\
$n_1$ & Number of spin-one currents, $n_1=a_{0,1}=\dim V_1$. \\
$\epsilon_j,\ \Lambda_j$ & Allowed exponent $\epsilon_j=h_j-c/24$ and exponent $\Lambda_j=\epsilon_j-s_j$ of the fundamental matrix, with $s_j\in\Z$. \\
$\Xi,\ \mathcal X$ & Fundamental matrix and first correction, $q^{-\Lambda}\Xi=1+\mathcal X q+O(q^2)$. \\
$x,\ P(x)$ & Principal coordinates $x_j=a_{j,0}$ for $j\ne0$ and $\epsilon_j\le0$, and the coefficient vector in $\chi=\Xi P(x)$ after vacuum normalization. \\
\bottomrule
\end{tabular}
\caption{Notation for the reconstruction of a character vector.}
\label{tab:notation}
\end{table}

\paragraph{Computing $\Xi$} The matrices $\Lambda$ and $\mathcal X$ determine the differential
equation for $\Xi$. Let $E_4=1+240\sum_{n\ge1}\sigma_3(n)q^n$ and $E_6=1-504\sum_{n\ge1}\sigma_5(n)q^n$ be the Eisenstein series, $\Delta=\eta^{24}=(E_4^3-E_6^2)/1728$, so that $j=E_4^3/\Delta$, and $\theta=q\,d/dq$. The operator $(E_4E_6/\Delta)\,\theta$ has weight zero and maps the module of vector-valued modular functions to itself, with one more pole at the cusp. Matching the first two coefficients of $(E_4E_6/\Delta)\,\theta\,\Xi$ with~\eqref{eq:frame} gives the differential equation
\begin{equation}
	\theta\Xi=\Xi\,\frac{\Delta}{E_4E_6}\Big[(j-984)\Lambda+\mathcal X+[\Lambda,\mathcal X]\Big],
	\label{eq:connection}
\end{equation}
whose expansion in $q$ gives the recursion~\eqref{eq:recursion}
of Appendix~\ref{sec:algorithm}. For $n\ge2$ this fixes
$\Xi[n]_{ij}$ from the lower coefficients unless
$n+\Lambda_i-\Lambda_j=0$. We determine these resonant entries
separately. In the variable $j$, \eqref{eq:connection} is a Fuchsian system with regular singular points at $j=0$ and $j=1728$, the images of the elliptic points $\tau=\e^{2\pi i/3}$ and $\tau=i$, and at the cusp $j=\infty$. Its solutions are single-valued in $\tau$ only if the local exponents at the elliptic points lie in $\{0,\frac13,\frac23\}$ and $\{0,\frac12\}$, without logarithms; these \emph{Riemann--Hilbert equations} are polynomial equations for $\mathcal X$ with rational coefficients. They constrain $\rho$ only through its \emph{local data}, the eigenvalues of $\rho(T)$, of $\rho(S)$ and of $\rho(ST^{-1})$, the monodromies around the cusp and the two elliptic points, and these determine $\rho$ up to isomorphism only for $d\le5$. We therefore compute $\mathcal X$ from $S$
itself. On the unit circle $|\tau|=1$, the relation
$\Xi(-1/\tau)=S'\Xi(\tau)$ is linear in the unknown
coefficients of $\Xi$ and can be solved numerically
at high precision. For $1<c<16$ we
recognize the entries of $\mathcal X$ as rational
numbers and verify the Riemann--Hilbert equations
exactly. To establish that the resulting fundamental
matrix transforms in the prescribed representation,
we compare it with the exact construction of
Section~\ref{sec:exact}. As shown in
Appendix~\ref{sec:algorithm}, equality of the
characteristic matrices and of finitely many
resonant coefficients implies equality of the
two fundamental matrices to all orders. Alternatively, $\Xi$ can be built from a partner theory, as in Section~\ref{sec:38}; Gang, Kim and Lee used four character series obtained from three-dimensional half-indices, up to normalization, to constrain $\mathcal X$ in their Haagerup examples \cite{GangKimLee:2024}.

\paragraph{Positivity} For each exponent matrix we use the corresponding map $x\mapsto\Xi P(x)$ and the linear constraints of Appendix~\ref{sec:algorithm}.
We seek the integer points $x$ for which the state counts and Virasoro multiplicities are non-negative integers. Positivity gives infinitely many linear inequalities in $x$. A finite subset need not bound $x$.
For $1<c<16$ we obtain certified bounds using the semidefinite programs of Section~\ref{sec:sdp}, supplemented where necessary by the linear programs of Appendix~\ref{sec:algorithm}.
For $16\le c<24$ the first few coefficients suffice in every space of the survey (Section~\ref{sec:exact}).

Consider the semidefinite bounds first. A principal coordinate $x_t=a_{t,0}$ of a row $t\neq0$ is also the Virasoro multiplicity $b_{t,0}$, and~\eqref{eq:bounds} bounds it using the positivity of all other multiplicities, at every level. We bound each principal coordinate from above and from below. In each of these programs the other coordinates $x_k$ are not fixed; their lower bounds $x_k^-$ are moved into $\Phi$, which is valid because the remaining multiplicity $x_k-x_k^-$ is still non-negative. To certify a bound we check the sign on every unfixed block other
than the target, including the infinite tail of each row. We also enclose
the target normalization and the resulting bound
(Appendix~\ref{sec:algorithm}). The product of the certified intervals is a finite \emph{box} that contains the principal coordinates of every character vector. The integer points of the box are then decided exactly. We keep those for which $\Xi P(x)$ has non-negative integer coefficients and non-negative Virasoro multiplicities. We test this at every order, with the exact fundamental matrix of Section~\ref{sec:exact} and the finite tests of Section~\ref{sec:exclusion}. This gives the admissible vectors of Table~\ref{tab:terminology}.

Gluing imposes a separate condition. At $s=3$, the constant term $N(x)$ in~\eqref{eq:glue} is affine in $x$ for a fixed partner and matching. At least one allowed matching must give a value on Schellekens' list. The automorphisms of the datum are permutations of modules that preserve $S$ and $\Theta$.

The functionals bound the search region. Exact arithmetic then decides which integer points give admissible vectors, including the distinct exact solutions of crossing that no positivity functional can separate. The number of principal coordinates is small at small $c$, and it approaches $d-1$ as $c$ approaches $24$, where nearly every row is polar.

\paragraph{The Wronskian bound} Let $d'$ of the components of a vector-valued modular function for $\rho$, for instance a character vector, be linearly independent, with distinct leading exponents $\epsilon'_j$ (rows with equal leading exponents are first replaced by independent combinations, with their actual leading exponents). Their Wronskian, a modular form of weight $d'(d'-1)$, has a weighted number of zeros $\ell/6$ in the fundamental domain, where the \emph{Wronskian index} is
\begin{equation}
	\ell=\frac{d'(d'-1)}{2}-6\sum_{j}\epsilon'_j\ \in\{0,2,3,4,\dots\}
	\label{eq:wronskian}
\end{equation}
(Appendix~\ref{app:mlde}). Raising the physical lowest weight of one module by one unit lowers $\ell$ by six, so $\ell\ge0$ limits the possible lifts of the weights. The survey does not use this bound as a separate test: a module that starts one level higher simply appears as a vanishing level-zero coefficient among the admissible characters. It gives short arguments by hand, as in Section~\ref{sec:examples}.

\subsection{An exact fundamental matrix}
\label{sec:exact}

In Section~\ref{sec:review-rh} we determined the
characteristic matrix $\mathcal X$ from a numerical
solution of the relation
$\Xi(-1/\tau)=S'\,\Xi(\tau)$.
Here we construct the fundamental matrix directly
from Eisenstein series of level $N$, where $N$ is
the order of $T$. This construction serves two
purposes. It provides an exact verification of the
Riemann--Hilbert reconstruction and allows us to
reduce integrality and positivity at every order
to two finite tests, described in
Section~\ref{sec:exclusion}.

We first describe the construction for general data.
As an illustration, we then follow the construction step by step for a specific example.

\subsubsection{Construction}
\paragraph{Sums over images}
To construct $\Xi$, we need vector-valued modular functions for $\rho$ whose $q$-expansions are known exactly.
We obtain them from the Eisenstein series of level $N$ and weight $k\ge3$,
\begin{align}
G_k^{[v]}(\tau)&=
\sum_{\substack{(m,n)\equiv v\bmod N\\(m,n)\neq(0,0)}}
\frac{1}{(m\tau+n)^k}\,,
\label{eq:ex-eis}
\end{align}
where $v$ is a pair of integers modulo $N$.
Under $\gamma=\left(\begin{smallmatrix}a_\gamma&b_\gamma\\c_\gamma&d_\gamma\end{smallmatrix}\right)\in SL(2,\Z)$, they transform as
\begin{align}
G_k^{[v]}(\gamma\tau)&=(c_\gamma\tau+d_\gamma)^k\,G_k^{[v\gamma]}(\tau)\,.
\label{eq:ex-eis-tr}
\end{align}
For later convenience, we present the $q$-expansion of $G_k^{[v]}(\tau)$.
When we perform the sum over $n$ with the Lipschitz formula, we find
\begin{align}
\begin{split}
G_k^{[v]}(\tau)
&=G_k^{[v]}(i\infty)
+\frac{(-2\pi i)^k}{N^k\,(k-1)!}\sum_{r\ge1}r^{k-1}\,\zeta_N^{rv_2}\sum_{\substack{m\ge1\\m\equiv v_1}}q^{mr/N}
\\
&\quad+\frac{(2\pi i)^k}{N^k\,(k-1)!}\sum_{r\ge1}r^{k-1}\,\zeta_N^{-rv_2}\sum_{\substack{m\ge1\\m\equiv-v_1}}q^{mr/N}\,,
\end{split}
\label{eq:ex-eis-q}
\end{align}
where $v=(v_1,v_2)$, $\zeta_N=\e^{2\pi i/N}$ and the congruences are modulo $N$.
We notice that the expansion~\eqref{eq:ex-eis-q} has no negative powers of $q$.
Each coefficient in~\eqref{eq:ex-eis-q} takes a value in $\Q(\zeta_N)$, up to the factor $(2\pi i)^k$.

Suppose now that $\rho(g)$ depends on $g$ only modulo $N$. For a strongly rational VOA, this is a theorem \cite{DongLinNg:2015}; for modular tensor categories, see \cite{NgSchauenburg:2010}.
Equivalently, $\rho$ is trivial on the principal congruence subgroup $\Gamma(N)$.
We verified this property directly for the reduced representation in
all $1{,}733$ character spaces on the $613$ pseudo-unitary data.
For each $N=\operatorname{ord}(T)$ we checked $S'^2=(S'T)^3=1$
and the defining relations of $SL(2,\Z_N)/\{\pm I\}$ in exact
cyclotomic arithmetic, with $L=T$ and $R=S'T^{-1}S'$ in the notation
of Hsu~\cite[Section~3, cases (A)--(C)]{Hsu:Congruence1996}. Here $T$ acts on the reduced
rows. This check uses only the modular data and the chosen central charge.
The $d\times d$ matrix $\rho(g)$ is then defined for $g\in SL(2,\Z_N)$, where $d$ denotes the number of reduced rows.
We can thus sum the images of a product of two such series with the coefficient $\rho(g)^{-1}$,
\begin{align}
\Psi(\tau)&=\sum_{g\in SL(2,\Z_N)}
G_{k_1}^{[(1,0)g]}(\tau)\,G_{k_2}^{[(0,1)g]}(\tau)\,\rho(g)^{-1}\,,
\label{eq:ex-psi}
\end{align}
where $g=\left(\begin{smallmatrix}a_g&b_g\\c_g&d_g\end{smallmatrix}\right)\bmod N$.
Here $[(1,0)g]=(a_g,b_g)$ and $[(0,1)g]=(c_g,d_g)$.
One can then show that
\begin{align}
\begin{split}
\Psi(\gamma\tau)
&=(c_\gamma\tau+d_\gamma)^{k_1+k_2}
\sum_{g}G_{k_1}^{[(1,0)g\gamma]}(\tau)\,G_{k_2}^{[(0,1)g\gamma]}(\tau)\,\rho(g)^{-1}
\\
&=(c_\gamma\tau+d_\gamma)^{k_1+k_2}\,\rho(\gamma)
\sum_{g'}G_{k_1}^{[(1,0)g']}(\tau)\,G_{k_2}^{[(0,1)g']}(\tau)\,\rho(g')^{-1}
\\
&=(c_\gamma\tau+d_\gamma)^{k_1+k_2}\,\rho(\gamma)\,\Psi(\tau)\,,
\end{split}
\label{eq:ex-psi-tr}
\end{align}
where we set $g'=g\gamma$ in the second line and used $\rho(g)^{-1}=\rho(\gamma)\,\rho(g')^{-1}$.
Every column of $\Psi$ thus transforms with $\rho$ and with the weight $k_1+k_2$.
Recall that $\Delta$ has weight $12$ and no zero on $\mathbb H$.
For $k_1+k_2=12m$, the columns of $\Psi/\Delta^m$ are therefore vector-valued modular functions for $\rho$ that are holomorphic on $\mathbb H$.
Their only possible pole is at the cusp.
Since each entry of $\rho(g)$ is in $\Q(\zeta_N)$, the coefficients of $\Psi/\Delta^m$ therefore lie in $\Q(\zeta_N)$ as well, up to the factor $(2\pi i)^{12m}$.

\paragraph{Prescribed exponents}
We now show how these vector-valued modular functions give a matrix of the form~\eqref{eq:frame} for a chosen exponent matrix $\Lambda$.
Recall from Section~\ref{sec:review-rh} that $\Lambda$ is the diagonal matrix with the entries $\Lambda_j=\epsilon_j-s_j$, where the $s_j$ are integers.
We proceed in three steps.

We first determine where the rows of $\Psi$ start.
For $\gamma=T$, the relation~\eqref{eq:ex-psi-tr} reads
\begin{align}
\Psi(\tau+1)&=\rho(T)\,\Psi(\tau)\,.
\label{eq:ex-psi-T}
\end{align}
The matrix $\rho(T)$ is diagonal with the entries $\e^{2\pi i\epsilon_j}$.
The $j$-th row of $\Psi$ thus contains only the powers $q^{\epsilon_j+n}$ with integer $n$.
Since the series~\eqref{eq:ex-eis} have no negative powers of $q$, none of the powers in $\Psi$ is negative.
Since $\Delta=q+O(q^2)$, each division by $\Delta$ lowers all powers by one.
The $j$-th row of $\Psi/\Delta^m$ therefore contains only the powers $q^{\epsilon_j+n}$ with $\epsilon_j+n\ge-m$.
For a given $\Lambda$, choose a positive integer $m$ with $\Lambda_j\ge-m$ for every $j$. Each product in~\eqref{eq:ex-psi} has vanishing constant term, since the first column of $g$ cannot vanish modulo $N>1$. We therefore take $m> -\min_j\Lambda_j$ for these products and may increase it if needed.
Since $\Lambda_j$ differs from $\epsilon_j$ by an integer, the power $q^{\Lambda_j}$ is then one of the powers that can appear in the $j$-th row.
However, the lower powers can also appear.

We next remove the lower powers.
We call a pair $(k_1,k_2)$ with $k_1+k_2=12m$ a product of weight $12m$.
We take a linear combination of the columns of $\Psi/\Delta^m$ for one or several products,
\begin{align}
\xi&=\sum_{(k_1,k_2)}\frac{\Psi_{(k_1,k_2)}}{\Delta^m}\,u_{(k_1,k_2)}\,,
\label{eq:ex-comb}
\end{align}
where $\Psi_{(k_1,k_2)}$ denotes the sum~\eqref{eq:ex-psi} for the product $(k_1,k_2)$ and the $u_{(k_1,k_2)}$ are constant vectors in $\C^d$.
The sum runs over the chosen products.
The entries of the vectors $u_{(k_1,k_2)}$ are the parameters of the combination.
We then impose finitely many linear relations on the parameters so that $\xi$ in~\eqref{eq:ex-comb} has no power below $q^{\Lambda_j}$ in its $j$-th row for every $j$.
We say that a vector-valued modular function with this property has the exponents $\Lambda$.
The leading coefficients of the $d$ rows of $\xi$ then form the leading vector.

The last step is a normalization.
Suppose that we can find $d$ vector-valued modular functions $\xi_0,\dots,\xi_{d-1}$ of the form~\eqref{eq:ex-comb} with the exponents $\Lambda$ whose leading vectors are independent.
We place them in the columns of a $d\times d$ matrix,
\begin{align}
\widetilde\Xi&=\big(\xi_0,\dots,\xi_{d-1}\big)=q^{\Lambda}\big(M+M'q+O(q^2)\big)\,,
\label{eq:ex-Xi-tilde}
\end{align}
where $M$ and $M'$ are constant $d\times d$ matrices.
The columns of $M$ are the leading vectors of $\xi_0,\dots,\xi_{d-1}$.
We call $M$ the matrix of leading coefficients.
Multiplying $\widetilde\Xi$ from the right by $M^{-1}$, one can finally construct a matrix of the form~\eqref{eq:frame},
\begin{align}
\Xi&=\widetilde\Xi\,M^{-1}=q^{\Lambda}\big(1+M'M^{-1}q+O(q^2)\big)\,,
\label{eq:ex-normalize}
\end{align}
with the characteristic matrix $\mathcal X=M'M^{-1}$.
Its columns are vector-valued modular functions for $\rho$ by construction.
The relation $\Xi(-1/\tau)=S'\,\Xi(\tau)$ therefore holds without a numerical check.
If $\Lambda$ also satisfies the trace condition~\eqref{eq:trace}, Lemma~\ref{lem:bijective} shows that $\Lambda$ is bijective.
The matrix~\eqref{eq:ex-normalize} is then the fundamental matrix of $\rho$.
Since the fundamental matrix is unique, it does not depend on the products or on the combinations that we choose.

Whether such $\xi_0,\dots,\xi_{d-1}$ exist depends on the exponent matrix and on the products.
It remains to choose the exponent matrix $\Lambda$ among those that satisfy the trace condition, and to find how many products we need. We show both in one example.
We will also see how the rank of the leading vectors is tied to the trace condition.

\subsubsection{An example}

Let us consider the datum \datum{B04-00042}{(G_2)_1\times(F_4)_1} at $c=16$.
We will see that its standard exponent matrix is not bijective.
The datum is realized by $(G_2)_1\otimes(F_4)_1\otimes(E_8)_1$.
We use this theory only as a demonstration.
All four modules are self-conjugate.
Hence $d=4$ and $S'=S$.
In the order $(h_0,h_1,h_2,h_3)=(0,\frac25,\frac35,1)$ of the lowest allowed weights of Section~\ref{sec:sdp}, the modular matrices are
\begin{align}
\begin{split}
S'&=\frac{1}{\sqrt5\,\varphi}
\begin{pmatrix}
1&\varphi&\varphi&\varphi^2\\
\varphi&-1&\varphi^2&-\varphi\\
\varphi&\varphi^2&-1&-\varphi\\
\varphi^2&-\varphi&-\varphi&1
\end{pmatrix}\,,
\\
T&=\diag\big(\e^{2\pi i\epsilon_0},\e^{2\pi i\epsilon_1},\e^{2\pi i\epsilon_2},\e^{2\pi i\epsilon_3}\big)\,,
\end{split}
\label{eq:ex-ST}
\end{align}
where $\varphi=(1+\sqrt5)/2$ is the golden ratio and $(\epsilon_0,\epsilon_1,\epsilon_2,\epsilon_3)=(-\frac23,-\frac4{15},-\frac1{15},\frac13)$.
The order of $T$ is $N=15$.
The group $SL(2,\Z_{15})$ has order $2880$.

Only $\epsilon_3=\frac13$ lies outside the standard range $-1<\Lambda_j\le0$.
Replacing it by $-\frac23$, one can thus choose the standard exponent matrix as follows,
\begin{align}
\Lambda_{\rm std}&=\diag\Big(-\frac23,-\frac4{15},-\frac1{15},-\frac23\Big)\,.
\label{eq:ex-Lambda-std}
\end{align}

\paragraph{The standard exponents}
Let us first check the trace condition~\eqref{eq:trace} for the standard exponent matrix~\eqref{eq:ex-Lambda-std}.
The eigenvalues of $S'$ are $(1,1,-1,-1)$.
Hence $a_-=2$.
The eigenvalues of $S'\rho(T)^{-1}$ are $(1,\e^{2\pi i/3},\e^{4\pi i/3},\e^{4\pi i/3})$.
Hence $b_1=1$ and $b_2=2$.
The trace condition thus requires
\begin{align}
\begin{split}
\tr\Lambda&=-\frac{a_-}{2}-\frac{b_1+2b_2}{3}
\\
&=-\frac83\,.
\end{split}
\label{eq:ex-trace}
\end{align}
The standard exponents, however, add up to $-\frac53$.
Since a bijective exponent matrix satisfies the trace condition, the standard exponent matrix is not bijective.

As a consequence, we cannot find four vector-valued modular functions with the standard exponents whose leading vectors are independent.
If we could, the normalization~\eqref{eq:ex-normalize} would give a matrix $\Xi$ of the form~\eqref{eq:frame} with $\Lambda=\Lambda_{\rm std}$.
Since every entry of $\Lambda_{\rm std}$ lies above $-1$, Lemma~\ref{lem:principal} would then show, as in the derivation of~\eqref{eq:XiP}, that every vector-valued modular function for $\rho$ is $\Xi P(J)$.
Hence the standard exponent matrix would be bijective, in contradiction with~\eqref{eq:ex-trace}.

\paragraph{A lowered exponent}
To satisfy the trace condition, we lower one of the standard exponents by one.
Each of the four choices gives the trace $-\frac83$.
We lower the last one,
\begin{align}
\Lambda&=\diag\Big(-\frac23,-\frac4{15},-\frac1{15},-\frac53\Big)\,.
\label{eq:ex-Lambda}
\end{align}
From now on, $\Lambda$ denotes the above exponent matrix~\eqref{eq:ex-Lambda}.
The shifts are $(s_0,s_1,s_2,s_3)=(0,0,0,2)$.

This choice is convenient for the character vectors.
In the first three rows, the standard exponents are the $\epsilon_j$ themselves.
They correspond to the lowest allowed weights $h_0$, $h_1$ and $h_2$.
The level-zero coefficients of these rows are $a_{0,0}=1$, $a_{1,0}$ and $a_{2,0}$, so here $P=(1,a_{1,0},a_{2,0},0)^t$.
In the last row, the standard exponent $-\frac23$ already lies one level below $h_3=1$.
The coefficient there vanishes for every character vector.
Lowering this exponent once more leaves the first three entries of $P$ unchanged.
The price is a linear constraint on the level-zero coefficients, which we derive in~\eqref{eq:ex-constraint}.
If we lowered one of the first three exponents instead, the corresponding entry of $P$ would vanish.
The coefficient of that row at its lowest allowed weight would then be determined rather than free.

\paragraph{Two products of weight $24$}
Since $\Lambda_3=-\frac53$ lies below $-1$, the first step of the construction now gives $m=2$.
Indeed, the last row of $\Psi/\Delta$ contains no power below $q^{-2/3}$.
Only a second division by $\Delta$ reaches $q^{-5/3}$.
We therefore need products of weight $24$.
The lowest powers that can appear in the four rows of $\Psi$ are $q^{1/3}$, $q^{11/15}$, $q^{14/15}$ and $q^{1/3}$.
The rows of $\Psi/\Delta^2$ can thus start at $q^{-5/3}$, $q^{-19/15}$, $q^{-16/15}$ and $q^{-5/3}$.
In the last row, this is the power $q^{\Lambda_3}$.
In the first three rows, it lies one power below $q^{\Lambda_j}$.
A combination~\eqref{eq:ex-comb} therefore has the exponents $\Lambda$ when its coefficients of $q^{\Lambda_j-1}$ vanish for $j=0,1,2$.
This leads to three linear relations among the parameters.

Let us first take a single product with $(k_1,k_2)=(4,20)$.
The vector $u_{(4,20)}$ has four entries.
We find that the three relations are independent.
They leave one free parameter and hence a single vector-valued modular function up to normalization.
We need four of them with independent leading vectors.
We therefore add a second product with $(k_1,k_2)=(3,21)$,
\begin{align}
\xi&=\frac{\Psi_{(4,20)}}{\Delta^2}\,u_{(4,20)}+\frac{\Psi_{(3,21)}}{\Delta^2}\,u_{(3,21)}\,.
\label{eq:ex-xi24}
\end{align}
The two vectors $u_{(4,20)}$ and $u_{(3,21)}$ have eight parameters in total.
The three relations leave five free parameters.
We find that the leading vectors of these combinations span $\C^4$.
We can thus choose four combinations $\xi_0,\dots,\xi_3$ with independent leading vectors.
Since there are five parameters and four leading coefficients, one further combination has a vanishing leading vector.
We come back to it below.
In the full survey we also use the rational combinations of
Eisenstein products described in Appendix~\ref{sec:algorithm}.
We found $d$ independent leading vectors in each of the
$1{,}733$ character spaces. We explain the choice of exponents
for this check at the end of this subsection.

\paragraph{The normalization}
We place $\xi_0,\dots,\xi_3$ in the columns of $\widetilde\Xi$ in~\eqref{eq:ex-Xi-tilde}.
The matrices $M$ and $M'$ depend on the combinations that we choose.
Since the leading vectors span $\C^4$, a suitable choice of the parameters gives any invertible matrix $M$, even $M=1$.
The normalization~\eqref{eq:ex-normalize} removes this dependence.
It gives
\begin{align}
\Xi&=q^{\Lambda}\big(1+\mathcal Xq+O(q^2)\big)\,,
\label{eq:ex-Xi}
\end{align}
where the characteristic matrix is
\begin{align}
\mathcal X&=
\begin{pmatrix}
496&\tfrac{1196}{5}&-\tfrac{357}{5}&15249\\
0&-1400&459&-478125\\
0&-3289&1159&-2371875\\
1&\tfrac35&-\tfrac15&1
\end{pmatrix}\,.
\label{eq:ex-X}
\end{align}
The entries of $\mathcal X$ are rational, although the vector-valued modular functions that we begin with have irrational coefficients, even up to normalization.
Consider for instance the single combination of the product $(4,20)$, which is unique up to normalization.
We normalize it so that the first entry of its leading vector is one.
The leading vector is then approximately $(1,-87.168,-686.30,0.77096)^t$.
The ratios between these entries do not depend on the normalization.
Each of them is an irrational number in the real subfield $\Q(\zeta_{15}+\zeta_{15}^{-1})$ of $\Q(\zeta_{15})$.
It is a root of an irreducible polynomial of degree four whose integer coefficients have up to $293$ digits.
We can also compute $M$ and $M'$ exactly in $\Q(\zeta_{15})$, after removing the common factor $(2\pi i)^{24}$.
The product $\mathcal X=M'M^{-1}$ is then exactly the rational matrix~\eqref{eq:ex-X}.
The integrality test in Section~\ref{sec:exclusion} does not require an a priori rationality theorem for $\mathcal X$.

The exponent matrix~\eqref{eq:ex-Lambda} satisfies the trace condition.
By Lemma~\ref{lem:bijective}, it is therefore bijective, and~\eqref{eq:ex-Xi} is the fundamental matrix of $\rho$.
We did not need a numerical check of the relation $\Xi(-1/\tau)=S'\,\Xi(\tau)$.
The combination with a vanishing leading vector contains in its $j$-th row only the powers $q^{\Lambda_j+1}$ and higher.
By the proof of Lemma~\ref{lem:bijective}, it vanishes.
It is a linear identity between the columns of the two products.

Once the fundamental matrix is known, we proceed as in Section~\ref{sec:review-rh}.
The recursion~\eqref{eq:recursion} gives the higher coefficients $\Xi[n]$ from $\mathcal X$.
Every character vector is then $\chi=\Xi P(x)$ as in~\eqref{eq:XiP}.
We ask for which integer points $x$ every state count $a_{i,n}$ is a non-negative integer.
Since $\Xi$ now belongs to $\rho$ by construction, we can answer it at every order with two finite tests, which we describe in Section~\ref{sec:exclusion}.
Before that, we check $\mathcal X$ in three ways.

The last row of~\eqref{eq:ex-X} provides a first check.
By the bijectivity of $\Lambda$, a vector-valued modular function with the standard exponents $\Lambda_{\rm std}$ of~\eqref{eq:ex-Lambda-std} and the leading coefficients $a_0$, $a_1$ and $a_2$ in the first three rows is $\Xi\,(a_0,a_1,a_2,0)^t$.
By~\eqref{eq:ex-Xi} and~\eqref{eq:ex-X}, it takes the form
\begin{align}
\Xi\begin{pmatrix}a_0\\a_1\\a_2\\0\end{pmatrix}
&=q^{\Lambda_{\rm std}}\left(\begin{pmatrix}a_0\\a_1\\a_2\\a_0+\frac35\,a_1-\frac15\,a_2\end{pmatrix}+O(q)\right)\,.
\label{eq:ex-a3}
\end{align}
The leading vectors at the standard exponents thus obey one linear relation.
They never span $\C^4$, in agreement with the failure of the trace condition.
The matrix~\eqref{eq:ex-X} also satisfies the Riemann--Hilbert equations of Appendix~\ref{sec:algorithm} exactly.

A second check is the first column of $\Xi$,
\begin{align}
\Xi\,e_0&=\frac{E_4^2}{\eta^{16}}\,(e_0+e_3)\,.
\label{eq:ex-checks}
\end{align}
The vector $e_0+e_3$ and the scalar function $E_4^2/\eta^{16}$ are both invariant under $S$ and acquire the phase $\e^{2\pi i/3}$ under $T$.
The right-hand side is thus a vector-valued modular function for $\rho$.
It starts with $q^{-2/3}$ in rows $0$ and $3$.
In row $0$, this is the power $q^{\Lambda_0}$.
In row $3$, it lies one power above $q^{\Lambda_3}$.
Its leading vector is therefore $e_0$.
The identity then follows from the bijectivity of $\Lambda$.
Comparing it with~\eqref{eq:ex-Xi} and using $E_4^2/\eta^{16}=q^{-2/3}\big(1+496q+O(q^2)\big)$, one recovers the first column $(496,0,0,1)^t$ of~\eqref{eq:ex-X}.
This check does not use the Eisenstein series of level $15$ and is thus independent of the construction.
The identity~\eqref{eq:ex-checks} also gives the first column of every coefficient $\Xi[n]$ in closed form.

A third check uses the theory $(G_2)_1\otimes(F_4)_1\otimes(E_8)_1$ that realizes the datum.
It has $c=16$ and $(h_0,h_1,h_2,h_3)=(0,\frac25,\frac35,1)$.
Its ground dimensions in the first three rows are $1$, $7$ and $26$.
Here $7$ and $26$ are the dimensions of the smallest nontrivial representations of $G_2$ and $F_4$.
According to~\eqref{eq:XiP}, one can express its character vector as follows,
\begin{align}
\Xi\begin{pmatrix}1\\7\\26\\0\end{pmatrix}
&=q^{\Lambda}\left(\begin{pmatrix}1\\7\\26\\0\end{pmatrix}+\begin{pmatrix}314\\2134\\7111\\0\end{pmatrix}q+O(q^2)\right)\,.
\label{eq:ex-checks-XP}
\end{align}
The first three entries of the coefficient of $q$ reproduce the numbers of states of this theory at level one.
For instance, $314=14+52+248$ is the sum of the dimensions of $G_2$, $F_4$ and $E_8$.
In the last row, the coefficient of $q^{\Lambda_3+1}=q^{-2/3}$ vanishes since the last row of a character vector starts at $q^{\epsilon_3}=q^{1/3}$.

\paragraph{The character vectors}
The character vector of $(G_2)_1\otimes(F_4)_1\otimes(E_8)_1$ is one point in the family $\chi=\Xi P(x)$ for this choice of exponents.
We now ask which integer points $x$ of this family have non-negative integer coefficients.
The principal coordinates are $x_1=a_{1,0}$ and $x_2=a_{2,0}$.
We write $x=(x_1,x_2)$ and $P(x)=(1,x_1,x_2,0)^t$.
Since $s_3=2$, the last row of $\Xi P(x)$ can contain two powers below $q^{\epsilon_3}=q^{1/3}$, namely $q^{\Lambda_3}=q^{-5/3}$ and $q^{\Lambda_3+1}=q^{-2/3}$.
The vanishing last entry of $P(x)$ removes the first of them.
The second is removed by the additional constraint $(\mathcal XP(x))_3=0$ of Appendix~\ref{sec:algorithm}.
With the last row of $\mathcal X$ in~\eqref{eq:ex-X}, it reads
\begin{align}
1+\frac35\,x_1-\frac15\,x_2&=0\,.
\label{eq:ex-constraint}
\end{align}
Thus $x_2=5+3x_1$ and $x_1$ is the only free coordinate.
The recursion~\eqref{eq:recursion} meets no resonance at $n\ge2$ and gives rational coefficients $\Xi[n]$.
The state counts $a_{i,n}=(\Xi[n+s_i]P(x))_i$ are then affine functions of $x_1$.
Table~\ref{tab:ex-levels} gives the first three levels.
At $x_1=7$, its last row gives $a_{3,0}=182=7\cdot26$, the ground dimension of the last module of $(G_2)_1\otimes(F_4)_1\otimes(E_8)_1$.

The point $x_1=0$ illustrates the distinction between allowed and physical weights.
Here $h_1=2/5$, but $a_{1,0}=0$ and $a_{1,1}=2295$.
The physical lowest weight is therefore $h_1^{\mathrm{phys}}=7/5$, with ground-state degeneracy $2295$.

In Section~\ref{sec:review-rh}, semidefinite programs bound the principal coordinates.
Here we do not need them.

Non-negativity of the state counts at physical levels $n=0,1,2$ gives
linear inequalities in the principal coordinates,
\begin{equation*}
 a_{i,n}=(\Xi[n+s_i]P(x))_i\ge0,\qquad n=0,1,2.
\end{equation*}
The shift matters. In a row with $s_i=1$, stopping at matrix order
two omits $a_{i,2}$. For instance, for \atlasid{B09-00214} at
$c=331/14$ the inequalities through matrix order two leave an
unbounded direction for the exponents used in our independent check.
The physical level-two inequality in the shifted row cuts off this
direction.

Here $a_{1,0}\ge0$ and $a_{3,0}\ge0$ already restrict the integer points to the box $0\le x_1\le14$ with $15$ points.
The entries of Table~\ref{tab:ex-levels} are integers for integer $x_1$.
This does not yet settle the higher levels since the coefficients of $\Xi$ have denominators.
We settle them, and the positivity at every order, in Section~\ref{sec:exclusion}.

\begin{table}[t!]
\centering\small
\begin{tabular}{@{}ccccc@{}}
\toprule
$i$ & $h_i$ & $a_{i,0}$ & $a_{i,1}$ & $a_{i,2}$ \\
\midrule
$0$ & $0$   & $1$         & $139+25x_1$    & $19364+325x_1$ \\
$1$ & $2/5$ & $x_1$       & $2295-23x_1$   & $135150-436x_1$ \\
$2$ & $3/5$ & $5+3x_1$    & $5795+188x_1$  & $266350+1754x_1$ \\
$3$ & $1$   & $357-25x_1$ & $50388-325x_1$ & $1530663-2375x_1$ \\
\bottomrule
\end{tabular}
\caption{The state counts $a_{i,n}$ of $\chi=\Xi P(x)$ at the first three levels as functions of $x_1$.}
\label{tab:ex-levels}
\end{table}

\paragraph{Completeness at fixed modular data}
For a datum treated as above, the relation
$\Xi(-1/\tau)=S'\,\Xi(\tau)$ holds by construction.
Once the trace condition~\eqref{eq:trace} is satisfied,
Lemma~\ref{lem:bijective} therefore applies directly.

For $1<c<16$ we use this construction to verify the
fundamental matrix obtained in
Section~\ref{sec:review-rh}. Working in the same
ordered basis and with the same exponent matrix
$\Lambda$, we compare the characteristic matrices
and all resonant entries of the recursion.
As shown in Appendix~\ref{sec:algorithm}, these
finitely many identities imply equality of the
two fundamental matrices to all orders. We verified the characteristic matrices in all $1{,}120$ spaces
below $c=16$. In $81$ of these spaces we also checked a total of
$90$ resonant entries, all at order $n=2$.

For $16\le c<24$ we use the Eisenstein construction directly.
For each of the $613$ spaces the enumeration fixes a single
bijective $\Lambda=\diag(\epsilon_i-s_i)$ as in
Appendix~\ref{sec:algorithm}. The standard exponents have the
required trace in $315$ spaces. In the other $298$ we lower the
trace by one, two or three units in $239$, $55$ and $4$ spaces,
respectively. In the $c=16$ example we used~\eqref{eq:ex-Lambda},
with $s=(0,0,0,2)$.

The independent rank check allows a different choice of the
non-negative shifts $s_i$ satisfying~\eqref{eq:trace}. In every
space the leading matrix had rank $d$, establishing that a
bijective exponent matrix exists. For any such choice, the
conditions $(\Xi[n]P)_i=0$ for $0\le n<s_i$ recover precisely the
functions with the prescribed lowest allowed powers. The check
therefore verifies the existence of a complete parametrization.
It does not compare the $613$ individual matrices used in the
enumeration or recheck the integer counts.

For all $613$ upper-window spaces we independently verified that
the inequalities at physical levels zero through two, together with
the vacuum normalization and the vanishing of the forbidden powers,
bound the principal coordinates. Exact rational linear combinations
of these inequalities give upper bounds on all $4{,}107$ entries
$P_j$ with $s_j=0$ across the survey. Each such entry is a non-negative
state count, and the remaining entries vanish. Since the principal
coordinates are linear in $P$, this bounds the search in every space.
The higher truncation in Appendix~\ref{app:highlevels} serves a
separate purpose, namely to bound the error in the positivity estimate.

Integrality is imposed as
a system of congruences on $x$, from all levels
up to the cutoff~\eqref{eq:ex-cutoff}. The finite positivity check
uses $\Xi[r]$ through $r=2000$. Since $r=n+s_i$, this covers
$0\le n\le2000-s_i$ in row $i$. The first level left to the
analytic bound~\eqref{eq:ex-bound} has
\begin{equation*}
 t_i^{\rm next}=h_i+2001-s_i-\frac{c-1}{24}.
\end{equation*}
The two checks cover every level if $t_i^{\rm next}\ge t_{0,i}$,
where $t_{0,i}$ is the threshold of Proposition~\ref{prop:finite-positivity}
for that row. If necessary, one extends the finite check to this threshold.
A state of weight $(c-1)/24$ is treated there as one more light state.

\subsection{Consistency and exclusion}
\label{sec:exclusion}

We first show how finitely many coefficient checks certify integrality and Virasoro positivity at every order.
We then ask whether the resulting admissible vectors can support a consistent current algebra.
Finally, we compare the candidates with known theories.
Table~\ref{tab:test-map} summarizes where each condition enters.
Each exclusion has an exact justification, such as a coefficient that fails a necessary condition, a linear relation, a dual certificate or an exhaustive finite search.
The sampled checks with modular linear differential equations serve only to verify the computation.

\begin{table}[!htbp]
\centering\small
\renewcommand{\arraystretch}{1.15}
\setlength{\tabcolsep}{4pt}
\begin{tabular}{@{}>{\raggedright\arraybackslash}p{.235\linewidth}>{\raggedright\arraybackslash}p{.455\linewidth}>{\raggedright\arraybackslash}p{.25\linewidth}@{}}
\toprule
Test & Input and constraint & Application in the survey \\
\midrule
Integrality and positivity & A finite coefficient check and a bound on the tail of each row certify admissibility. & All three windows \\
\midrule
Bounds on currents & Dimensions of consecutive levels and the central charge constrain $\dim V_1$. & Separate test for \mbox{$16\le c<24$} \\
Current algebra & The vacuum and the other modules must accommodate the currents and their descendants. & All three windows \\
Weight two & Modular covariance and unitarity constrain the second moments of charges. & All three windows \\
Integer index & The moments must be indices of representations of the allowed dimensions. & All three windows \\
\midrule
Gluing & Pairing with a conjugate theory must give an allowed holomorphic character. & Known partners, plus self-gluing for self-conjugate data at $c=12$ \\
Commutants & Embeddings of the partner's current algebra must reproduce the weight-one states. & Suitable partners at \mbox{$8<c<16$} \\
\bottomrule
\end{tabular}
\caption{Tests for admissibility, candidacy and viability, grouped in that order. The last group depends on the available partners and the categorical pairing described in Section~\ref{sec:gluing}.}
\label{tab:test-map}
\end{table}

\subsubsection{Certification of admissible characters}
\label{sec:certify}

\paragraph{Integrality at every order} The order of $T$ controls how far we must expand a character vector to establish integrality of every coefficient.

\begin{prop}[Finite integrality test]\label{prop:finite-integrality}
Let $\chi=\Xi P(x)$ be a character vector with $c<24$ constructed as in Section~\ref{sec:exact}.
Let $N\ge2$ be the order of the character matrix $T$ and set
\begin{equation}
 I_N=\big|SL(2,\Z_N)/\{\pm I\}\big|=
 \begin{cases}
  6 & (N=2),\\[2pt]
  \displaystyle\frac{N^3}{2}\prod_{p\mid N}\Big(1-\frac1{p^2}\Big) & (N\ge3),
 \end{cases}
 \label{eq:ex-IN}
\end{equation}
where $p$ runs over the prime divisors of $N$.
If $a_{i,n}$ is integral for every row $i$ and every level $n$ satisfying
\begin{align}
 h_i+n-\frac{c}{24}&\le\frac{I_N}{N}-1,
 \label{eq:ex-cutoff}
\end{align}
then all coefficients of $\chi$ are integers.
\end{prop}

To see the origin of the cutoff, multiply $\chi_i$ by $\Delta$.
This gives a form of weight twelve for $\Gamma(N)$.
The product over the $I_N$ cosets, with multiplicities, has level one and
weight $12I_N$. Among the factors are the $N$ translates of
$\Delta\chi_i$, which agree up to roots of unity. Their common
order of vanishing accounts for the factor $1/N$ in the cutoff.
Appendix~\ref{app:integrality} gives the proof, including the
rationality argument and the reduction at primes dividing $N$.

In the example of Section~\ref{sec:exact}, one has $I_{15}=1440$ and $I_{15}/15=96$.
With $c/24=\frac23$, the cutoff~\eqref{eq:ex-cutoff} selects the levels up to $95$ in the first three rows.
In the last row, $h_3-\frac{c}{24}=\frac13$ and the cutoff selects the levels up to $94$.
We find that in this range every $a_{i,n}$ is an affine function of $x_1$ with integer coefficients.
Hence all $15$ points of the box have integer coefficients at every order.

The only space in the survey with $N=2$ is \atlasid{B04-00007} at
$c=12$. Since $-I=I$ modulo two, $I_2=6$ and $I_2/2-1=2$.
Here the three nonvacuum coordinates satisfy $x_1+x_2+x_3=24$.
For all $\binom{26}{2}=325$ non-negative integer triples the expansion
through the cutoff is
\begin{equation*}
 q^{1/2}\chi_0=1+276q+11202q^2+\cdots,\qquad
 \chi_i=x_i+2048q+49152q^2+\cdots\quad(1\le i\le3).
\end{equation*}
Thus the same criterion proves integrality in this exceptional case.

\paragraph{Positivity at every order}
The vacuum contribution after an $S$ transformation grows faster
than the other terms in the integral for $b_{i,n}$. This gives
a positivity threshold uniform over the box of principal coordinates.
Write
\begin{align}
t_{i,n}&=h_i+n-\frac{c-1}{24}\,.
\label{eq:ex-t}
\end{align}
For $t_{i,n}\ge4$, Appendix~\ref{app:highlevels} gives the bound
\begin{align}
b_{i,n}&\ge\frac{S_{i0}}{\sqrt{2t_{i,n}}}\,\exp\Big(4\pi\sqrt{\frac{(c-1)\,t_{i,n}}{24}}\Big)\,\big(1-Q_i(t_{i,n})\big)
\label{eq:ex-bound}
\end{align}
at every point $x$ of the box. Here and below the box is
restricted to points satisfying the vacuum normalization and the
linear constraints that remove all powers below $q^{\epsilon_i}$.
The function $Q_i$ defined in~\eqref{eq:ex-Q} bounds the error relative to the growing
vacuum contribution. Its monotonicity in the range~\eqref{eq:ex-range} gives the following finite criterion.

\begin{prop}[Finite positivity test]\label{prop:finite-positivity}
For each row $i$, choose an integer $t_0$ such that
\begin{equation*}
 t_0\ge\max\left\{4,\frac{54}{\pi^2(c-1)}\right\},
 \qquad Q_i(t_0)<1.
\end{equation*}
Then $b_{i,n}>0$ at every point of the box whenever $t_{i,n}\ge t_0$.
It suffices to check $b_{i,n}\ge0$ at the finitely many remaining levels in each row.
\end{prop}
Indeed, $Q_i(t)\le Q_i(t_0)<1$ for $t\ge t_0$, so the right-hand side of~\eqref{eq:ex-bound} is positive.
Non-negative Virasoro multiplicities also imply non-negative state counts.

\begin{table}[t!]
\centering\small
\setlength{\tabcolsep}{5pt}
\begin{minipage}[b]{0.47\textwidth}
\centering
\begin{tabular}{@{}cccc@{}}
\toprule
$n$ & $b_{0,n}$ & leading term & difference \\
\midrule
$2$ & $19224$     & $19103.1$     & $+0.63\,\%$ \\
$3$ & $564842$    & $565364.3$    & $-0.092\,\%$ \\
$4$ & $8980101$   & $8978128.5$   & $+0.022\,\%$ \\
$5$ & $98855316$  & $98860920.2$  & $-0.0057\,\%$ \\
$6$ & $848541595$ & $848526363.7$ & $+0.0018\,\%$ \\
\bottomrule
\end{tabular}
\par\vspace{0.4em}
(a)
\end{minipage}\hfill
\begin{minipage}[b]{0.47\textwidth}
\centering
\begin{tabular}{@{}ccccc@{}}
\toprule
$i$ & $t_{i,n}$ & $t_0$ & $Q_i(t_0)$ & levels left \\
\midrule
$0$ & $n-5/8$  & $10$ & $0.744$ & $n\le10$ \\
$1$ & $n-9/40$ & $8$  & $0.893$ & $n\le8$ \\
$2$ & $n-1/40$ & $8$  & $0.893$ & $n\le8$ \\
$3$ & $n+3/8$  & $7$  & $0.789$ & $n\le6$ \\
\bottomrule
\end{tabular}
\par\vspace{0.4em}
(b)
\end{minipage}
\caption{Part~(a) compares the Virasoro multiplicities $b_{0,n}$ of the vacuum row at $x_1=0$ with the leading term~\eqref{eq:ex-cardy} in the example of Section~\ref{sec:exact}. The last column gives $b_{0,n}$ minus the leading term, divided by $b_{0,n}$. Part~(b) lists the exponents $t_{i,n}$, the thresholds $t_0$ and the values $Q_i(t_0)$ of the four rows. The levels in the last column have $t_{i,n}<t_0$ and require a separate check.}
\label{tab:ex-positivity}
\end{table}

Let us now turn to the example of Section~\ref{sec:exact}, where $(c-1)/24=5/8$.
We first compare the exact Virasoro multiplicities with the leading term~\eqref{eq:ex-cardy}.
Table~\ref{tab:ex-positivity}(a) gives this comparison in the vacuum row at $x_1=0$ for $n=2,\dots,6$.
Among the $15$ integer points, the relative difference is smallest in magnitude at $x_1=0$ at each level shown.
On the other hand, it is $18\,\%$ at level two when $x_1=14$.

We next apply the bound~\eqref{eq:ex-bound} on the box.
The four rows have $t_{i,n}=n-5/8$, $n-9/40$, $n-1/40$ and $n+3/8$.
Thus no state has $t_{i,n}=0$.
The light states are the states of weights $2/5$ and $3/5$, with $t_{1,0}=-9/40$ and $t_{2,0}=-1/40$.
Their multiplicities $x_1$ and $x_2$ are at most $14$ and $47$ on the box.
Table~\ref{tab:ex-positivity}(b) lists the thresholds $t_0$ and the levels below $t_0$.
For instance, in the vacuum row one finds $Q_0(10)=0.744$.
The bound~\eqref{eq:ex-bound} then gives $b_{0,n}>0$ for $n\ge11$.
We notice that most of $Q_0(10)$ comes from the fourth term of~\eqref{eq:ex-four}.

We finally consider the levels below the critical levels $t_0$ 
in the last column of Table~\ref{tab:ex-positivity}(b).
We have checked $b_{i,n}\ge0$ exactly at these levels for the $15$ integer points.
As a check, expanding through $\Xi[2000]$ gives $b_{i,n}\ge0$
through $n=2000$ in the first three rows and $n=1998$ in the last.
Hence all $15$ points have non-negative integer coefficients and non-negative Virasoro multiplicities at every order.

\subsubsection{Constraints from the current algebra}
\label{sec:intrinsic-tests}

An admissible vector need not be realized by a VOA.
Suppose that $V$ is a strongly rational unitary VOA of central charge $c>1$ with the given characters.
Write $\mathfrak g=V_1=\bigoplus_j\mathfrak g_j\oplus\mathfrak a$ for its current algebra, with simple ideals $\mathfrak g_j$ and abelian part $\mathfrak a$, and let $n_1=a_{0,1}=\dim V_1$.
We first ask how many states the currents must produce one level above the lowest states of a module.

\begin{prop}[Room for the currents]\label{prop:room}
For each row $i$, let $n_0=n_i^{(0)}$ be the first level with $a_{i,n_0}>0$.
The dimension of the next level satisfies
\begin{align}
 a_{i,n_0+1}&\ge a_{i,n_0}\,\max\big(0,\,\dim\mathfrak g-a_{i,n_0}^2+1\big).
 \label{eq:ex-room}
\end{align}
\end{prop}

This bound involves only coefficients of the character vector and requires no enumeration of possible Lie algebras.

The bound follows from the current algebra.
The modes $J^a_m$ of the currents $J^a(z)$ in $V_1$ obey
\begin{align}
[J^a_m,J^b_n]&=if^{ab}{}_c\,J^c_{m+n}+m\,k^{ab}\,\delta_{m+n,0}\,.
\label{eq:ex-JJ}
\end{align}
Here the matrix $k^{ab}$ is positive definite since $V$ is unitary.
The zero modes $J^a_0$ map the $a_{i,n_0}$ lowest states $\ket{w_\alpha}$ to each other.
Since $\mathfrak g_j$ is simple, it acts on these states either trivially or faithfully.
Its matrices are traceless, because $[\mathfrak g_j,\mathfrak g_j]=\mathfrak g_j$.
The simple factors that act faithfully thus have total dimension at most $a_{i,n_0}^2-1$.
Hence at least $\dim\mathfrak g-a_{i,n_0}^2+1$ currents belong to $\mathfrak a$ or to a simple factor that acts trivially.
For two such currents $J^a$ and $J^b$, \eqref{eq:ex-JJ} gives
\begin{align}
J^b_1\,J^a_{-1}\ket{w_\alpha}&=k^{ab}\ket{w_\alpha}\,.
\label{eq:ex-room-norm}
\end{align}
Indeed, $J^b_1$ annihilates the lowest states.
The commutator term also drops out, since $[J^b,J^a]$ either vanishes or is a current that acts trivially.
Hence the states $J^a_{-1}\ket{w_\alpha}$ have the matrix of inner products $k^{ab}\delta_{\alpha\beta}$.
Since this matrix is positive definite, these states are linearly independent.
Their number gives the bound~\eqref{eq:ex-room}.

In the example of Section~\ref{sec:exact}, only the $i=1$ row gives a condition on the box.
With the entries of Table~\ref{tab:ex-levels}, the bound~\eqref{eq:ex-room} for this row reads
\begin{align}
x_1\,\big(140+25x_1-x_1^2\big)&\le2295-23x_1
\label{eq:ex-room-ex}
\end{align}
for $x_1\ge1$.
It holds for $1\le x_1\le7$ and fails for $8\le x_1\le14$.
For $x_1=0$, the lowest states of this row lie at level one.
The bound is then empty. At $x_1=7$, the bound now reads $1862\le2134$, which corresponds to the theory $(G_2)_1\otimes(F_4)_1\otimes(E_8)_1$.
Among its $314$ currents, at most $48$ can act on the $7$ lowest states.
The bound counts the states $J^a_{-1}\ket{w_\alpha}$ made from the other $314-48=266$ currents.
Hence, there are $266\times7=1862$ such states. 
In fact only the $14$ currents of $G_2$ act on the $7$ lowest states.
The $300$ currents of $F_4$ and $E_8$ act trivially on them and give $300\times 7 = 2100$  of the $2134$ states.
At $x_1=8$, the bound requires $2208$ states at level one.
The character vector has only $2111$.
Hence, the $8$ points with $0\le x_1\le7$ remain.

\paragraph{The weight-one Lie algebra} Each simple ideal $\mathfrak g_j$ of the reductive Lie algebra $V_1$ generates an affine VOA of positive integer level $k_j$ inside $V$ \cite{DongMason:reductive,DongMason:levels}. The subalgebra generated by $V_1$ has central charge $c_{\mathfrak g}+\dim\mathfrak a$, with the Sugawara central charge $c_{\mathfrak g}=\sum_jk_j\dim\mathfrak g_j/(k_j+h^\vee_j)$, and its commutant in $V$ has central charge
\begin{equation}
	c'=c-c_{\mathfrak g}-\dim\mathfrak a\ \ge0.
	\label{eq:cprime}
\end{equation}
First, the operator $L_{-1}$ is injective on a module of positive weight and on the vacuum module above weight zero, so $a_{i,n+1}\ge a_{i,n}$, for $n\ge1$ on the vacuum row; we treat this inequality as part of the current-algebra test. Then the \emph{current-algebra test} enumerates the possible algebras: every reductive $\mathfrak g$ with $\dim\mathfrak g=n_1$, rank at most $c$ and $c_{\mathfrak g}+\dim\mathfrak a\le c$, with every simple factor at every level. For each of them it checks four necessary conditions.
\begin{enumerate}[leftmargin=2em,itemsep=2pt,topsep=4pt]
	\item The commutant is unitary: $c'=0$, $c'=1-6/(m(m+1))$ for an integer $m\ge3$ \cite{FriedanQiuShenker:1984}, or $c'\ge1$.
	\item \emph{Vacuum.} The vacuum module of $V$ contains the affine vacuum module, times the Fock space of $\mathfrak a$, times the Virasoro vacuum module of the commutant. Each $a_{0,n}$ is therefore at least the coefficient of $q^n$ in the product of their characters.
    \item \emph{Top spaces.} For each simple factor, the ground space
must decompose into finite-dimensional representations whose highest weights
are integrable at its level. Their Sugawara weights are at most
$h_i^{\mathrm{phys}}=h_i+n_i^{(0)}$, and their dimensions must sum to the
ground-state multiplicity. Checking one factor at a time can miss an
obstruction to a simultaneous action of all the factors.
	\item \emph{First descendants.} Suppose that a simple factor $\mathfrak g_j$ acts trivially on the lowest states of a module other than the vacuum module, and let $r$ be their number. As in the proof of~\eqref{eq:ex-room}, the modes $J^a_{-1}$ of $\mathfrak g_j$ and $L_{-1}$ map them to linearly independent states. So the next level has at least $r\,(\dim\mathfrak g_j+1)$ states.
\end{enumerate}
The character vector is excluded when the list of possible algebras is complete and every algebra fails one of the conditions. In this preliminary test we list the levels $k_j\le64$ one by one and represent all higher levels of a simple factor by a single entry. An algebra with such an entry, or with more than $10^5$ integrable modules, is tested only against the first two conditions. A list of more than $20{,}000$ algebras is treated as incomplete. These limits can only weaken the test.

\paragraph{The number of currents} The condition $c_{\mathfrak g}+\dim\mathfrak a\le c$ alone limits the number of currents. For $12\le c<24$ it implies
\begin{equation}
	n_1\le\frac{m(m-1)}{2},\qquad m=\lfloor2c\rfloor.
	\label{eq:ex-dim}
\end{equation}
The right-hand side is the dimension of $\mathfrak{so}(m)$, whose affine VOA at level one has central charge $m/2\le c$. We have checked, by an optimization over all simple factors, that no reductive Lie algebra allowed by the condition has a larger dimension. For $c<12$ the bound can fail: $(E_8)_1$ has $248$ currents at $c=8$, while~\eqref{eq:ex-dim} would allow only $120$. A vector that violates~\eqref{eq:ex-dim} has no possible algebra, so the current-algebra test excludes it as well. We therefore apply~\eqref{eq:ex-dim} separately only at $16\le c<24$, together with~\eqref{eq:ex-room}. 

\paragraph{The weight-two test} 
Knowing the number of states at each level also constrains the charges they can carry.
We use the modular transformation of the second moments of these charges to test each proposed simple factor of $V_1$.
Consider a simple factor $\mathfrak g_j$ of $V_1$ at level $k_j$.
Let $H(z)$ be a current of $\mathfrak g_j$ in a Cartan subalgebra, normalized by $H(z)H(w)\sim k_j/(z-w)^2$.
The corresponding charge of a state is given by the eigenvalue of the zero mode $H_0$.
We define $v_{i,n}(j)$ as the sum of the squared charges of the $a_{i,n}$ states at level $n$ of ${\cal H}_i$.
It is the second moment of the charges at this level and measures how widely they spread.
By symmetry, it does not depend on the choice of $H$.
We can express these numbers as the coefficients of
\begin{align}
F_i(\tau)&=\tr_{{\cal H}_i}H_0^2\,q^{L_0-c/24}\nonumber\\
&=\sum_{n\ge0}v_{i,n}(j)\,q^{h_i+n-c/24}\,.
\end{align}
Unitarity bounds the second moment at each level,
\begin{align}
0\le v_{i,n}(j)&\le\frac{2\,(k_j+h^\vee_j)}{\dim\mathfrak g_j}\Big((h_i+n)\,a_{i,n}-c_{\mathfrak g_j}\sum_{m=1}^n\sigma_1(m)\,a_{i,n-m}\Big)\,,
\label{eq:t-bounds}
\end{align}
with the central charge $c_{\mathfrak g_j}=k_j\dim\mathfrak g_j/(k_j+h^\vee_j)$ of $\mathfrak g_j$ and the divisor sum $\sigma_1(m)=\sum_{d|m}d$.
The upper bound holds because the energy of a state is at least its Sugawara energy under $\mathfrak g_j$ in a unitary theory, $L_0\ge L_0^{\mathrm S}$.
The Sugawara energy has two parts,
\begin{align}
L_0^{\mathrm S}&=\frac{1}{2(k_j+h^\vee_j)}\sum_{a=1}^{\dim\mathfrak g_j}\Big(J^a_0J^a_0+2\sum_{\ell\ge1}J^a_{-\ell}J^a_{\ell}\Big)\,.
\label{eq:w2-sugawara}
\end{align}
Here the currents $J^a$ of $\mathfrak g_j$ are orthogonal to each other and normalized as $H$.
On level $n$, the first term of~\eqref{eq:w2-sugawara} gives $\dim\mathfrak g_j\,v_{i,n}(j)/(2(k_j+h^\vee_j))$, since each of the $\dim\mathfrak g_j$ currents has the same second moment.
On the other hand, the oscillator term contributes $c_{\mathfrak g_j}$ times the sum in~\eqref{eq:t-bounds}. Note that the vacuum module has $v_{0,0}(j)=0$ and $v_{0,1}(j)=2h^\vee_j$, the second moment of the adjoint representation.
The top-space condition of the current-algebra test gives rise to more conditions.
If only the trivial representation of $\mathfrak g_j$ fits into the lowest states of ${\cal H}_i$ at level $n$, then $v_{i,n}(j)=0$.
On the next level the modes $J^a_{-1}$ give $a_{i,n}$ independent copies of the adjoint representation.
Hence there $a_{i,n+1}\ge a_{i,n}\dim\mathfrak g_j$ and $v_{i,n+1}(j)\ge2h^\vee_j\,a_{i,n}$.
In our runs, these conditions on the lowest states are the strongest part of the test.

Modular covariance relates the moments at different levels. To exhibit these relations, define
\begin{align}
G_i(\tau)&=F_i(\tau)-\frac{k_j}{12}\,E_2(\tau)\,\chi_i(\tau)\,.
\label{eq:F2}
\end{align}
Here $E_2(\tau)=1-24\sum_{n\ge1}\sigma_1(n)q^n$ is the quasi-modular Eisenstein series.

\begin{prop}[Modular constraint on charge moments]\label{prop:charge-moments}
If $V_1$ contains a simple factor $\mathfrak g_j$ at level $k_j$, then the vector $G$ defined in~\eqref{eq:F2} is a weakly holomorphic modular form of weight two for the character representation. Its components satisfy $G_i\in q^{h_i-c/24}\C[[q]]$, and
\begin{align}
 G(-1/\tau)&=\tau^2 S\,G(\tau).
 \label{eq:w2-GS}
\end{align}
The moments recovered from $F=G+(k_j/12)E_2\chi$ obey~\eqref{eq:t-bounds}, with $v_{0,0}(j)=0$ and $v_{0,1}(j)=2h^\vee_j$.
\end{prop}

To derive the transformation law~\eqref{eq:w2-GS}, introduce a chemical potential $z$ for the charge and consider the characters
\begin{align}
\mathcal Z_i(\tau,z)&=\tr_{{\cal H}_i}q^{L_0-c/24}\,\e^{2\pi izH_0}\,,
\end{align}
which transform according to the Jacobi law~\cite{KrauelMason:2015}.
For the long-root $\mathfrak{su}(2)$ we may take $H=\sqrt2\,J^3$.
The coroot $\sqrt2\,H=2J^3$ has integral charges and Jacobi index $k_j$.
Rescaling its chemical potential to $z/\sqrt2$ gives
\begin{align}
\mathcal Z(-1/\tau,z/\tau)&=\e^{\pi ik_jz^2/\tau}\,S\,\mathcal Z(\tau,z)\,.
\end{align}
At order $z^2$, it leads to 
\begin{align}
F(-1/\tau)&=\tau^2S\,F(\tau)-\frac{ik_j\tau}{2\pi}\,S\,\chi(\tau)\,.
\label{eq:w2-FS}
\end{align}
Since
\begin{align}
E_2(-1/\tau)&=\tau^2E_2(\tau)+\frac{12\tau}{2\pi i}\,,
\end{align}
one can verify that $G(\tau)$ satisfies~\eqref{eq:w2-GS}.

Applying~\eqref{eq:w2-GS} twice gives $CG=G$, so we can
again reduce to $S'$. We denote by $M_2(\rho)$ the space of weight-two forms for
$\rho$ holomorphic on $\mathbb H$ with row $i$ in
$q^{\epsilon_i}\C[[q]]$. This convention allows negative powers
when $\epsilon_i<0$. For the choices $s_i\ge0$ in our survey,
Appendix~\ref{sec:algorithm} gives a complete
basis in~\eqref{eq:w2-basis} and shows that the first two orders
in the $\Lambda$ expansion determine the form.
At fixed $\chi$, each $v_{i,n}(j)$ is affine in the coordinates
of $G$. Imposing~\eqref{eq:t-bounds}, the vacuum values and the
ground-space conditions at any finite set of levels gives a linear program.
If it has no solution, $V_1$ has no simple factor $\mathfrak g_j$ at level $k_j$.
For $c_{\mathfrak g_j}<c$, the upper bound in~\eqref{eq:t-bounds} becomes less restrictive at high levels.
At sufficiently large $n$, the growth of $v_{i,n}(j)$ and $a_{i,n}$ follows from the $S$ transformation, as in the Cardy formula~\cite{Cardy:1986}.
Since $v_{0,0}(j)=0$, the last term of~\eqref{eq:w2-FS} dominates and the second moment per state grows as
\begin{align}
\frac{v_{i,n}(j)}{a_{i,n}}&\simeq\frac{k_j}{\pi}\sqrt{\frac{6n}{c}}\,.
\label{eq:w2-cardy}
\end{align}
The upper bound in~\eqref{eq:t-bounds} per state grows faster, as $2k_j\,(1/c_{\mathfrak g_j}-1/c)\,n$, when $c_{\mathfrak g_j}<c$.

For an ideal $I$ of $V_1$ with Sugawara central charge $c_I$, write
$(U_I)_i=\tr_{{\cal H}_i}L_0^I q^{L_0-c/24}$ for the trace of its full
Sugawara energy and set
\begin{equation*}
 G_I=24U_I-c_I\chi.
\end{equation*}
For $I=\mathfrak g_j$, the oscillator term in~\eqref{eq:w2-sugawara}
gives $c_I(1-E_2)\chi/24$, so $G_I=(12c_I/k_j)G$.
For an abelian current of level $k$ the same calculation gives
$G_I=(12/k)(F-k E_2\chi/12)$. The contributions of orthogonal
ideals add. Thus every $G_I$ obeys the same modular and cusp
conditions as $G$.

For all of $V_1$, the central charge $c_{\mathfrak g}+\dim\mathfrak a$ of the currents is not known in advance.
The linear program restricts it to an interval.
If the interval is empty, the character vector is excluded.
Otherwise the character vector is excluded when no reductive Lie algebra passing the current-algebra test can be built from the factors, levels and sums that pass.
In practice, we treat the levels above $k_j=60$ as one class.
Every infeasible linear program is proved by an exact rational dual vector.
It gives an inequality that is affine in the principal coordinates $x$.
The dual vector therefore can be reused for every character vector of the space.

For a holomorphic VOA at $c=24$, Proposition~\ref{prop:charge-moments} reduces to Schellekens' relation.
Here $M_2(\rho)$ is one-dimensional and spanned by $E_4^2E_6/\Delta=q^{-1}+O(q)$, which has no constant term.
By~\eqref{eq:F2}, the constant term of $G(\tau)$ is given by $v_{0,1}(j)-\frac{k_j}{12}(a_{0,1}-24)$, with $v_{0,1}(j)=2h^\vee_j$.
The vanishing constant term then reproduces Schellekens' condition \cite{Schellekens:1993}
\begin{align}
\frac{h^\vee_j}{k_j}&=\frac{a_{0,1}-24}{24}
\label{eq:w2-schellekens}
\end{align}
for every simple factor.

As a second example, we return to the box of Section~\ref{sec:exact} at $c=16$.

In~\eqref{eq:w2-basis} the ranks of $B_3$ and $B_2$ are $3$ and $2$.
The coefficients of $q^{-5/3}$ and $q^{-2/3}$ in the last row must
vanish. These two independent conditions leave a three-dimensional
space. Writing $g_{i,n}=[q^{\epsilon_i+n}]G_i$, elimination using
\eqref{eq:ex-X} gives $g_{0,0},g_{0,1},g_{1,0}$ as coordinates and
\begin{equation*}
 66g_{0,0}+g_{0,1}+26g_{1,0}+7g_{2,0}=0.
\end{equation*}
Substituting~\eqref{eq:F2} and the state counts in
Table~\ref{tab:ex-levels} gives

\begin{align}
26\,v_{1,0}(j)+7\,v_{2,0}(j)&=6k_j\,(x_1+3)-2h^\vee_j
\label{eq:w2-ex}
\end{align}
at every point of the box.
We now look at two values of $x_1$ with the state counts of Table~\ref{tab:ex-levels}.
\begin{enumerate}[leftmargin=2em,itemsep=2pt,topsep=4pt]
\item At $x_1=4$, there are $a_{0,1}=239$ currents.
One also finds $a_{1,0}=4$ and $a_{2,0}=17$.
There are $13$ choices of a reductive Lie algebra of dimension $239$ and its levels with central charge at most $16$.
Each of them contains $\mathrm{SO}(22)$, $\mathrm{SO}(21)$ or $E_7$ at level one.
The smallest nontrivial representations of these factors have dimensions $22$, $21$ and $56$.
None of them fit into $a_{1,0}=4$ or $a_{2,0}=17$ states.
Since $\mathfrak g_j$ has to act trivially on the lowest states of both ${\cal H}_1$ and ${\cal H}_2$, the left-hand side of~\eqref{eq:w2-ex} vanishes. We then have 
\begin{align}
\frac{h^\vee_j}{k_j}&=3\,(x_1+3) = 21\,.
\label{eq:w2-ex-trivial}
\end{align}
Hence~\eqref{eq:w2-ex-trivial} would require $h^\vee_j=21$.
The dual Coxeter numbers of $\mathrm{SO}(22)$, $\mathrm{SO}(21)$ and $E_7$ are instead $20$, $19$ and $18$, respectively.
The character vector is thus excluded.
\item At $x_1=7$ the character vector is that of $(G_2)_1\otimes(F_4)_1\otimes(E_8)_1$.
The $a_{1,0}=7$ lowest states of ${\cal H}_1$ form the $\mathbf7$ of $G_2$, while the $a_{2,0}=26$ lowest states of ${\cal H}_2$ form the $\mathbf{26}$ of $F_4$.
The sums of the squared charges then become $v_{1,0}(1)=2$ and $v_{2,0}(2)=6$.
All other $v_{1,0}(j)$ and $v_{2,0}(j)$ vanish.
With $h^\vee_j=4$, $9$ and $30$, the right-hand side of~\eqref{eq:w2-ex} becomes $52$, $42$ and $0$.
This agrees with $26\cdot2=52$ for $G_2$ and $7\cdot6=42$ for $F_4$.
The factor $E_8$ acts trivially on both sets of lowest states and satisfies $\frac{h^\vee_j}{k_j}=3\,(x_1+3)=30$. The character vector thus passes.
\end{enumerate}
Among the $8$ points with $0\le x_1\le7$, the test leaves $x_1=0,1,3,7$.

\begin{prop}[Integer-index constraint]\label{prop:integer-index}
For each simple factor $\mathfrak g_j$, the second moment $v_{i,n}(j)$ is the Dynkin index of the representation carried by the states at weight $h_i+n$.
If these states decompose into multiplets of dimensions $m_r$ under the $\mathrm{SU}(2)$ associated with a long root, then
\begin{align}
 v_{i,n}(j)&=\sum_r\frac{m_r(m_r^2-1)}{6}\in\Z_{\ge0},
 \qquad \sum_r m_r=a_{i,n}.
 \label{eq:ii-mult}
\end{align}
\end{prop}

The weight-two test treats the moments as real variables.
To see why the decomposition into multiplets imposes a stronger condition, take $H=\sqrt2\,J^3$ for this $\mathrm{SU}(2)$ subalgebra.
This choice has the normalization used in~\eqref{eq:F2}.
On a multiplet of dimension $m$, summing the squared charges gives
$2\sum_{\ell=-(m-1)/2}^{(m-1)/2}\ell^2=m(m^2-1)/6$, with $\ell$ increasing in unit steps.
This is an integer since the product of three consecutive integers is divisible by six.
The singlet, doublet, triplet and quartet contribute $0$, $1$, $4$ and $10$, respectively.
In this normalization the fundamental representation of $\mathrm{SU}(N)$ has index one and the adjoint of $\mathfrak g_j$ has index $2h^\vee_j$.

The dimension of a level further restricts the possible indices.
For instance, three states split into $\mathrm{SU}(2)$ representations as $\mathbf1+\mathbf1+\mathbf1$, $\mathbf2+\mathbf1$ or $\mathbf3$.
They allow only the indices $0$, $1$ and $4$.

\paragraph{The integer-index test} We now require the moments obtained from a single form $G$ to satisfy Proposition~\ref{prop:integer-index} simultaneously across the modules.
For each pair $(\mathfrak g_j,k_j)$ we seek a single form $G$
whose moments satisfy the following necessary conditions.
\begin{enumerate}[leftmargin=2em,itemsep=2pt,topsep=4pt]
\item Every $v_{i,n}(j)$ is an integer within the bounds~\eqref{eq:t-bounds}.
\item On the vacuum module, $v_{0,0}(j)=0$ and $v_{0,1}(j)=2h^\vee_j$.
\item On the lowest level $n$ of each ${\cal H}_i$, the states form integrable representations of $\mathfrak g_j$ at level $k_j$ of conformal weight at most $h_i+n$.
Their dimensions add up to $a_{i,n}$ and their indices add up to $v_{i,n}(j)$.
\item On the higher levels, $v_{i,n}(j)$ allows a splitting~\eqref{eq:ii-mult} into multiplets.
\end{enumerate}
If no $G\in M_2(\rho)$ meets these conditions, $V_1$ has no simple factor $\mathfrak g_j$ at level $k_j$.
The character vector is then excluded when the pairs that are left cannot build a reductive Lie algebra that passes the other tests.

To exclude a pair it suffices to find an obstruction at finitely many
levels. Indeed, finitely many moments determine $G$, and each of them
ranges over a finite interval of integers. Passing a truncated test
leaves the higher levels undecided.

We test the pairs with $k_j\le60$ on the levels $n\le8$ of all modules. We impose the last two conditions when $a_{i,n}\le3{,}000$ and the upper bound in~\eqref{eq:t-bounds} is at most $20{,}000$.

As a demonstration, we consider the character vectors with two primaries at $c=23$ and $h_1=\frac34$.
They are labelled by a single number $a_{1,0}$ and have $a_{0,1}=69+10a_{1,0}$ currents.
We denote by $v_{i,n}(j)$ the index with respect to the factor $\mathfrak g_j$.
For every simple factor, the index of the lowest states of ${\cal H}_1$ is
\begin{align}
v_{1,0}(j)&=\frac{k_j\,(a_{1,0}+4)}{2}-h^\vee_j\,.
\label{eq:ii-ex}
\end{align}
This follows from modularity alone.
The characters transform in the complex conjugate of the representation of the characters $\psi_0(\tau)=q^{-1/24}(1+3q+\dots)$ and $\psi_1(\tau)=q^{5/24}(2+\dots)$ of $\mathrm{SU}(2)_1$.
Hence $\sum_i\psi_i(\tau) G_i(\tau)$ is an $SL(2,\Z)$ modular form of weight two with at most a simple pole, which should be a multiple of $E_4^2(\tau) E_6(\tau)/\Delta(\tau)$.
More precisely, one can argue that 
\begin{align}
\sum_i\psi_iG_i&=\Big(v_{0,0}(j)-\frac{k_j}{12}\Big)\,q^{-1}
+\Big[v_{0,1}(j)+3v_{0,0}(j)+2v_{1,0}(j)-\frac{k_j}{12}\big(a_{0,1}+3+2a_{1,0}-24\big)\Big]q^0+\dots
\nonumber\\
&=\Big(v_{0,0}(j)-\frac{k_j}{12}\Big)\,\frac{E_4^2(\tau)\,E_6(\tau)}{\Delta(\tau)}
\label{eq:ii-expand}
\\
&=\Big(v_{0,0}(j)-\frac{k_j}{12}\Big)\,\big(q^{-1}+0-196884\,q+\dots\big)\,.\nonumber
\end{align}
We notice that the last line of \eqref{eq:ii-expand} has no constant term.
With $v_{0,0}(j)=0$ and $a_{0,1}=69+10a_{1,0}$ this implies
\begin{align}
v_{0,1}(j)+2v_{1,0}(j)&=\frac{k_j}{12}\,\big(72+12a_{1,0}-24\big)\,.
\label{eq:ii-const}
\end{align}
Since $v_{0,1}(j)=2h^\vee_j$, one obtains~\eqref{eq:ii-ex}.

Write $t=a_{1,0}$. For $t=31,36$, the dimension $69+10t$,
the central charge bound~\eqref{eq:cprime} and non-negativity
in~\eqref{eq:ii-ex} leave only the current algebra indicated
in each case. To see this, give each simple type its minimum
level $k_j=\lceil2h_j^\vee/(t+4)\rceil$ and count each
abelian generator with dimension and central charge one.
Enumerating sums of these dimensions with total central charge
at most $23$ gives the algebras below, each already saturating
the bound. For $t=32$ we give one of the four realizations
in~\cite[Appendix~A, entries~114--117]{Mukhi:2022bte}.
We number the factors in the order written.

\begin{enumerate}[leftmargin=2em,itemsep=2pt,topsep=4pt]
\item At $a_{1,0}=32$ one possible algebra is $\mathrm{SU}(18)_1\otimes\mathrm{SO}(12)_1$, of dimension $323+66=389$.
With $h^\vee_j=18$ and $10$, \eqref{eq:ii-ex} gives $v_{1,0}(1)=0$ and $v_{1,0}(2)=8$.
A Weyl spinor of $\mathrm{SO}(12)$ has $32$ states, index $8$ and conformal weight $\frac34$ at level one.
The character vector thus passes.
\item At $a_{1,0}=31$ the algebra is $\mathrm{SU}(17)_1\otimes\mathrm{SO}(14)_1$, of dimension $288+91=379$.
With $h^\vee_j=17$ and $12$, \eqref{eq:ii-ex} gives $v_{1,0}(1)=\frac12$ and $v_{1,0}(2)=\frac{11}2$.
These are not integers.
The character vector is excluded.
\item At $a_{1,0}=36$ the algebra is $\mathrm{SO}(22)_1\otimes\mathrm{SO}(20)_1\otimes\mathrm{SU}(3)_1$, of dimension $231+190+8=429$.
With $h^\vee_j=20$, $18$ and $3$, \eqref{eq:ii-ex} gives the integers $v_{1,0}(1)=0$, $v_{1,0}(2)=2$ and $v_{1,0}(3)=17$.
The multiplet splitting~\eqref{eq:ii-mult} alone would allow index $17$, for instance from $17$ doublets and $2$ singlets. However, the representations of $\mathfrak g_j$ give a stronger condition than the $\mathrm{SU}(2)$ multiplets.
At level one, the nontrivial integrable representations of $\mathrm{SU}(3)$ are $\mathbf3$ and $\overline{\mathbf3}$, each of dimension three and index one.
Hence index $17$ needs at least $51$ states, but
there are only $36$.
The character vector is thus excluded.
\end{enumerate}

The values $t=38$ and $t=42$ are not among the $21$ candidates of the survey. They can also be excluded by hand, because the factors must act on the same ground space.
For each $\mathrm{SU}(2)_1$ factor, \eqref{eq:ii-ex} gives index
$t/2$. Only singlets and doublets are allowed, so all $t$ states
belong to doublets. With $m$ commuting such factors the ground
space is a sum of tensor products of $m$ doublets and $2^m\mid t$.
For $t=38,42$ the same enumeration of minimum levels leaves,
respectively,
\begin{equation*}
 \begin{array}{c|l}
 t & \text{possible Lie algebras at level one} \\
 \hline
 38 & A_{20}\oplus A_2\oplus\mathfrak u(1),\quad
       A_{20}\oplus A_1^{\oplus3}\\
 42 & A_{21}\oplus A_1^{\oplus2}
 \end{array}
\end{equation*}
The $A_2$ factor would require index $18$, hence at least $54$
states. The other two possibilities fail because $8\nmid38$ and
$4\nmid42$. This gives an independent exclusion of both vectors.

\paragraph{The order of the tests} For $16\le c<24$ we first apply~\eqref{eq:ex-room} and~\eqref{eq:ex-dim}.
In all three windows the current-algebra test precedes the more expensive weight-two and integer-index tests.
The admissible vectors that survive these intrinsic tests give the candidates.
For a fixed collection of tests their order can change the intermediate
counts. Changing the truncations or search limits can also change
the surviving set.

\subsubsection{Comparison with known theories and identification}
\label{sec:partner-comparison}

We now compare the candidates with the known theories of Section~\ref{sec:gluing}.
The gluing and commutant tests rely on the categorical pairing described there.
A candidate is viable if it passes every applicable comparison.
If neither a partner nor a self-gluing condition is available, every candidate in that space is viable.

\paragraph{Gluing} A candidate must glue with every known partner as in~\eqref{eq:glue}, for some matching $p$ allowed by the automorphisms of the datum. A datum that is its own conjugate, at $c=12$, is also glued with itself, $\sum_i\chi_i\chi_{p(i)}=J+N$. The candidate is excluded when no matching gives $N$ on Schellekens' list. Gluing at $s=1,2$ is automatic for an exact modular vector, as explained in Section~\ref{sec:gluing}.

\paragraph{Commutants} At $8<c<16$ a known partner can give more than the number $N$. Suppose that the partner $\widetilde V$ at $24-c$ is an affine VOA, or an extension of one without new currents. A VOA $V$ with the given characters is then the commutant of $\widetilde V$ in a holomorphic VOA $U$ of central charge $24$. The currents of $\widetilde V$ form a subalgebra $\tilde{\mathfrak g}$ of the Lie algebra $U_1$, with the same levels. There are only $69$ semisimple Lie algebras $U_1$ \cite{Schellekens:1993,vanEkerenMoellerScheithauer:2020,vanEkerenLamMoellerShimakura:2021}, so we can list all embeddings. Each embedding decomposes $U_1$ into representations of $\tilde{\mathfrak g}$. The singlets are the currents of $V$, and their number must be $n_1$. The other representations fix, for each value of $h_i$, the number of weight-one states in the modules ${\cal H}_i\otimes\widetilde{\cal H}_{p(i)}$. The candidate is excluded when no embedding gives these numbers for any matching. The test uses only states of weight one, so a candidate that passes it need not come from a VOA.

\paragraph{Independent check of the computation}\leavevmode
 On sampled vectors we fit a modular linear differential equation
to an initial segment of $\Xi P$ and compare its predictions with
withheld coefficients (Appendix~\ref{app:mlde}). We also compare
$\chi(-1/\tau)$ with $S'\chi(\tau)$ numerically. Both checks can
detect errors on the selected vectors. Completeness follows from
the matrix construction and the bounds on the principal coordinates.

\paragraph{Identification} To identify a viable candidate we seek a VOA with the prescribed characters and modular datum. The constructions we use are the known theories of Section~\ref{sec:gluing}, their tensor products and their simple-current extensions; at $c\le8$, also the commutants and orbifolds constructed in Part~II~\cite{VOAClassification:2026}. The commutants and orbifolds among the known theories are used at $c>8$ too, also as tensor factors: an example is $B'\otimes V_{E_8}$ at $c=162/13$ in Section~\ref{sec:rank6}, where $B'$ is a commutant with $c=58/13$. For a known theory or a tensor product of known theories, we compare the modular datum exactly. For simple-current extensions the survey also uses numerical
comparisons of the transformed characters. If characters are linearly
dependent, these comparisons probe only the span of the character
vectors $\chi(\tau)$. Determining the full $S$ matrix then requires
additional information, for example the resolution of fixed points
or trace functions with insertions. We treat a match based on the
numerical comparison alone as provisional. We report the status of each class of candidates in Section~\ref{sec:survey}.

\paragraph{The $c=16$ example revisited}
For \datum{B04-00042}{(G_2)_1\times(F_4)_1}, the relation $x_2=5+3x_1$ leaves a single integer parameter.
All $15$ points with $0\le x_1\le14$ are admissible.
The bound~\eqref{eq:ex-room} leaves $0\le x_1\le7$, and the weight-two test reduces these eight possibilities to
\begin{equation*}
\begin{array}{c|rrrr}
 x_1 & 0 & 1 & 3 & 7\\
 \hline
 n_1=139+25x_1 & 139 & 164 & 214 & 314
\end{array}
\end{equation*}
All four pass the integer-index test and hence are candidates. To test viability we glue to the unique
character vector of the conjugate datum at $\tilde c=8$, realized
by $(G_2)_1\otimes(F_4)_1$. Its vacuum has $66$ currents and the
modules of weights $2/5$ and $3/5$ have ground dimensions $7$ and
$26$. Opposite twists pair these two weights in reverse order.
The weight-one coefficient in~\eqref{eq:glue} is therefore
\begin{equation*}
 N=n_1+66+26x_1+7x_2=240+72x_1.
\end{equation*}
For $x_1=0,1,3,7$ this gives $N=240,312,456,744$,
respectively. All four values occur on Schellekens' list~\cite{Schellekens:1993}.
The commutant test applies only for $8<c<16$, so all four
candidates are viable.
At $x_1=7$ we recover the character vector of $(G_2)_1\otimes(F_4)_1\otimes(E_8)_1$ from Section~\ref{sec:exact}.
Its $314$ currents split as $14+52+248$, and the two nonvacuum principal coefficients are the dimensions $7$ and $26$ of the fundamental representations.

\section{Results}
\label{sec:results}
\subsection{The survey}
\label{sec:survey}

We apply the bootstrap to the $613$ pseudo-unitary modular data of ranks two through twelve in the Anyon Atlas~\cite{AnyonAtlas}.
Including the rank-one datum of $V_{E_8}$ gives $614$ data of rank at most twelve.
Among the $613$ data in our survey, $71$ have $c\le1$ in the first interval $(0,8]$, while $35$ have $c\equiv0\bmod8$ and hence no representative in $8<c<16$.
Every datum has a representative in $16\le c<24$.
These choices give $1{,}733$ character spaces in all.

Table~\ref{tab:statistics} gives the exact counts in the conventions of Table~\ref{tab:terminology}.
For example, the rank-six datum with $\mathcal D^2=6$ and $c=23$ (\atlasid{B06-00140}) admits $958{,}460$ individual vectors.
The intrinsic tests leave $796$ candidate orbits, of which $475$ are viable.

The distinction between candidates and viable candidates matters because the latter count can depend on whether the modular datum determines its modular tensor category.
This fails in general~\cite{MignardSchauenburg2021}, although no counterexample is known at rank at most twelve~\cite{NgRowellWen2025}.

\begin{table}[ht]
	\centering\small
	\begin{tabular}{@{}lrrrr@{}}
		\toprule
		central charge & spaces & admissible characters & candidates & viable candidates \\
		\midrule
		$1<c\le8$ & 542 & 971 & 597 & 596 \\
		$8<c<16$ & 578 & 1,090,897 & 6,863 & 5,582 \\
		\midrule
		$16\le c<17$ & 78 & 1,694,537 & 14,875 & 11,877 \\
		$17\le c<18$ & 77 & 13,612,893 & 39,785 & 23,080 \\
		$18\le c<19$ & 82 & 873,109,532 & 250,022 & 145,472 \\
		$19\le c<20$ & 72 & 4,044,764,654 & 1,927,229 & 1,035,325 \\
		$20\le c<21$ & 81 & 987,898,727,967 & 34,129,965 & 15,404,209 \\
		$21\le c<22$ & 77 & 3,180,140,674,910 & 141,476,051 & 111,622,163 \\
		$22\le c<23$ & 75 & 617,453,877,499,207 & 1,815,941,890 & 1,685,306,041 \\
		$23\le c<24$ & 71 & 87,347,213,787,014,327 & 20,481,656,004 & 20,448,509,984 \\
		\midrule
		$16\le c<24$ & 613 & 87,968,840,637,098,027 & 22,475,435,821 & 22,262,058,151 \\
		\midrule
		$1<c<24$ & 1,733 & 87,968,840,638,189,895 & 22,475,443,281 & 22,262,064,329 \\
		\bottomrule
	\end{tabular}
	\caption[]{The number of admissible characters, candidates and viable candidates for character spaces of rank $2\le N_P\le12$. Each choice of central charge for a datum contributes one space. Admissible characters are counted one by one, candidates and viable candidates up to the automorphisms of the datum.}
	\label{tab:statistics}
\end{table}

\begin{figure}[p]
	\centering
	\includegraphics[width=0.9\textwidth]{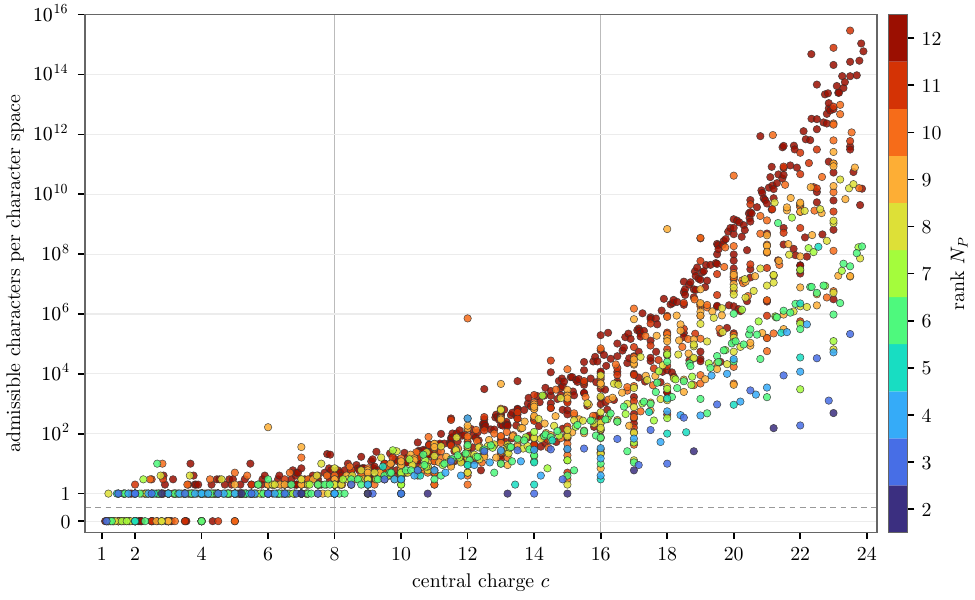}
	\caption[]{The number of admissible characters, counted one by one, on each of the $1{,}733$ character spaces with $2\le N_P\le12$ and $1<c<24$, against the central charge. The vertical scale is logarithmic, with a separate line for zero. The colour gives the rank. The vertical lines at $c=8$ and $c=16$ separate the three windows.}
	\label{fig:admissible}
	\vspace{1em}

	\includegraphics[width=0.9\textwidth]{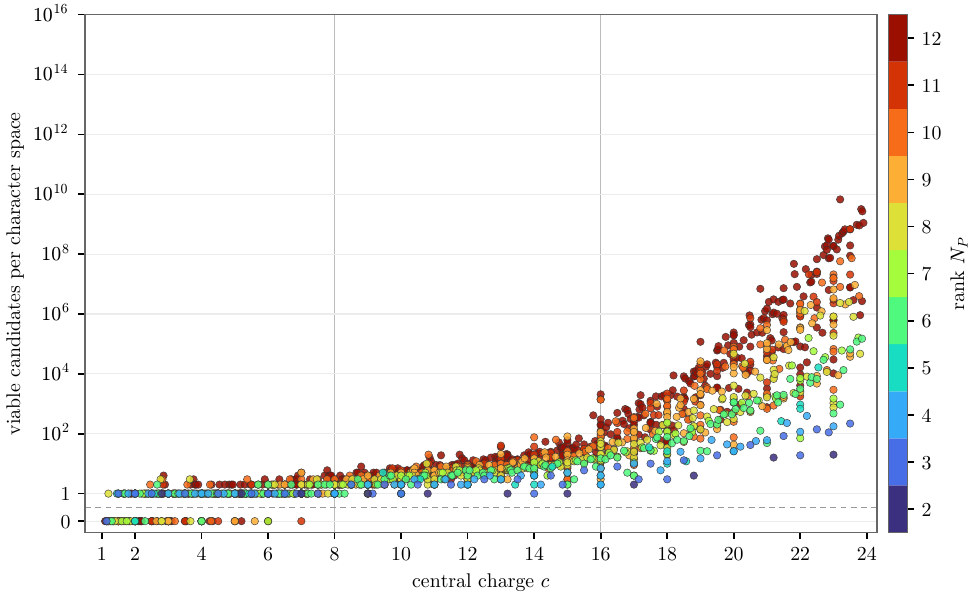}
	\caption[]{The number of viable candidates on the same character spaces, counted up to the automorphisms of the datum, with the axes and colours of Figure~\ref{fig:admissible}.}
	\label{fig:viable}
\end{figure}

Figures~\ref{fig:admissible} and~\ref{fig:viable} show the numbers of admissible characters and of viable candidates for each character space as a function of the central charge. Over the range surveyed, the upward curvature on a logarithmic
scale suggests faster than exponential growth in both counts. For $c>8$ a quadratic fit to the logarithm of either number has a positive leading coefficient at every rank from two to twelve. At rank twelve, for example, linear fits to the decimal logarithm of the number of admissible characters give a slope of $0.30$ per unit of $c$ at $8<c\le12$ and of $1.52$ at $20<c<24$. 

Some spaces lie far above the others of similar rank and central charge. Most of them have several principal coordinates whose weight $h$ equals $c/24$ or lies just below it. A heuristic argument explains why this matters. The closer $h$ is to $c/24$, the less the corresponding states contribute to the growth of the other characters, so positivity restricts their number only weakly; at $h=c/24$ they add only a constant to their character. Several such coordinates multiply the number of choices. At $c=12$, the datum \datum{B10-00189}{\mathrm{PSU}(5)_5} has six modules with $h=1/2=c/24$ and $712{,}530$ admissible vectors.
At $c=18$, the rank-nine datum with four modules at $h=3/4=c/24$ (\atlasid{B09-00144}) has $687{,}748{,}156$ admissible vectors.
After imposing the intrinsic tests and identifying vectors related by automorphisms, only $258$ candidate orbits remain in the latter space.
Symmetry also helps explain the spread in Figure~\ref{fig:admissible}.
For instance, the $720$ automorphisms of \atlasid{B10-00189} permute the six modules at $h=1/2$, and the figure counts all distinct images of each vector separately.

\paragraph{The window $1<c\le8$} Table~\ref{tab:survey8} gives the results by rank for all $542$ spaces in this window.
Of the $107$ spaces with no candidate, $96$ have no admissible vector and the intrinsic tests of Section~\ref{sec:intrinsic-tests} exclude every admissible vector in the other $11$.
These exclusions are independent of gluing and rule out a VOA of the type considered here in each of the $107$ spaces. On the $446$ data admitting a vector, the $971$ labelled vectors
form $734$ orbits under automorphisms of the datum. The intrinsic
tests leave $597$ candidate orbits on $435$ data. One of them, at $c=48/17$, does not glue with a known partner, so $596$ are viable on the same $435$ data. Part~II~\cite{VOAClassification:2026} excludes ten of these by separate arguments and identifies the other $586$, which lie on $434$ data. The loss of one datum is due to the exclusion of candidate
No.~220 at $c=26/5$, the only viable orbit on \atlasid{B09-00150}.
The $586$ orbits give $621$ character tables when the images under the automorphisms are counted separately. Part~II gives $468$ of these realizations unconditionally
and $118$ under the hypotheses stated there.

\begin{table}[!htbp]
	\centering\small
	\begin{tabular}{@{}rrrrrrrr@{}}
		\toprule
		& \multicolumn{2}{c}{data} & admissible & candidates & \multicolumn{3}{c}{viable candidates} \\
		\cmidrule(lr){2-3}\cmidrule(l){6-8}
		$N_P$ & all & without candidates & characters & & all & excluded in \cite{VOAClassification:2026} & identified (tables) \\
		\midrule
		2 & 3 & 0 & 3 & 3 & 3 & 0 & 3 (3) \\
		3 & 11 & 1 & 10 & 10 & 10 & 0 & 10 (10) \\
		4 & 17 & 0 & 17 & 17 & 17 & 0 & 17 (17) \\
		5 & 10 & 1 & 9 & 9 & 9 & 0 & 9 (9) \\
		6 & 44 & 4 & 56 & 47 & 47 & 0 & 47 (49) \\
		7 & 25 & 5 & 25 & 22 & 22 & 0 & 22 (23) \\
		8 & 55 & 9 & 81 & 59 & 59 & 0 & 59 (62) \\
		9 & 72 & 12 & 277 & 77 & 77 & 3 & 74 (82) \\
		10 & 66 & 15 & 111 & 76 & 75 & 0 & 75 (78) \\
		11 & 38 & 15 & 39 & 29 & 29 & 0 & 29 (31) \\
		12 & 201 & 45 & 343 & 248 & 248 & 7 & 241 (257) \\
		\midrule
		total & 542 & 107 & 971 & 597 & 596 & 10 & 586 (621) \\
		\bottomrule
	\end{tabular}
	\caption[]{The window $1<c\le8$. The candidates pass the tests from the currents. The candidate at rank ten that is not viable fails to glue with a known partner. The last column gives the identified candidates and, in parentheses, the corresponding character tables. The admissible characters and the numbers in parentheses are counted one by one, all other characters up to the automorphisms of the datum.}
	\label{tab:survey8}
\end{table}

\paragraph{Comparison with low-rank classifications}
At $1<c\le8$ we find $3$, $10$ and $17$ admissible vectors in
$3$, $11$ and $17$ spaces of ranks two, three and four, respectively
(Table~\ref{tab:survey8}). These counts agree with the three two-primary theories
of Mukhi and Rayhaun~\cite[Appendix~A, entries 2--4]{Mukhi:2022bte}
and the $10$ and $17$ nonempty genera of ranks three and four
in this window in~\cite{Rayhaun:2023}. Each has a unique admissible
vector. The only empty space
is the rank-three datum \atlasid{B03-00007} at $c=8/7$ with nontrivial
weights $6/7$ and $2/7$ modulo one. Appendix~\ref{sec:algorithm}
explains the obstruction directly. The same datum admits a viable
candidate at $c=64/7$.

At $8<c<16$ the catalogue records matches for all $4$, $29$ and $43$ viable candidates
at these ranks (Table~\ref{tab:survey16}). These counts refer to
inequivalent character vectors. Distinct VOAs can have the same
characters.

At rank two the distinction between VOAs and character vectors
is essential. Entries 5--10 of~\cite[Appendix~A]{Mukhi:2022bte}
give six theories but four vectors at $8<c<16$. The pairs at
$c=66/5$ and $c=15$ have the same characters within each pair.
For $16\le c<24$, entries 11--123 give the following comparison.
Let $t$ be the coefficient at the lowest power allowed by the
nonvacuum twist. It is zero when the actual lowest weight is
one unit higher. At fixed $c$ the vacuum normalization and $t$
fix the principal part, hence the vector by Lemma~\ref{lem:principal}.
\begin{center}\small
\begin{tabular}{@{}crrl@{}}
\toprule
$c$ & Theories & Vectors & Distinct values of $t$\\
\midrule
$17$ & 4 & 2 & $0,2$\\
$94/5$ & 8 & 4 & $0,1,3,7$\\
$106/5$ & 29 & 16 & $0,1,\ldots,8,10,11,12,14,18,26,42$\\
$23$ & 72 & 20 & $0,2,4,\ldots,28,32,40,46,56,88$\\
\midrule
Total & 113 & 42 & \\
\bottomrule
\end{tabular}
\end{center}
We matched the $44$ rank-two candidates in
Table~\ref{tab:survey24} individually by $(c,t)$. The $42$ viable
vectors agree precisely with the list above. The two excluded
vectors, $(c,t)=(106/5,15)$ and $(23,72)$, do not occur in the
classification. As a check, we also reproduced both components
through level ten from~\cite[Eq.~(2.40) and Table~1]{Mukhi:2022bte}.
In the order of the four central charges above, our initial
survey identified $2,3,3,9$ vectors. The classification adds
$0,1,13,11$, respectively, bringing the total from $17$ to $42$.
Each of the four data already had an identified vector, so the
$25$ additions leave the reported catalogue coverage of $437$ modular data unchanged.
This check verifies the change in coverage at rank two. It does
not independently count the distinct data at higher ranks. We count each vector once, even when several
VOAs realize it. For example, tensoring a fixed theory with
$V_{E_8}\otimes V_{E_8}$ or with $V_{D_{16}^{+}}$ gives the same
characters.

\paragraph{The window $8<c<16$} Of the $613$ data, $35$ have $c=16$ and belong to the next window. Each of the other $578$ data admits at least one viable candidate. Table~\ref{tab:survey16} gives the result by rank. From $1{,}090{,}897$ admissible vectors we obtain $6{,}863$ inequivalent candidates. Gluing excludes $466$ of them and the commutant test $815$ more. Of the $5{,}582$ viable orbits, $2{,}280$ have a recorded match
and $3{,}302$ have none. Some of the latter could be realized by
tensor products with $(E_8)_1$. The number of candidates grows steeply with the rank: rank twelve alone has $3{,}892$ candidates.

\begin{table}[ht]
	\centering\small\setlength{\tabcolsep}{3.5pt}

	\medskip
	\begin{tabular}{@{}rrrrrr@{}}
		\toprule
		& & admissible & & \multicolumn{2}{c}{viable candidates} \\
		\cmidrule(l){5-6}
		$N_P$ & data & characters & candidates & all & recorded matches \\
		\midrule
		2 & 4 & 4 & 4 & 4 & 4 \\
		3 & 12 & 145 & 29 & 29 & 29 \\
		4 & 15 & 475 & 43 & 43 & 43 \\
		5 & 9 & 100 & 29 & 29 & 25 \\
		6 & 48 & 1,650 & 234 & 227 & 190 \\
		7 & 28 & 2,882 & 165 & 156 & 85 \\
		8 & 55 & 5,617 & 344 & 312 & 207 \\
		9 & 75 & 21,280 & 679 & 652 & 321 \\
		10 & 70 & 739,569 & 852 & 656 & 207 \\
		11 & 44 & 45,744 & 592 & 465 & 79 \\
		12 & 218 & 273,431 & 3,892 & 3,009 & 1,090 \\
		\midrule
		total & 578 & 1,090,897 & 6,863 & 5,582 & 2,280 \\
		\bottomrule
	\end{tabular}
	\caption[]{The window $8<c<16$, with the $578$ data of rank $2\le N_P\le12$ that have a central charge in it. Admissible characters are counted one by one, all other characters up to the automorphisms of the datum. The final column counts matches recorded in this window.}
	\label{tab:survey16}
\end{table}

\paragraph{The window $16\le c<24$} \leavevmode All $613$ data have a central charge in this window, $35$ of them $c=16$. Table~\ref{tab:survey24} gives the result by rank. The enumeration of the admissible characters is complete on all of them. We obtain $22{,}475{,}435{,}821$ candidate orbits.
For $449$ of the $613$ data we know a partner. Gluing excludes $213{,}377{,}670$ candidates, leaving $22{,}262{,}058{,}151$ viable candidates in the window as a whole.
Including the rank-two classification, the catalogue lists
$5{,}876$ matches on $437$ modular data.
For the $164$ data without a known partner, every candidate is viable.

\begin{table}[!htbp]
	\centering\small
	\begin{tabular}{@{}rrrrrr@{}}
		\toprule
		& & admissible & & \multicolumn{2}{c}{viable candidates} \\
		\cmidrule(l){5-6}
		$N_P$ & data & characters & candidates & all & recorded matches \\
		\midrule
		2 & 4 & 677 & 44 & 42 & 42 \\
		3 & 12 & 262,282 & 1,078 & 671 & 146 \\
		4 & 18 & 820,415 & 1,925 & 1,283 & 179 \\
		5 & 10 & 178,400,488 & 69,692 & 18,374 & 55 \\
		6 & 50 & 1,509,336,331 & 507,772 & 424,956 & 753 \\
		7 & 28 & 2,175,843,888 & 568,989 & 515,935 & 236 \\
		8 & 63 & 82,844,096,691 & 9,274,812 & 9,061,745 & 715 \\
		9 & 81 & 603,444,175,882 & 33,689,563 & 29,890,772 & 1,087 \\
		10 & 76 & 21,769,199,665,063 & 237,806,455 & 214,047,268 & 358 \\
		11 & 44 & 3,733,223,909,763,852 & 797,532,115 & 782,584,723 & 82 \\
		12 & 227 & 84,213,157,374,732,458 & 21,395,983,376 & 21,225,512,382 & 2,223 \\
		\midrule
		total & 613 & 87,968,840,637,098,027 & 22,475,435,821 & 22,262,058,151 & 5,876 \\
		\bottomrule
	\end{tabular}
	\caption[]{The window $16\le c<24$ comprises all $613$ modular data of ranks $2\le N_P\le12$. We count admissible vectors individually and candidates up to automorphisms of the datum. The recorded matches include the rank-two classification~\cite{Mukhi:2022bte}.}
	\label{tab:survey24}
\end{table}

\paragraph{Identifications across the three windows}
The last columns of Tables~\ref{tab:survey8}, \ref{tab:survey16}
and~\ref{tab:survey24} count matches recorded in each window.
Table~\ref{tab:window-matches} separates these matches from
those inferred by tensoring. A catalogue match associates an orbit
with a proposed construction. A realization establishes existence,
conditionally if its proof requires additional hypotheses. A match
based solely on a numerical modular comparison remains provisional.
For each match we assume that the proposed VOA realizes the stated
modular datum and characters. This includes the construction hypotheses
of Part~II and, for provisional matches, the correctness of the
modular comparison in Section~\ref{sec:partner-comparison}.

Tensoring with $(E_8)_1$ takes $\chi$ to $j^{1/3}\chi$ and
$n_1$ to $n_1+248$. This map is injective on character orbits.
Indeed, the automorphism group of $(S,\Theta)$ is unchanged, and
we can cancel the common factor $j^{1/3}$ from any equality of
permuted vectors. The shift also respects the gluing test. With a
partner of central charge $16-c$, the pairing before the shift is
$j^{2/3}$. After the shift it is $j=J+744$.

Of the $586$ matches in Part~II, $53$ occur at $c=8$ on all $35$
data with $c\equiv0\pmod8$. Of these, $27$ on $18$ data are
unconditional. This leaves $586-53=533$ matches at $1<c<8$ on
$434-35=399$ data. They shift into the middle window. As a check,
we multiplied the character rows in Part~II by
$q^{-1/3}(1+248q+4124q^2+34752q^3+213126q^4+\cdots)$.
For each of the $533$ orbits the lowest weights and the first five
coefficients of the rows agree, up to ordering, with an entry in
the middle-window admissible list. This comparison does not determine
which of those entries have a recorded match.

\begin{table}[!htbp]
\centering\small\setlength{\tabcolsep}{4pt}
\begin{tabular}{@{}lrrrrr@{}}
\toprule
 & \multicolumn{2}{c}{Recorded in the window}
 & \multicolumn{2}{c}{Shifted from $c-8$} & Combined \\
\cmidrule(lr){2-3}\cmidrule(l){4-5}\cmidrule(l){6-6}
Central charge & Orbits & Data & Orbits & Data & Data \\
\midrule
$1<c\le8$   & 586 & 434 & --- & --- & 434 \\
$8<c<16$    & 2,280 & 546 & 533 & 399 & 546--555 \\
$16\le c<24$ & 5,876 & 437 & 2,333 & 581 & $\ge581$ \\
\bottomrule
\end{tabular}
\caption{Character orbits and distinct modular data covered
by the proposed identifications. The shifted columns use only matches
recorded in an earlier survey window. The last column counts the
union of the two sets of data within each row, allowing for overlap.
The bounds assume the proposed identifications hold.}
\label{tab:window-matches}
\end{table}

In the middle window the catalogue leaves
$578-546=32$ data without a match. Among the $107$ data
with no candidate eight units lower, $84$ have a recorded match in
the middle window. The remaining $107-84=23$ therefore belong to
these $32$. They cannot occur among the $399$
data supporting the $533$ tensor products. Thus the combined
coverage in this window lies between $546$ and $555$ data.

In the upper window the $53$ matches at $c=8$ shift
directly to $c=16$. The $2{,}280$ middle-window matches shift to
$16<c<24$. These two sets are disjoint even at the level of modular
data, giving $2{,}280+53=2{,}333$ orbits on $546+35=581$ data.

Let $R$ be the recorded set of upper-window orbits and $L$ the
set obtained by these shifts. At least $581-437=144$ of the data
supporting $L$ are absent from $R$. Each contributes at least one
additional orbit. Thus, under the assumptions above,
\begin{equation*}
 |R\cup L|=5{,}876+2{,}333-|R\cap L|
 \ \ge\ 5{,}876+144=6{,}020
 \qquad\text{on at least }581\text{ data}.
\end{equation*}
These two sources thus leave at most $613-581=32$ data uncovered. An exact count in either higher window requires matching
the two lists by Atlas identifier, central charge and principal
coordinates up to automorphisms. The separate totals alone do
not fix the overlap.

A lower bound independent of the higher-window catalogues follows
from the $468$ unconditional realizations in Part~II.
Of these, $441$ lie on $348$ data at $1<c<8$, and $27$ lie on
$18$ data at $c=8$. Tensoring the first group with $(E_8)_1$
gives at least $441$ realized orbits in the middle window.
Tensoring that group twice and the second group once gives at
least $468$ realized orbits on $366$ data in the upper window,
without any of the additional identification hypotheses.

\paragraph{Status of the results}
We distinguish completeness of the character
enumeration from the further tests and hypotheses
used to exclude or identify candidates.

\begin{itemize}[leftmargin=2em,itemsep=2pt,topsep=4pt]

\item \emph{Completeness at fixed modular data.}
For $16\le c<24$ we use the exact construction directly.
The independent rank calculation checks the existence of a
bijective choice of exponents in each space. It does not reproduce
the integer enumeration.
For $1<c<16$ we verified the finite matrix identities of
Appendix~\ref{sec:algorithm} in all $1{,}120$ spaces. Thus the
parametrization $\chi=\Xi P$ contains every character
vector with the prescribed modular data and central charge.

For $c<16$ the bounds on the principal coordinates
are certified in exact arithmetic
(Appendix~\ref{sec:algorithm}), while for $c\ge16$
they follow from the exact inequalities of
Section~\ref{sec:exact}. Exhaustive enumeration
of the resulting integer points, together with
the exact tests of integrality and positivity
at every order, establishes completeness of the
admissible characters for all $1<c<24$.
	\item \emph{Gluing.} The candidates do not depend on gluing, but the viable candidates do. Gluing and the commutant test assume that the datum determines its modular tensor category (Section~\ref{sec:gluing}). Some of the partners are VOAs studied in Part~II~\cite{VOAClassification:2026} that rest on hypotheses stated there. At $16\le c<24$, partners whose construction is independent of these hypotheses exclude $89{,}444{,}645$ candidates. Including all the partners used in our survey raises this figure to $213{,}377{,}670$ (Table~\ref{tab:partner-counts}).
	\item \emph{Further exclusions.} At $1<c\le8$, Part~II~\cite{VOAClassification:2026} excludes ten viable candidates, mainly through the characters of commutants of current subalgebras or the fourth moments of charges.
    \item \emph{Identification.} We count each identified candidate once, even when several VOAs realize it. The tabulated matches and the lower bounds obtained by tensoring carry the qualifications given above. The completeness claim concerns admissible characters only.
\end{itemize}

\begin{table}[!htbp]
\centering\small
\renewcommand{\arraystretch}{1.15}
\begin{tabular}{@{}lrr@{}}
\toprule
Partners used at $16\le c<24$ & Excluded by gluing & Viable candidates \\
\midrule
Independent of Part~II hypotheses & 89,444,645 & 22,385,991,176 \\
All partners used in the survey & 213,377,670 & 22,262,058,151 \\
\bottomrule
\end{tabular}
\caption{Effect of the partner set in the highest window. Both rows start with the same $22{,}475{,}435{,}821$ candidate orbits and use the categorical pairing of Section~\ref{sec:gluing}.}
\label{tab:partner-counts}
\end{table}

\paragraph{Cost} The final computations for $16\le c<24$ use the exact fundamental matrix of Section~\ref{sec:exact}. They ran mainly on the Grammar cluster at KIAS, whose nodes have two AMD EPYC 7543 processors with $64$ cores in total and $512$ GB of memory. All jobs there took about $150{,}000$ core hours, including tests and repeated runs, and more than half of this went into the tests of the candidates. For example, \atlasid{B09-00144} at $c=18$ took $11$ minutes on $32$ cores, from the bounds to the gluing test. It has $687{,}748{,}156$ admissible vectors. The corresponding counts up to automorphisms are $258$ candidates and $216$ viable candidates.

\subsection{Character spaces at large central charge}
\label{sec:oversize}
The $71$ spaces with $23\le c<24$ account for $99.3\%$ of all admissible vectors in the window $16\le c<24$ (Table~\ref{tab:statistics}).

These characters are not artefacts of the method. Each of them is an exact vector-valued modular function whose coefficients and Virasoro multiplicities are non-negative integers at every order, so no positivity functional can remove it. The size of the sets reflects the dimension of the family~\eqref{eq:XiP}. At $c=20$ every row with $h\le\frac56$ is principal, so the number of principal coordinates approaches the rank, and the interval of each coordinate grows with $c$: for \datum{B10-00189}{\mathrm{PSU}(5)_5} at $c=20$ the box contains $8\cdot41^6\cdot979$ ${}=37{,}202{,}816{,}415{,}512$ integer points. Most of them are never examined individually: the enumeration of Appendix~\ref{sec:algorithm} cuts the range of each coordinate with linear-programming relaxations and skips points that are not the smallest in their orbit under the automorphisms. The exact tests at the remaining points remove most of them in some spaces and almost none in others. 

Deciding these spaces needs information beyond modularity, positivity and the known partners. The exclusion tests of Section~\ref{sec:exclusion} provide such information, but it is not practical to apply them to so many characters one by one. In the weight-two test this is not necessary: the dual vector that excludes one character gives an inequality that is affine in the principal coordinates, and we use it for all characters of the space. For $16\le c<24$ the intrinsic tests leave $22{,}475{,}435{,}821$ inequivalent candidates.
The admissible count includes each vector separately, so the reduction in the reported counts reflects both exclusions and the identification of vectors under automorphisms. Further partners would also help, since each one adds a condition on $\dim V_1$ of a holomorphic extension. An outstanding question is which further viable candidates admit VOA realizations.

\subsection{Particular examples}
\label{sec:examples}
We work out three character spaces in detail: one whose fundamental matrix we construct from a partner theory, one realized by a lattice orbifold together with its conjugate datum, which has no character vector, and one with several admissible characters that the tests of Section~\ref{sec:exclusion} decide. For these three examples Part~II~\cite{VOAClassification:2026} also gives a VOA at $c\le8$ for each of the three data that have a character vector. For two of them, candidates~35 and~75, this uses no hypothesis. For the third, candidate~33, it assumes that the Anyon Atlas lists the modular datum of the VOA. At $c=162/13$, beyond the range of that paper, one of the five candidates has a recorded match and the other four have none. Finally, we outline the constructions for the Haagerup family at $c=8$. The viable candidates at $c\le8$ that have no currents are the subject of Section~\ref{sec:currentless}.

\subsubsection{Five sectors and four characters at \texorpdfstring{$c=38/7$}{c=38/7}}
\label{sec:38}
Consider the datum \datum{B05-00011}{\mathrm{PSp}(24)_1} at $c=38/7$. Besides the vacuum it has two self-conjugate modules with twists $h=\frac47,\frac67\bmod1$ and a conjugate pair at $h=\frac17\bmod1$, so it has four reduced rows. Its character vector is candidate~35 of Part~II~\cite{VOAClassification:2026}. The lowest weights and ground dimensions of these characters, and a scalar modular differential equation satisfied by them, appear already in the holomorphic modular bootstrap \cite[App.~D.1]{GovindarajanSadanandan:2026}. Here we construct the full fundamental matrix from a partner theory, and explain why a single column of it is the character vector. Throughout this example we order the four rows as $(0,\frac67,\frac47,\frac17)$, the order in which they pair with the partner; the conjugate pair at $h=\frac17$ is the last row.

\paragraph{The partner} The complementary central charge $8-c=18/7$ is that of the affine VOA $\mathrm{SU}(2)_{12}$. Let $\omega_l$ denote its character of label $l=0,\dots,12$, of conformal weight $l(l+2)/56$. Its simple current $l=12$ has integer weight $3$, and the corresponding simple-current extension combines $l$ with $12-l$ and splits the fixed point $l=6$ into two modules. The extension has modules of weights $0,\frac17,\frac37$ and $\frac67$ (twice), so it realizes the complex conjugate of our datum at $\tilde c=18/7$, with $c+\tilde c=8$: it is a partner with $s=1$ in the sense of~\eqref{eq:glue}. Its four distinct characters form the vector
\begin{equation}
	f=(\omega_0+\omega_{12},\ \omega_2+\omega_{10},\ \omega_4+\omega_8,\ \omega_6)^t,
\end{equation}
whose components start at $q^{-3/28}$, $q^{1/28}$, $q^{9/28}$ and $q^{21/28}$ and pair, in this order, with our four rows. The last component counts twice, so pairings use the multiplicities $W^2=\diag(1,1,1,2)$, with $W$ as in~\eqref{eq:Sred}.

\paragraph{The fundamental matrix} Let $D^m=D_{2m-2}\cdots D_2D_0$ be the iterated Serre derivative, with $D_r=\theta-\frac r{12}E_2$, which maps vector-valued modular forms of weight $r$ to weight $r+2$. For any vector-valued modular function $g$ of our representation, the products $\eta^8\,g^tW^2D^mf$, $m=0,\dots,3$, are invariant pairings of a vector of our representation with one of its conjugate, multiplied by $\eta^8$, which removes the remaining phase under $\tau\mapsto\tau+1$. They are therefore weakly holomorphic modular forms for $SL(2,\Z)$, of weights $4,6,8,10$. In each of these weights there is no cusp form, and the weakly holomorphic forms are the multiples of $E_4$, $E_6$, $E_4^2$ and $E_4E_6$, respectively, by polynomials in $j$. Let $\Omega$ be the matrix with the columns $f,D^1f,D^2f,D^3f$. Its determinant, the Wronskian of $f$, has weight twelve and is proportional to $\Delta$: the exponents of $f$ are distinct and sum to one, and the leading determinant is nonzero. So $\Omega$ is invertible on $\mathbb H$, and inverting the pairings gives the fundamental matrix of our representation:
\begin{equation}
	\Xi=(\Omega^tW^2)^{-1}\eta^{-8}\diag(E_4,E_6,E_4^2,E_4E_6)\,R,\qquad
	\Lambda=\tfrac1{84}\diag(-19,-31,-55,-91),
	\label{eq:38frame}
\end{equation}
where the constant matrix $R$ sets the leading matrix in~\eqref{eq:frame} to the identity. Since the indicated forms generate their spaces over $\C[j]$, the columns of~\eqref{eq:38frame} span all vector-valued modular functions of our representation; in particular this $\Lambda$ is bijective. Its covariance follows from that of $f$.

\paragraph{The character vector} This $\Lambda$ is not the standard exponent matrix: every nonvacuum row has $s_j=1$, even the polar row $h=\frac17$. At the lowest allowed weights $(0,\frac67,\frac47,\frac17)$ the nonvacuum exponents lie one power above the corresponding $\Lambda_j$, and any lift of a weight increases that separation. Thus $q^{-\Lambda}\chi$ is bounded, and its constant vector is $e_0$ by the vacuum normalization: $\chi=\Xi e_0$, and the space has a single character vector. The characteristic matrix is
\begin{equation}
	\mathcal X=\begin{pmatrix}
		28 & 221 & 3876 & 63308 \\26&224&-494&-24206\\
		25 & -26 & -244 & 2548  \\1&-2&3&0
	\end{pmatrix},
\end{equation}
whose first column gives the first coefficients of $\chi=\Xi e_0$: $28$ weight-one states in the vacuum, and the ground dimensions $26$, $25$ and $1$ of the other rows. Expanding~\eqref{eq:connection} gives the recursion~\eqref{eq:recursion} for the higher coefficients; here it meets no resonance at $n\ge1$. Table~\ref{tab:38} gives the state counts. The four functions have Wronskian index $\ell=2$ in~\eqref{eq:wronskian}, and a separate calculation from the pairings above agrees with Table~\ref{tab:38} through level 60.
\begin{table}[ht]
	\centering\small
	\begin{tabular}{@{}cccccccc@{}}\toprule
		$h_i$ & modules & $a_{i,0}$ & $a_{i,1}$ & $a_{i,2}$ & $a_{i,3}$ & $a_{i,4}$ & $a_{i,5}$ \\
		\midrule
		0     & 1       & 1         & 28        & 159       & 838       & 3324      & 11818     \\
		$6/7$ & 1       & 26        & 298       & 1675      & 7370      & 26945     & 87914     \\
		$4/7$ & 1       & 25        & 272       & 1621      & 7314      & 27707     & 92366     \\
		$1/7$ & 2       & 1         & 53        & 405       & 2135      & 8690      & 30753     \\
		\bottomrule\end{tabular}
	\caption{The state counts $a_{i,n}$ of the character vector of \datum{B05-00011}{\mathrm{PSp}(24)_1} at $c=38/7$, in the row order of Section~\ref{sec:38}; the last row describes both modules of the conjugate pair.}\label{tab:38}
\end{table}

\paragraph{The VOA} Part~II constructs a VOA with these characters and this modular datum \cite[candidate~35]{VOAClassification:2026}. It is the commutant of $\mathrm{SU}(2)_{12}$ in $V_{E_8}$, where $\mathfrak{su}(2)$ is embedded in the second summand of $\mathfrak{so}(8)\oplus\mathfrak{so}(8)\subset E_8$ through its irreducible representations of dimensions five and three. The first $\mathfrak{so}(8)$ gives the $28$ weight-one states of the vacuum, and the fixed point $l=6$ gives the two modules of the $h=\frac17$ row. 

\subsubsection{A lattice orbifold at \texorpdfstring{$c=6$}{c=6} and an exclusion at \texorpdfstring{$c=2$}{c=2}}
\label{sec:c6}
Consider the datum \datum{B05-00007}{(\mathrm U(1)^2_K\times\overline{\mathrm{SU}(2)_4})/\Z_2} at $c=6$, where $K=\diag(-2,2)$; its character vector is candidate~33 of Part~II. In this example we label its modules $(0,U,X_+,X_-,Y)$. Their lowest weights and ground dimensions are
\begin{equation}
	h=(0,1,\tfrac18,\tfrac58,\tfrac23),\qquad a_{i,0}=(1,26,1,26,27).
\end{equation}
The modules $0$ and $U$ have the same twist, and since only the vacuum has states of weight zero, $U$ has weight at least one. With these lowest weights the five characters are independent with distinct leading exponents, and~\eqref{eq:wronskian} gives $\ell=3$, which excludes any higher weight, since a unit lift lowers $\ell$ by six. The row $X_+$ is principal, $h=\frac18<\frac c{24}=\frac14$, so the space has one principal coordinate, the ground dimension of $X_+$. We first construct a character vector, and then show that it is the only one.

Take the root lattice $L=E_6$ and the standard lift $\sigma$ of the involution of its Dynkin diagram. The fixed-point VOA $V_L^{\langle\sigma\rangle}$ gives all five characters. Let $L^\sigma$ be the sublattice fixed by $\sigma$, let $\mu$ generate $L^*/L$, and write $\Theta_{\mathcal S}=\sum_{v\in\mathcal S}q^{(v,v)/2}$ for a subset $\mathcal S$ of $L^*$. With $\eta=\eta(\tau)$ define
\begin{equation}
	\vartheta_0=\frac{\Theta_L}{\eta^6},\qquad \vartheta_\mu=\frac{\Theta_{L+\mu}}{\eta^6},\qquad
	\vartheta_\sigma=\frac{\Theta_{L^\sigma}}{\eta^2\eta(2\tau)^2},\qquad
	\vartheta^\sigma=\frac{\Theta_{(L^\sigma)^*}}{\eta^2\eta(\tau/2)^2}.
\end{equation}
Here $\vartheta_\sigma$ is the trace over $V_L$ with $\sigma$ inserted, and Poisson summation gives $\vartheta_\sigma(-1/\tau)=\vartheta^\sigma(\tau)$, the character of the $\sigma$-twisted module. Split $\vartheta^\sigma=\vartheta^\sigma_++\vartheta^\sigma_-$ according to integer and half-odd-integer levels above $q^{-1/8}$. The complete vector is
\begin{equation}
	\chi=\big((\vartheta_0+\vartheta_\sigma)/2,\ (\vartheta_0-\vartheta_\sigma)/2,\ \vartheta^\sigma_+,\ \vartheta^\sigma_-,\ \vartheta_\mu\big)^t .
	\label{eq:orb}
\end{equation}
The components are the characters of the modules of $V_L^{\langle\sigma\rangle}$ \cite{BakalovElsingerKacTodorov:2022,VOAClassification:2026}. In particular $q^{1/4}\chi_0=1+52q+404q^2+2354q^3+O(q^4)$, and the $52$ currents form the fixed Lie algebra $F_4$.

To see that this is the only character vector, let $g$ be the difference of two character vectors, both with $a_{0,0}=1$. Under $S$ and $T$ it splits into two subrepresentations, with components $(g_0+g_U,g_Y)$ and $(g_0-g_U,g_{X_+},g_{X_-})$, and the vacuum pole cancels in both. The lowest possible exponents of the components sum to $\frac76$ and to $1$, respectively. In each subrepresentation the $T$ phases are distinct and $S$ connects the components, so a nonzero $g$ would have independent components there, and~\eqref{eq:wronskian} would require exponent sums of at most $\frac16$ and $\frac12$ in dimensions two and three. Hence $g=0$: only one value of the principal coordinate, the ground dimension $1$ of $X_+$, gives a character vector, in agreement with the single candidate that the survey finds for this space. Part~II identifies $V_{E_6}^{\langle\sigma\rangle}$ with this candidate \cite[candidate~33]{VOAClassification:2026}. Its currents generate $(F_4)_1$, and it is also an extension of $(F_4)_1\otimes L(\frac45,0)$.

For the conjugate datum \datum{B05-00004}{(\mathrm U(1)^2_K\times\mathrm{SU}(2)_4)/\Z_2} at $c=2$, the lowest allowed weights are $(0,1,\frac13,\frac38,\frac78)$. The vacuum and the module of weight one have distinct leading exponents, and the other three twists are distinct, so the five characters would be independent. Their exponents sum to $\frac{13}6$, which gives $\ell=10-6\cdot\frac{13}{6}=-3$ in~\eqref{eq:wronskian}, and lifting a weight can only decrease $\ell$. So the datum has no character vector at $c=2$. In particular, no VOA with $c=2$ realizes it. It is the datum of rank five without candidates in Table~\ref{tab:survey8}: its space has no principal coordinate, and the one vector that the survey has to test is not admissible. The familiar $\mathrm{SU}(2)_4$ theory at the same central charge has different twists.

\subsubsection{A rank-six example with several candidates}
\label{sec:rank6}
The datum \datum{B06-00148}{\overline{\mathrm{SO}(3)_{11}}} at $c=162/13$, in the window $8<c<16$, shows a space with several admissible characters and how the tests of Section~\ref{sec:exclusion} decide them. Its six modules are self-conjugate, with lowest allowed weights $h=(0,\frac1{13},\frac6{13},\frac7{13},\frac9{13},\frac{11}{13})$, and $c/24=\frac{27}{52}$. Two rows besides the vacuum are principal, those with $h=\frac1{13}$ and $h=\frac6{13}$; we write $v$ and $u$ for their level-zero coefficients. The standard exponent matrix is bijective, and by~\eqref{eq:XiP} every character vector is
\begin{equation}
	\chi=\Xi\,(e_0+v\,e_{1/13}+u\,e_{6/13}).
\end{equation}
The level-zero coefficients of the six rows, in the order of $h$, are
\begin{equation}
	(1,\ v,\ u,\ 15-u+9v,\ 28-2u-3v,\ 75+u-75v),
\end{equation}
and the vacuum has $n_1=78+173v+2u$ weight-one states. Non-negativity allows $v=0$ with $0\le u\le14$, and $v=1$ with $0\le u\le12$. The certified box and the exact selection keep exactly these 28 vectors. They are the admissible characters of the space. The datum has no nontrivial automorphism.

Here we can also check the full reconstruction directly.
With $N=52$, the Eisenstein product of weights $(4,8)$ in
Section~\ref{sec:exact} gives an invertible leading matrix $M$.
In the same row order as the reconstruction, we find
$M'=\mathcal X_{\rm RH}M$ exactly over $\Q(\zeta_{52})$.
The standard exponents admit no resonance at $n\ge2$.
The comparison in Appendix~\ref{sec:algorithm} thus proves equality
of the two fundamental matrices to all orders in this example.

The current-algebra and weight-two tests exclude $22$ of the $28$ admissible vectors. The integer-index test then excludes $(v,u)=(0,2)$, which leaves five candidates.

Consider $(v,u)=(0,2)$, with $82$ currents.
For a simple factor at level $k$ with dual Coxeter number $h^\vee$,
write $I_r$ for its index on the states of weight $r/13$ and set
$w=I_6$. Since there are two such states, $w$ is zero unless the
factor is $A_1$, in which case it is zero or one.
Expanding the weight-two form through the first correction to
$q^\Lambda$ gives
\begin{equation*}
 I_7=\frac{19k-2h^\vee}{5}-3w,\qquad
 I_9=\frac{6h^\vee-32k}{5}+16w.
\end{equation*}
Integrality requires $h^\vee\equiv2k\pmod5$.
For $w=0$, positivity gives $16k/3\le h^\vee\le19k/2$.
Since $\dim\mathfrak g_j\le82$ implies $h^\vee\le12$, only
$(h^\vee,k)=(7,1)$ remains, giving $A_6,B_4$ or $C_6$.
For $w=1$ the same conditions force $A_1$ at level one.
The only sum with dimension $82$ and central charge at most
$162/13$ is $C_6\oplus A_1\oplus\mathfrak u(1)$ at level one.
Its commutant has central charge $37/52$, strictly between the
consecutive unitary minimal-model values $7/10$ and $4/5$.
This excludes the vector.

The five surviving candidates are all viable. Their current counts are
\begin{equation*}
\begin{array}{c|ccccc}
 (v,u)&(0,1)&(0,5)&(0,7)&(1,1)&(1,9)\\
 \hline
 n_1&80&88&92&253&269
\end{array}
\end{equation*}
The last vector is realized by $B'\otimes V_{E_8}$, where $B'$ is the commutant of $\mathrm{SU}(2)_1\otimes\mathrm{SU}(2)_{11}$ in $V_{E_8}$.
The commutant $B'$ realizes the unique character vector of the same datum at $c=58/13$ (Part~II, candidate~75~\cite{VOAClassification:2026}).
We have no recorded match for the other four viable candidates.

\subsubsection{\texorpdfstring{The Haagerup family at $c=8$}{The Haagerup family at c=8}}
\label{sec:haagerup}
Three rank-twelve data at $c=8$ belong to the Haagerup family.
The first is the datum of the Drinfeld centre of the Haagerup category (\atlasid{B12-00071}).
The other two are the complex conjugate data of the centres of the two twisted Haagerup--Izumi categories (\atlasid{B12-00281} and \atlasid{B12-00282})~\cite{EvansGannon:Haagerup}. There are six viable candidates on these data. The two on \atlasid{B12-00071}, with $6$ and $19$ currents, are the only character vectors of this datum at $c=8$, as Evans and Gannon already showed \cite[Section~2.4]{EvansGannon:Haagerup}. They also computed the fundamental matrices of the two twisted data at $c=8$ \cite[Section~5.3]{EvansGannon:Haagerup}. Part~II excludes two of the six viable candidates, one on \atlasid{B12-00071} and one on \atlasid{B12-00282}. The other four are identified (Table~\ref{tab:haagerup}). None of them is realized by the constructions that Part~II calls standard. We only outline how their VOAs are built. The precise statements and the proofs are in Part~II~\cite{VOAClassification:2026}.

\begin{table}[!htbp]
	\centering\small
	\begin{tabular}{@{}lrll@{}}
		\toprule
		datum & $n_1$ & currents & constructed from \\
		\midrule
		\atlasid{B12-00071} & 6 & $\mathrm{SU}(2)_1\times\mathrm{SU}(2)_{39}$ & subalgebra of $V_{E_6\oplus A_2}$ \cite{Riesen:2026,Huang:Haagerup} \\
		 & & $\mathrm{SU}(2)_3\times\mathrm{SU}(2)_{13}$ & subalgebra of $V_{E_6\oplus A_2}$ \cite{Jiao:LatticeHaagerup2026,DongJiaoXu:2026} \\
		\atlasid{B12-00281} & 9 & $\mathrm{SU}(2)_4\times\mathrm{SU}(2)_3\times\mathrm{SU}(2)_1$ & subalgebra of $V_{D_7+\Z g}$ \\
		 & 22 & $\mathrm{SU}(3)_1\times(G_2)_1$ & $\Z_2$ orbifold of the VOA with $n_1=9$ \\
		\atlasid{B12-00282} & 3 & $\mathrm{SU}(2)_{120}$ & subalgebra of $V_{A_8}$ \\
		\bottomrule
	\end{tabular}
	\caption[]{The identified candidates of the Haagerup family at $c=8$, with the number $n_1$ of currents and the known VOAs \cite{VOAClassification:2026}. The two VOAs of the first datum have the same characters.}
	\label{tab:haagerup}
\end{table}

\paragraph{The idea} In each of these categories one can condense an algebra whose local modules form a pointed category, the kind of category realized by a lattice VOA. This suggests looking for the VOA as a subalgebra $U$, with the same conformal vector, of a lattice VOA $V_\Lambda$ of rank eight. One chooses a Lie algebra $\mathfrak h$ of currents in $V_\Lambda$, and finds a finite-dimensional space $Y$ of weight-two states such that the products of weight two close on $\mathfrak h$ and $Y$. Then $U$ is the VOA generated by $\mathfrak h$ and $Y$. For the two algebras built in this way in Part~II, the lattice VOA decomposes as $V_\Lambda=U\oplus N$, where $N$ is a simple $U$-module of lowest weight one.

\paragraph{The Haagerup centre}

The candidate with six currents on \atlasid{B12-00071} has two
nonisomorphic realizations in $V_{E_6\oplus A_2}$. Both have
current algebra $\mathfrak{su}(2)\oplus\mathfrak{su}(2)$, with
different levels. The realization at levels $(3,13)$ was constructed by Jiao~\cite{Jiao:LatticeHaagerup2026}. Arhancet proves that it is completely unitary and that its representation category is the Haagerup centre~\cite[Section~2.4 and Theorem~6.1]{Arhancet:HaagerupCenterIII}. Using the comparison of Dong, Jiao and Xu~\cite{DongJiaoXu:2026}, Arhancet also proves complete unitarity for its twin at levels $(1,39)$ and identifies this twin with the VOA announced independently by Riesen~\cite{Riesen:2026} and Huang~\cite{Huang:Haagerup}~\cite[Theorems~7.9 and~7.13]{Arhancet:HaagerupCenterIII}. The two VOAs have the same
characters and count as one identification.

\paragraph{The twisted data} For \atlasid{B12-00282} the lattice is $A_8$. The currents are the principal $\mathfrak{su}(2)\subset\mathfrak{sl}(9)$, which has level $120$, and $Y$ has dimension $114$ \cite[candidate~401]{VOAClassification:2026}. For the candidate with nine currents on \atlasid{B12-00281}, the lattice is $\Lambda=D_7+\Z g$ with $(g,g)=4$ and determinant $9$. The currents are $\mathrm{SU}(2)_4\times\mathrm{SU}(2)_3\times\mathrm{SU}(2)_1$, and $Y$ has dimension $95$ \cite[candidate~399]{VOAClassification:2026}.

The candidate with $22$ currents on the same datum is obtained from this last algebra $U$ by a $\Z_2$ orbifold \cite[candidate~400]{VOAClassification:2026}. The involution acts as $+1$ on the integer spins of $\mathrm{SU}(2)_4$ and as $-1$ on the half-integer spins. The new VOA consists of the fixed subalgebra of $U$ and the part of integral weight of the twisted module. The $13$ new currents enhance $\mathrm{SU}(2)_4$ to $\mathrm{SU}(3)_1$, and $\mathrm{SU}(2)_3\times\mathrm{SU}(2)_1$ to $(G_2)_1$. The modular data do not change, but the characters do.

\paragraph{Status}

Part~II identifies all four surviving candidates.
For the Haagerup centre, the classification in~\cite{Arhancet:Haagerup}
gives precisely two isomorphism classes at $c=8$ for the specified
category. To infer the same conclusion from the modular datum alone
one must also know that it determines the category.

For the twisted data, Part~II uses the rationality criterion
of~\cite{DongJiaoXu:2026} for candidates~399 and~401 and constructs
candidate~400 as an orbifold of~399. To identify the modular data, Part~II assumes that the Anyon
Atlas contains all modular data of rank at most twelve with
positive quantum dimensions that arise from modular tensor categories.
Part~II proves unitarity of the irreducible modules of~399 and~401
independently of this identification and obtains it for~400 by
the orbifold construction~\cite[Appendices~E.7 and~E.8]{VOAClassification:2026}.
Whether these three character vectors admit other VOA realizations remains open.

\section{\texorpdfstring{Candidates without spin-one currents}{Candidates without currents}}
\label{sec:currentless}
In most of our candidates the currents are the first handle on the VOA: they generate an affine subalgebra, and one studies its commutant. This handle is missing when $n_1=0$, where the chiral algebra begins at weight two. For $1<c\le8$ there are $17$ such viable candidates, one on each of $17$ data, and all are identified (Table~\ref{tab:currentless}). Sixteen of them come from standard constructions. The remaining candidate has rank eleven and $c=5$ (\atlasid{B11-00075}). Its realization is generated by Ising vectors, as we describe below. The precise statements and the proofs are in Part~II~\cite{VOAClassification:2026}.

\begin{table}[!htbp]
	\centering\small
	\begin{tabular}{@{}lcrl@{}}
		\toprule
		datum & $c$ & $a_{0,2}$ & VOA \\
		\midrule
		\multicolumn{4}{@{}l}{\emph{Virasoro minimal models and parafermions}} \\
		\atlasid{B08-00056} & $6/5$ & 3 & $\mathrm{Ex}\big(L(\frac12,0)\otimes L(\frac7{10},0)\big)$ \\
		\atlasid{B05-00018} & $16/11$ & 3 & $\mathrm{Ex}(\mathrm{PF}_9)$ \\
		\atlasid{B06-00023} & $58/35$ & 4 & $\mathrm{Ex}\big(\mathcal W(\frac45)\otimes\mathcal W(\frac67)\big)$ \\
		\atlasid{B12-01261} & $108/65$ & 2 & extension of $L(\frac7{10},0)\otimes L(\frac{25}{26},0)$ \\
		\atlasid{B12-00553} & $5/3$ & 1 & $\mathrm{Ex}(\mathrm{PF}_{16})$ \\
		\atlasid{B12-00991} & $19/10$ & 5 & $\mathrm{Ex}\big(L(\frac12,0)\otimes\mathrm{PF}_8\big)$ \\
		\atlasid{B09-00035} & $16/7$ & 6 & $\mathrm{Ex}(\mathrm{PF}_5\otimes\mathrm{PF}_5)$ \\
		\atlasid{B12-00069} & $18/5$ & 9 & $\mathrm{Ex}\big(\mathrm{SU}(3)_7/\mathrm U(1)^2\big)$ \\
		\midrule
		\multicolumn{4}{@{}l}{\emph{Orbifolds}} \\
		\atlasid{B11-00132} & $2$ & 5 & $V_L^+$, $L$ with Gram matrix $\left(\begin{smallmatrix}4&1\\1&4\end{smallmatrix}\right)$ \\
		\atlasid{B08-00280} & $36/13$ & 6 & $\Z_2\times\Z_2$ orbifold of $\mathrm{Ex}(\mathrm{SU}(2)_{24})$ \\
		\atlasid{B10-00303} & $48/17$ & 6 & $\Z_2\times\Z_2$ orbifold of $\mathrm{Ex}(\mathrm{SU}(2)_{32})$ \\
		\atlasid{B12-00772} & $20/7$ & 3 & $\Z_2\times\Z_2$ orbifold of $\mathrm{Ex}(\mathrm{SU}(2)_{40})$ \\
		\atlasid{B12-00079} & $94/25$ & 13 & $\Z_2\times\Z_2$ orbifold of $\mathrm{Ex}(\mathrm{SU}(2)_1\otimes\mathrm{SU}(2)_{23})$ \\
		\midrule
		\multicolumn{4}{@{}l}{\emph{Commutants}} \\
		\atlasid{B10-00195} & $92/35$ & 7 & commutant of $(G_2)_1\otimes\mathrm{SU}(2)_{12}$ in $V_{E_8}$ \\
		\atlasid{B12-01018} & $16/5$ & 9 & commutant of $(G_2)_1$ in the $\Z_3$ orbifold of $(G_2)_3$ \\
		\atlasid{B12-00783} & $36/7$ & 26 & commutant of $\mathrm{SU}(2)_{40}$ in $V_{E_8}$ \\
		\midrule
		\multicolumn{4}{@{}l}{\emph{Exotic}} \\
		\atlasid{B11-00075} & $5$ & 20 & subalgebra of $V_{A_5}$ generated by $15$ Ising vectors \\
		\bottomrule
	\end{tabular}
	\caption[]{The $17$ viable candidates with $1<c\le8$ and no currents, with the number $a_{0,2}$ of weight-two states of the vacuum and the VOA that realizes them \cite{VOAClassification:2026}. $\mathrm{Ex}$ denotes a simple-current extension, $\mathrm{PF}_k=\mathrm{SU}(2)_k/\mathrm U(1)$ the parafermion algebra, and $\mathcal W(\frac45)$, $\mathcal W(\frac67)$ the extensions of $L(\frac45,0)$ and $L(\frac67,0)$ by their simple currents of weight $3$ and $5$.}
	\label{tab:currentless}
\end{table}

\paragraph{The standard constructions} Minimal models and parafermions have no currents, and the extensions in the table add only states of weight two or more. The smallest example is the product of the Ising and the tricritical Ising model, extended by the product of their fields of weights $\frac12$ and $\frac32$. In $V_L^+$ the sign change of the lattice removes the Cartan currents, and $L$ has no roots. In the four $\Z_2\times\Z_2$ orbifolds the group consists of the rotations by $\pi$ about three orthogonal axes of $\mathrm{SU}(2)$, acting diagonally in the last case. No current is invariant under all three. The twisted modules start at weight $k/16\ge\frac32$, where $k$ is the total level, so they add no currents either. These orbifolds do not change the modular datum: the same data also carry the candidates of the original theories, which do have currents.
Six VOAs in the table, those with $c=\frac65,\frac{16}{11},\frac{58}{35},\frac{19}{10},\frac{16}7$ and the orbifold $V_L^+$ at $c=2$, are generated by two Ising vectors \cite{LamYamadaYamauchi:2005}. They also appear as subalgebras of the moonshine module, and the characters of their commutants were computed in \cite{BaeHarveyLeeLeeRayhaun:2021}.

\paragraph{The exotic candidate: the characters} The datum \atlasid{B11-00075} has eleven modules. Its quantum dimensions lie in $\Z[\sqrt3]$, and $\sum_id_i^2=672+384\sqrt3$. At $c=5$ every nonvacuum module has $h>\frac c{24}=\frac5{24}$, so the space has no principal coordinate, and its only admissible character is the one in Table~\ref{tab:c5}. The bootstrap thus predicts a chiral algebra with $20$ states of weight two and no currents. A comparison with the affine VOA $\mathrm{SU}(6)_1=V_{A_5}$, which has the same central charge, shows where to look for it. The sum of the vacuum character and of the character with $h=1$ and $a_{i,0}=35$ is the vacuum character of $V_{A_5}$. The rows with $h=\frac5{12}$ and $\frac23$ are the characters of the modules of $V_{A_5}$ with ground states $\C^6$ and $\Lambda^2\C^6$, and the two modules with $h=\frac34$ together give the one with ground states $\Lambda^3\C^6$. So one expects a subalgebra $U\subset V_{A_5}$ with the same conformal vector and
\begin{equation}
	V_{A_5}=U\oplus N,
	\label{eq:c5split}
\end{equation}
where $N$ is a simple $U$-module that contains all $35$ currents of $\mathrm{SU}(6)_1$. The other five modules of $U$ do not occur in the modules of $V_{A_5}$.

\begin{table}[!htbp]
	\centering\small
	\begin{tabular}{@{}cccrrrrrl@{}}
		\toprule
		$h_i$ & modules & $d_i$ & $a_{i,0}$ & $a_{i,1}$ & $a_{i,2}$ & $a_{i,3}$ & $a_{i,4}$ & contained in \\
		\midrule
		$0$ & 1 & $1$ & 1 & 0 & 20 & 80 & 335 & $V_{A_5}$ \\
		$1$ & 1 & $7+4\sqrt3$ & 35 & 240 & 1175 & 4575 & 15465 & $V_{A_5}$ \\
		$5/12$ & 1 & $8+4\sqrt3$ & 6 & 90 & 510 & 2280 & 8250 & $\C^6$ \\
		$2/3$ & 1 & $8+4\sqrt3$ & 15 & 141 & 765 & 3180 & 11190 & $\Lambda^2\C^6$ \\
		$3/4$ & 2 & $4+2\sqrt3$ & 10 & 80 & 440 & 1766 & 6190 & $\Lambda^3\C^6$ \\
		$1/4$ & 1 & $6+4\sqrt3$ & 5 & 49 & 345 & 1550 & 5850 & --- \\
		$5/16$ & 1 & $6+4\sqrt3$ & 4 & 60 & 380 & 1700 & 6300 & --- \\
		$13/16$ & 1 & $6+4\sqrt3$ & 20 & 160 & 824 & 3340 & 11520 & --- \\
		$1$ & 2 & $3+2\sqrt3$ & 15 & 115 & 540 & 2135 & 7154 & --- \\
		\bottomrule
	\end{tabular}
	\caption[]{The character vector of \atlasid{B11-00075} at $c=5$, with the quantum dimensions $d_i$. The last column gives the module of $V_{A_5}$, labelled by its ground states, in which the module of $U$ occurs.}
	\label{tab:c5}
\end{table}

\paragraph{\texorpdfstring{$\mathrm{Alt}_5$}{Alt5} Majorana algebra: relation to the Monster} In the Haagerup family of Section~\ref{sec:haagerup}, the currents organize the weight-two states that generate the VOA. Here there are none, and a finite group takes their place. The symmetric group $S_5$ has an irreducible representation of dimension six. Through it, $S_5$ acts on $\C^6$, and hence on $\mathrm{SU}(6)_1$. The VOA $U$ is generated by one $S_5$ orbit of Ising vectors, that is, of weight-two states $e$ whose modes form a Virasoro algebra of central charge $\frac12$ \cite{Miyamoto:1996}. The orbit has $15$ elements $e_t$, labelled by the $15$ double transpositions $t=(ab)(cd)$ of $S_5$, and the conformal vector of $V_{A_5}$ is
\begin{equation}
	\omega=\frac23\sum_te_t.
	\label{eq:c5omega}
\end{equation}
The Ising vectors do not commute with each other. With the normalization $(e_t,e_t)=\frac14$, their inner products depend only on the order of the product $st$ in $S_5$:
\begin{equation}
	(e_s,e_t)=\frac1{2^5},\ \frac1{2^8},\ \frac3{2^9}\qquad\text{for $st$ of order $2$, $3$, $5$.}
\end{equation}
These are three of the values that Sakuma's theorem allows for a pair of Ising vectors \cite{Sakuma:2007}, and they are familiar from the Monster. If $s$ and $t$ commute, then $e_s$, $e_t$ and $e_{st}$ generate the VOA with $c=\frac65$ in the first row of Table~\ref{tab:currentless}. There are five such triples, one for each of the five points on which $S_5$ acts. The $e_t$ and their products of weight two span a space of dimension $20$, which is all of $U$ at weight two. The VOA generated in this way has no currents, it satisfies~\eqref{eq:c5split}, and its eleven modules have the characters of Table~\ref{tab:c5}.

The algebra of the weight-two states of $U$ is known from the study of the Monster group. A \emph{Majorana representation} of a group assigns to its involutions vectors that multiply like Ising vectors in the moonshine module $V^\natural$. Ivanov and Seress showed that the alternating group $\mathrm{Alt}_5\subset S_5$ has exactly two such representations, of dimensions $20$ and $26$, and that both occur in the Monster \cite{IvanovSeress:2012}. In their normalization the squared length of the identity is $2c$, and it equals $10$ in dimension $20$ and $\frac{72}7$ in dimension $26$. The weight-two states of $U$, with $c=5$, form the first one.

In the Monster, the corresponding $\mathrm{Alt}_5$ has elements of order $2$, $3$ and $5$ in the classes $2A$, $3C$ and $5A$, and its centralizer is $U_3(8){:}3$ \cite[Table~3]{DietrichLeePisaniPopiel:2024}. Each $2A$ involution comes from an Ising vector of $V^\natural$ \cite{Miyamoto:1996}, so $V^\natural$ also contains fifteen Ising vectors with the inner products given above. This pair of subgroups appears in the list of Bae, Harvey, Lee, Lee and Rayhaun, but not among the pairs whose chiral algebras were known \cite[Table~1]{BaeHarveyLeeLeeRayhaun:2021}. The agreement at weight two does not by itself show that the fifteen Ising vectors of $V^\natural$ generate a VOA isomorphic to $U$. To our knowledge, no earlier work constructs the VOA $U$ or determines its modules.

The usual building blocks of VOAs without currents do not produce $U$. If $U$ were an extension of $V_L^+$ for a lattice $L$ of rank five, the quantum dimension of $N$ would be rational. If it were an extension of ten commuting Ising models, this dimension would lie in $\Q(\sqrt2)$. But it is $7+4\sqrt3$. The gluing principle does not help either: the complex conjugate datum has no candidate at $c=3$, so $U$ is not the commutant of a partner in $V_{E_8}$. The module category is unusual too. Ng, Rowell and Wen suggested that a category with this datum could arise by condensation from the Drinfeld centre of a near-group category of type $\Z_{12}+12$ \cite{NgRowellWen2025}, a type studied in \cite{EvansGannon:2014}. They also found that the datum allows only one condensable algebra besides the trivial one, the sum of the vacuum and a module of dimension $7+4\sqrt3$, and that condensing it gives a category with the fusion rules of $\Z_2\times\Z_3$. The extension~\eqref{eq:c5split} realizes this prediction: $N$ has this dimension, and $\mathrm{SU}(6)_1$ has the fusion rules of $\Z_6$. We are not aware of an earlier construction of such a category. Here it is the module category of an explicit VOA inside $\mathrm{SU}(6)_1$.

\paragraph{Central charges above eight} There are $146$ viable candidates without spin-one currents for $8<c<24$. They lie on $32$ data and have $c\ge\frac{132}7$ as summarized in  Table~\ref{tab:currentless24}. Among these modular data, $24$ have a known partner without spin-one currents. With one exception, the sum~\eqref{eq:glue} with such a partner equals $J(\tau)$, the character of the moonshine module $V^\natural$. A single rank-ten candidate at $c=116/5$ (\atlasid{B10-00074}) gives $J(\tau)+24$. This suggests that many of the candidates are commutants in $V^\natural$. Indeed, ten of them have the characters of the commutants studied in \cite{BaeHarveyLeeLeeRayhaun:2021}. Fifteen other candidates have the characters expected for extensions, commutants and orbifolds of these VOAs or for orbifolds $V_L^+$ with $L$ in the Leech lattice. We leave the remaining $121$ for future work.
\begin{table}[t!]
	\centering\small
	\begin{tabular}{@{}lcrrll@{}}
		\toprule
		datum & $c$ & number & $a_{0,2}$ & partner & VOA \\
		\midrule
		\multicolumn{6}{@{}l}{\emph{Commutants in the moonshine module}} \\
		\atlasid{B09-00034} & $152/7$ & 1 & 18316 & \atlasid{B09-00035} & $\mathrm{VHN}^\natural$ ($\mathrm{HN}$) \\
		\atlasid{B11-00130} & $22$ & 1 & 22528 & \atlasid{B11-00132} & $\widetilde{\mathcal W}_{D_{4A}}$ ($2^{22}.\mathrm{McL}$) \\
		\atlasid{B12-00984} & $221/10$ & 1 & 24310 & \atlasid{B12-00991} & $\widetilde{\mathcal W}_{D_{4B}}$ ($F_4(2)$) \\
		\atlasid{B06-00020} & $782/35$ & 1 & 30889 & \atlasid{B06-00023} & $\mathrm{VF}_{23}^\natural$ ($\mathrm{Fi}_{23}$) \\
		\atlasid{B05-00023} & $248/11$ & 1 & 30876 & \atlasid{B05-00018} & $\mathrm{VT}^\natural$ ($\mathrm{Th}$) \\
		\atlasid{B08-00059} & $114/5$ & 1 & 48621 & \atlasid{B08-00056} & $\widetilde{\mathcal W}_{D_{2A}}$ (${}^2\!E_6(2)$) \\
		\atlasid{B09-00298} & $23$ & 1 & 46851 & \atlasid{B09-00295} & $\widetilde{\mathcal W}_{D_{2B}}$ ($2^{22}.\mathrm{Co}_2$) \\
		\atlasid{B10-00327} & $23$ & 1 & 38226 & \atlasid{B10-00328} & $\widetilde{\mathcal W}_{\Z_{4A}}$ ($2^{22}.\mathrm{Co}_3$) \\
		\atlasid{B06-00039} & $116/5$ & 1 & 57478 & \atlasid{B06-00036} & $\mathrm{VF}_{24}^\natural$ ($\mathrm{Fi}_{24}'$) \\
		\atlasid{B03-00020} & $47/2$ & 1 & 96256 & \atlasid{B03-00019} & $\mathrm V\mathbb B^\natural$ ($\mathbb B$) \\
		\midrule
		\multicolumn{6}{@{}l}{\emph{Other data with a known partner}} \\
		\atlasid{B12-00772} & $132/7$ & 1 & 3960 & \atlasid{B12-00783} & --- \\
		\atlasid{B11-00080} & $19$ & 1 & 3382 & \atlasid{B11-00075} & --- \\
		\atlasid{B12-00084} & $506/25$ & 1 & 7337 & \atlasid{B12-00079} & --- \\
		\atlasid{B12-00066} & $102/5$ & 1 & 6681 & \atlasid{B12-00069} & --- \\
		\atlasid{B12-01025} & $104/5$ & 1 & 8164 & \atlasid{B12-01018} & --- \\
		\atlasid{B10-00304} & $360/17$ & 1 & 7260 & \atlasid{B10-00303} & --- \\
		\atlasid{B08-00271} & $276/13$ & 1 & 10902 & \atlasid{B08-00280} & --- \\
		\atlasid{B10-00210} & $748/35$ & 1 & 14586 & \atlasid{B10-00195} & commutant of $L(\frac{88}{91},0)$ in \atlasid{B12-01214} \\[2pt]
		\atlasid{B12-01214} & $1452/65$ & 1 & 14774 & \atlasid{B12-01261} & commutant of $L(\frac{25}{26},0)$ in \atlasid{B06-00078} \\
		\atlasid{B11-00145} & $23$ & 1 & 33166 & \atlasid{B11-00142} & $V_L^+$, $L=v^\perp$ with $v^2=8$ \\
		\atlasid{B12-01296} & $23$ & 1 & 29679 & \atlasid{B12-01299} & $V_L^+$, $L=v^\perp$ with $v^2=10$ \\
		\atlasid{B09-00059} & $162/7$ & 1 & 35973 & \atlasid{B09-00056} & extension of $\mathcal W(\frac45)\otimes\mathrm{VF}_{23}^\natural$ \\
		\atlasid{B10-00074} & $116/5$ & 3 & 28856--31672 & \atlasid{B10-00067} & 2 of 3: $\Z_2$ orbifolds of $\mathrm{VF}_{24}^\natural$ \\
		\atlasid{B06-00078} & $233/10$ & 1 & 51054 & \atlasid{B06-00093} & extension of $L(\frac12,0)\otimes\widetilde{\mathcal W}_{D_{2A}}$ \\
		\midrule
		\multicolumn{6}{@{}l}{\emph{Data without a known partner}} \\
		\atlasid{B09-00082} & $23$ & 1 & 8669 & --- & --- \\
		\atlasid{B10-00091} & $23$ & 1 & 19846 & --- & --- \\
		\atlasid{B12-01020} & $116/5$ & 56 & 10024--12691 & --- & --- \\
		\atlasid{B11-00024} & $47/2$ & 37 & 20446--30877 & --- & 1 of 37: extension of $L(\frac{21}{22},0)\otimes\mathrm{VT}^\natural$ \\
		\atlasid{B11-00093} & $47/2$ & 2 & 20575--20759 & --- & --- \\
		\atlasid{B12-00170} & $47/2$ & 12 & 48256--50560 & --- & 3 of 12: $\Z_2$ orbifolds of $\mathrm V\mathbb B^\natural$ \\
		\atlasid{B12-00339} & $47/2$ & 2 & 48172--48180 & --- & 1 of 2: $\Z_2$ orbifold of $\mathrm V\mathbb B^\natural$ \\
		\atlasid{B12-01048} & $47/2$ & 9 & 26728--48622 & --- & 2 of 9: contain $\widetilde{\mathcal W}_{D_{4B}}$ or $\widetilde{\mathcal W}_{D_{2A}}$ \\
		\bottomrule
	\end{tabular}
	\caption[]{The $146$ viable candidates without spin-one currents at $8<c<24$, counted up to the automorphisms of the datum. The third column gives their number on each datum, and $a_{0,2}$ is the number of weight-two states of the vacuum or its range. The partner has central charge $24-c$ with no currents whose VOA is presented in Table~\ref{tab:currentless} or has central charge at most one. The last column gives the VOA with its inner automorphism group in parentheses, suggested by the characters. Here $\mathbb B$ is the Baby Monster, and $v$ is a vector of the Leech lattice. The other notation is that of Table~\ref{tab:currentless}.}
	\label{tab:currentless24}
\end{table}

\paragraph{Outlook}
The $107$ data with no candidate at $1<c\le8$ isolate a question
that tensoring cannot answer. All admit viable candidates eight
units higher, yet for $23$ we still lack a construction there.
These cases test whether the first central charge allowed by the
character bootstrap is also the first at which a VOA exists.
For data already realized at lower charge, separating the tensor
products from the other viable orbits singles out the characters that
require a different construction.

\section{Code and website}
\label{sec:code}
\paragraph{}
Two resources accompany this paper.
\begin{itemize}[leftmargin=2em,itemsep=2pt,topsep=4pt]
	\item \emph{The code.} The repository \texttt{rcft-landscape-classify} contains the programs for the Riemann--Hilbert completion of Section~\ref{sec:review-rh}, for the tests of Section~\ref{sec:exclusion}, and for the identification of the viable candidates. It is available on GitHub at \url{https://github.com/YPWang0818/rcft-landscape-classify}.
	\item \emph{The website.} The website, VOA Wiki, will catalogue all identified VOAs and the viable candidates, and it will be updated over time. The website is available at \mbox{\url{https://voawiki.org}}.
\end{itemize}

\appendix

\section{The setup of the SDP for the character bootstrap}
\label{appendix:2}
In this appendix we give the numerical setup of the semidefinite programs that constrain the Virasoro multiplicities $b_{i,n}$. The constraint is the crossing equation~\eqref{eq:crossing},
\begin{equation}
	\chi_{i}(\tau)= \sum_{j = 0}^{N_{P}-1}S_{ij}\chi_{j}\Big(-\frac{1}{\tau}\Big).
\end{equation}
We assume that $S$ is real and symmetric with $S^2=1$. Complex $S$ needs a technical modification, discussed in Appendix~\ref{app:complex}.

Since $(-i\tau)^{1/4}\eta(\tau)$ is invariant under $\tau\mapsto-1/\tau$, we can multiply the characters by it without changing the crossing equation. The functions $\tilde{\chi}_{i}(\tau) \equiv (-i\tau)^{1/4}\eta(\tau)\chi_{i}(\tau)$ satisfy
\begin{equation}
	\tilde{\chi}_{i}(\tau) = \sum_{j  = 0}^{N_{P} -1}S_{ij}\tilde{\chi}_{j}\Big(-\frac{1}{\tau}\Big),
\end{equation}
and they decompose into blocks. With the elementary exponentials
\begin{equation}
	\mathcal E_{i, n}(\tau) \equiv (-i\tau)^{1/4}\e^{2\pi i \tau \left(h_{i}+ n -\frac{c -1}{24}\right)},
\end{equation}
we have, for $i \neq 0$,
\begin{equation}
	\tilde{\chi}_{i}(\tau) = \sum_{n = 0}^{\infty}b_{i, n}\left(-i\tau\right)^{1/4}\eta(\tau)\hat{\chi}_{h_{i} + n}\left(\tau\right) = \sum_{n = 0}^{\infty}b_{i,n}\mathcal E_{i, n}(\tau),
\end{equation}
while for the vacuum the factor $(1-q)$ of $\hat{\chi}_{0}$ gives
\begin{equation}
	\tilde{\chi}_{0}(\tau) = b_{0,0}\left[\mathcal E_{0, 0}(\tau) - \mathcal E_{0, 1}(\tau)\right] + \sum_{n = 1}^{\infty}b_{0,n}\mathcal E_{0, n}(\tau).
\end{equation}
As in Section~\ref{sec:sdp}, the crossing equation becomes a linear relation among the $b_{i,n}$,
\begin{equation}
	\sum_{n =0}^{\infty}\sum_{i = 0}^{N_{P} -1}b_{i, n}\tilde{F}_{i, n}(\lambda, \tau) = 0,
\end{equation}
where, for $(i, n) \neq (0, 0)$,
\begin{equation}\label{fgen}
	\tilde{F}_{i, n}(\lambda, \tau)= \lambda_{i}\,\mathcal E_{i, n}(\tau) - \sum_{j = 0}^{N_{P} -1}\lambda_{j}S_{ij}\,\mathcal E_{i, n}\Big(-\frac{1}{\tau}\Big),
\end{equation}
and the vacuum block carries the null-vector correction
\begin{equation}
	\tilde{F}_{0, 0}(\lambda, \tau) = \tilde{F}^{\,\rm gen}_{0, 0}(\lambda, \tau) - \tilde{F}^{\,\rm gen}_{0, 1}(\lambda, \tau),
\end{equation}
with $\tilde{F}^{\,\rm gen}_{0, n}$ the generic expression~\eqref{fgen} at $i = 0$. The functional~\eqref{eq:ansatz} applied to $\tilde F_{i,n}$ gives the same bounds as applied to $F_{i,n}$, since the two differ by the common factor $(-i\tau)^{1/4}\eta(\tau)$, which is invariant under $\tau\mapsto-1/\tau$; we work with $\tilde F_{i,n}$ from now on.

For convenience define $\beta = -i\tau$, so that the positive imaginary $\tau$ axis becomes the positive real $\beta$ axis, and the self-dual point is $\beta=1$. With $y_{i,n} = 2\pi\big(h_{i}+n -\frac{c -1}{24}\big)$, the generic $\tilde{F}_{i, n}$ is
\begin{equation}
	\tilde{F}_{i, n}\left(\lambda, \beta\right)  = \lambda_{i}\beta^{1/4}\e^{-\beta y_{i,n}} - \sum_{j = 0}^{N_{P} -1}\lambda_{j}S_{ij}\beta^{-1/4}\e^{-y_{i,n}/\beta}.
\end{equation}
Since $\tau\,d/d\tau = \beta\,d/d\beta$, the functional~\eqref{eq:ansatz} can be evaluated on the real $\beta$ axis, where it is real because $S$ is real.

The derivatives that enter the functional are
\begin{equation}\label{DlDbmFnk}
	\frac{\pd}{\pd\lambda_{k}}\Big(\beta \frac{d}{d\beta}\Big)^{m}\left.\tilde{F}_{i, n}(\lambda, \beta)\right|_{\beta  = 1, \lambda = 0} = \left(\delta_{ik} - (-1)^{m}S_{ik}\right)\mathcal P_{m}\big(y_{i,n}, \tfrac{1}{4}\big)\e^{-y_{i,n}},
\end{equation}
where $\mathcal P_{m}(x, b)$ is the polynomial
\begin{equation}
	\mathcal P_{m}(x, b)= \sum_{l =0}^{m}\binom{m}{l}\mathcal T_{l}(-x)\,b^{m -l}, \qquad \mathcal P_{0} = 1, \quad \mathcal P_{1} = b - x, \quad \mathcal P_{2} = b^{2} - 2bx + x^{2} - x, \quad\dots,
\end{equation}
which also satisfies the recursion $\mathcal P_{m+1}=(b-x)\mathcal P_m+x\,\pd_x\mathcal P_m$. Here $\mathcal T_{l}(x)$ is the Touchard polynomial, $\mathcal T_{l}(x) = \sum_{k=0}^{l} \mathcal S(l,k)\,x^{k}$ with $\mathcal S(l,k)$ the Stirling numbers of the second kind, which is computed by the recursion
\begin{equation}
	\mathcal T_{0}(x) = 1, \qquad \mathcal T_{l+1}(x) = x\left(\mathcal T_{l}(x) + \mathcal T{}'_{l}(x)\right).
\end{equation}

To derive~\eqref{DlDbmFnk}, first evaluate $\left(\beta\frac{d}{d\beta}\right)^{m}\left[\beta^{b}\e^{-\beta x}\right]$ at $\beta=1$. With $\beta = \e^{s}$,
\begin{equation}
	\left(\beta\frac{d}{d\beta}\right)^{m}\left. \left[\beta^{b}\e^{-\beta x}\right] \right|_{\beta =1} = \left(\frac{d}{ds}\right)^{m}\left.\left[\e^{bs}\e^{-x\e^{s}} \right] \right|_{s = 0} = \left.\e^{bs}\left(\frac{d}{ds} + b\right)^{m}\e^{-x\e^{s}}\right|_{s = 0}.
\end{equation}
The generating function of the Touchard polynomials,
\begin{equation}
	\exp\left[x\left(\e^{s} -1\right)\right] = \sum_{l =0}^{\infty}\mathcal T_{l}(x)\frac{s^{l}}{l!},
\end{equation}
gives $\e^{-x\e^{s}} = \e^{-x}\sum_{l}\mathcal T_{l}(-x)\,s^{l}/l!$, so the expression becomes
\begin{equation}
	\left\{\left(\frac{d}{ds} + b\right)^{m}\sum_{l = 0}^{\infty}\left.\mathcal T_{l}(-x)\frac{s^{l}}{l!}\right|_{s = 0}\right\}\e^{-x} = \left\{\sum_{l = 0}^{m}\binom{m}{l}\mathcal T_{l}(-x)\,b^{m-l}\right\} \e^{-x} = \mathcal P_{m}(x, b)\,\e^{-x}.
\end{equation}
The same derivation with $s \rightarrow -s$ gives
\begin{equation}
	\left(\beta \frac{d}{d\beta}\right)^{m}\left.\left[\beta^{-b}\e^{-\frac{x}{\beta}}\right]\right|_{\beta =1}  = (-1)^{m}\mathcal P_{m}(x, b)\,\e^{-x}.
\end{equation}
Taking $\pd/\pd\lambda_{k}$ of $\tilde F_{i,n}$ picks out $\delta_{ik}\beta^{1/4}\e^{-\beta y} - S_{ik}\beta^{-1/4}\e^{-y/\beta}$ with $y = y_{i,n}$ and $b = \frac14$, and~\eqref{DlDbmFnk} follows.

Applying~\eqref{DlDbmFnk} to the ansatz~\eqref{eq:ansatz}, we get
\begin{equation}
	\alpha\big(\tilde{F}_{i, n}\big) = \sum_{m = 0}^{M_{\max}}\big[R^{(m)}A_m\big]_i\,\mathcal P_{m}\big(y_{i, n}, \tfrac14\big)\e^{-y_{i,n}},
	\qquad R^{(m)}=1-(-1)^mS,
\end{equation}
with $A_m=(A_{m,0},\dots,A_{m,N_P-1})$. Since $S$ is real and symmetric with $S^2=1$, its eigenvalues are $\pm1$, and $R^{(m)}=2\Pi^{(m)}$, where $\Pi^{(m)}$ is the orthogonal projector onto the eigenspace of $S$ with eigenvalue $-(-1)^m$. (This is the singular value decomposition of $R^{(m)}$, with all nonzero singular values equal to two.) Let $\bm v^{(m)}_r$, $r=1,\dots,N^{(m)}$, be an orthonormal basis of that eigenspace. Then
\begin{equation}
	\alpha\big(\tilde{F}_{i, n}\big) = \sum_{m = 0}^{M_{\max}}\sum_{r = 1}^{N^{(m)}}w_{m, r}\,C_{(i, n)}^{m, r} \equiv \bm{w}\cdot \bm{C}_{(i, n)},\qquad w_{m,r}=2\,\bm v^{(m)}_r\cdot A_m,
\end{equation}
and the search space becomes $\bm w\in\mathbb R^{N_w}$ instead of the $A_{m,k}$, with $N_w=\sum_mN^{(m)}=\lceil\frac{M_{\max}+1}2\rceil n_-+\lfloor\frac{M_{\max}+1}2\rfloor n_+$, where $n_\pm$ is the multiplicity of the eigenvalue $\pm1$ of $S$. The components of $\bm C_{(i,n)}$ are
\begin{equation}
	\begin{dcases}
		\big[\bm{C}_{(i, n)}\big]_{m,r} =  v^{(m)}_{r,i}\,\mathcal P_{m}\big(y_{i, n}, \tfrac14\big)\e^{-y_{i, n}}, & (i, n)\neq (0, 0), \\
		\big[\bm{C}_{(0, 0)}\big]_{m,r}   = v^{(m)}_{r, 0}\Big[\mathcal P_{m}\big(y_{0, 0}, \tfrac14\big)\e^{-y_{0,0}} - \mathcal P_{m}\big(y_{0, 1}, \tfrac14\big)\e^{-y_{0, 1}}\Big],
	\end{dcases}
	\label{eq:Cvec}
\end{equation}
where the second line carries the null-vector correction of the vacuum. The zeroth derivative alone never constrains anything: a non-negative vector cannot lie in the $-1$ eigenspace of $S$, whose first row is positive.

Let $\Sigma$ be the set of blocks whose multiplicities have assumed values $\bar b_{i,n}$, with $(0,0)\in\Sigma$ and $\bar b_{0,0}=1$. For the target function $\Phi = \sum_{(i,n)\in\Sigma}\bar b_{i, n}\tilde{F}_{i, n}$,
\begin{equation}
	\alpha\left(\Phi\right) = \sum_{(i, n)\in\Sigma}\bar b_{i, n}\,\bm{C}_{(i, n)}\cdot \bm{w} \equiv \bm{\Phi} \cdot \bm{w}.
\end{equation}
Let $(i_{0}, n_{0})\notin \Sigma$ be the target and $\bm{\nu} \equiv \bm C_{(i_{0}, n_{0})}$. The crossing equation gives
\begin{equation}
	\bm{\Phi} \cdot\bm{w} + b_{i_0,n_0}\,\bm{\nu} \cdot \bm{w} + \sum_{(i,n)\in{\cal U}} b_{i,n}\,\bm{C}_{(i, n)}\cdot \bm{w} = 0,
	\qquad {\cal U}=\big\{(i,n)\notin\Sigma\cup\{(i_0,n_0)\}\big\},
\end{equation}
from which we obtain the programs:
\begin{itemize}
	\item \textbf{Upper bound:} $b_{\max} = \min_{\bm w}\left(-\bm{\Phi}\cdot \bm{w}\right)$ subject to $\bm{\nu}\cdot\bm{w} = 1$ and $\bm{C}_{(i,n)}\cdot \bm{w} \geq 0$ for $(i, n) \in {\cal U}$.
	\item \textbf{Lower bound:} $b_{\min} = \max_{\bm w}\left(\bm{\Phi}\cdot \bm{w}\right)$ subject to $\bm{\nu}\cdot\bm{w} = -1$ and $\bm{C}_{(i,n)}\cdot \bm{w} \geq 0$ for $(i, n) \in {\cal U}$.
	\item \textbf{Exclusion:} find $\bm w$ with $\bm{\Phi}\cdot \bm{w} = 1$ and $\bm{C}_{(i, n)}\cdot \bm{w}\geq 0$ for $(i, n)\notin \Sigma$. If this program has a solution, the assumed values are not compatible with crossing.
\end{itemize}
A bound program has three outcomes: an optimal value, which gives the bound; no feasible functional, in which case the target is unconstrained at this cutoff; or an unbounded objective, whose improving direction is a solution of the exclusion program, so that the assumed values are inconsistent. The interval $[b_{\min},b_{\max}]$ is rounded inward to the integers $\lceil b_{\min}-\varepsilon\rceil,\dots,\lfloor b_{\max}+\varepsilon\rfloor$, with a tolerance $\varepsilon=\max(10^{-6},10\gamma)$ set by the duality gap $\gamma$ of the solver.

\paragraph{Monotonicity} Suppose that a block $(j,k)\in{\cal U}$ is assigned a value $\bar b_{j,k}\ge0$. The constraint $\bm C_{(j,k)}\cdot\bm w\ge0$ is dropped, so the feasible set of the upper-bound program grows, and the objective becomes $\bm\Phi'=\bm\Phi+\bar b_{j,k}\bm C_{(j,k)}$. For every $\bm w$ that was feasible before, $\bm\Phi'\cdot\bm w\ge\bm\Phi\cdot\bm w$, so the maximum of the objective can only increase and $b_{\max}$ can only decrease; likewise $b_{\min}$ can only increase.

\paragraph{The polynomial matrix program} The set ${\cal U}$ is infinite. Let $n^0_i$ be the lowest level of row $i$ in ${\cal U}$. For $n\ge n^0_i$,
\begin{equation}
	\e^{y_{i,n}}\,\bm{C}_{(i, n)}\cdot\bm{w}= p_i(n-n^0_i),\qquad
	p_{i}(t) = \sum_{m, r}w_{m, r}\,v^{(m)}_{r,i}\,\mathcal P_{m}\big(y_{i,n^0_i} + 2\pi t, \tfrac14\big),
\end{equation}
a polynomial of degree $M_{\max}$ in $t$ whose coefficients are linear in $\bm w$. We strengthen the conditions $p_i(t)\ge0$ at $t=0,1,2,\dots$ to $p_i(t)\ge0$ for every real $t\ge0$. By the Markov--Luk\'acs theorem this holds if and only if $p_i(t)=\sigma_0(t)+t\,\sigma_1(t)$ with $\sigma_0,\sigma_1$ sums of squares of polynomials, a semidefinite condition. The result is a polynomial matrix program, which can be solved numerically to high precision~\cite{SimmonsDuffin:2015,LandrySimmonsDuffin:2019}. Since the positivity condition is stronger, the bounds obtained are weaker; to recover part of the difference, the first $n_{\rm ex}$ levels of each row are imposed as separate linear inequalities, and the polynomial condition only from level $n^0_i+n_{\rm ex}$ on. The programs are solved at several hundred bits of precision, because the factors $\e^{-y_{i,n}}$ span many orders of magnitude.

\subsection{Crossing constraint for complex modular data}
\label{app:complex}
So far we assumed that $S$ is real, symmetric and involutive. For complex representations, where $S$ is complex symmetric with $S^{2} = C\neq1$, a modification is needed.

As in Section~\ref{sec:review-data}, such data are characterized by the pair $(N_{r}, N_{c})$: $N_{r}$ self-conjugate modules, the vacuum among them, and $N_{c}$ conjugate pairs, with $N_{r} + 2N_{c} = N_{P}$. In our order of the modules (self-conjugate modules, pair representatives, their conjugates) the charge conjugation is the block permutation
\begin{equation}
	C=\begin{pmatrix}1_{N_r}&0&0\\0&0&1_{N_c}\\0&1_{N_c}&0\end{pmatrix}.
	\label{Cmatexplicit}
\end{equation}
Since $S$ is symmetric and unitary, $\overline{S} = S^{\dagger} = S^{-1} = SC$, where $\overline{S}$ is the entrywise complex conjugate. Therefore
\begin{equation}
	\begin{dcases}
		\overline{S}_{ij} = S_{ij}, & j \text{ self-conjugate}, \\
		\overline{S}_{ij} = S_{i\bar j}, & j\text{ in a conjugate pair}.
	\end{dcases}
\end{equation}
Conjugate modules have equal characters, $\chi_{\bar j}=\chi_j$ (Section~\ref{sec:review-data}), so
\begin{equation}
	\begin{aligned}
	\sum_{j}S_{ij} \chi_{j}(\tau) &= \sum_{j\ \text{self-conj.}} S_{ij}\,\chi_{j}(\tau) + \sum_{j\ \text{pair rep.}}\big(S_{ij}+S_{i\bar j}\big)\chi_{j}(\tau)\\
	&= \sum_{j\ \text{self-conj.}}S_{ij}\,\chi_{j}(\tau) + \sum_{j\ \text{pair rep.}}2\operatorname{Re}S_{ij}\,\chi_{j}(\tau),
	\end{aligned}
\end{equation}
which is the reduced matrix $S'$ of~\eqref{eq:reduction}. The weighted reduced vector with $N_{r} + N_{c}$ components, $\chi_W=W\chi_{\rm red}=\big(\chi_{j}\ (j\text{ self-conjugate}),\ \sqrt{2}\,\chi_{j}\ (j\text{ a pair representative})\big)$, satisfies the crossing equation
\begin{equation}
	(\chi_W)_{i}(\tau)  = \sum_{j = 0}^{N_{r} + N_{c} -1}\left(S_{\rm red}\right)_{ij}\,(\chi_W)_j\Big(-\frac1\tau\Big),
\end{equation}
where $S_{\rm red}=WS'W^{-1}$ is
\begin{equation}
	\left(S_{\rm red}\right)_{ij} = \begin{dcases}
		S_{ij}, & i,j\text{ self-conjugate},\\
		\sqrt{2}\operatorname{Re}S_{ij}, & \text{one of $i,j$ self-conjugate, the other a pair representative}, \\
		2\operatorname{Re}S_{ij}, & i,j\text{ pair representatives}.
	\end{dcases}
\end{equation}
The matrix $S_{\rm red}$ is real and symmetric, and $S_{\rm red}^{2} = 1$.
The weighted characters therefore obey the real crossing equation~\eqref{eq:crossing} with $S$ replaced by $S_{\rm red}$. Each block in a row representing a conjugate pair carries the weight $\mu_j=\sqrt{2}$.

\section{Setup for the MLDE extension}
\label{app:mlde}

The modular linear differential equation (MLDE) extends a truncated
character vector without using the fundamental matrix. We use it
to check sampled reconstructions
(Section~\ref{sec:exclusion}).

\paragraph{Serre derivatives and the Wronskian} The Serre derivative $D_r=\theta-\frac r{12}E_2$, with $\theta=q\,d/dq$, maps modular forms of weight $r$ to weight $r+2$; write $D^m=D_{2m-2}\cdots D_2D_0$. The modular forms for $SL(2,\Z)$ form the ring $\C[E_4,E_6]$, and $M_w$ denotes the space of those of weight $w$. Let $\chi_0,\dots,\chi_{d'-1}$ be linearly independent components of a character vector with distinct leading exponents $\epsilon'_0,\dots,\epsilon'_{d'-1}$. A function $g$ is a linear combination of them if and only if $\det(D^mg,D^m\chi_0,\dots,D^m\chi_{d'-1})_{m=0}^{d'}=0$. Expanding the determinant along its first column gives
\begin{equation}
	D^{d'}\chi+\sum_{k=1}^{d'}\phi_{2k}\,D^{d'-k}\chi=0,
\end{equation}
where the $\phi_{2k}$ are meromorphic modular forms of weight $2k$ with poles only at the zeros of the Wronskian $\mathcal W=\det(D^m\chi_i)_{m<d'}$, a form of weight $d'(d'-1)$. The valence formula applied to $\mathcal W$, which behaves as $q^{\sum_j\epsilon'_j}$ at the cusp, gives the Wronskian index~\eqref{eq:wronskian}: $\ell/6$ is the number of zeros of $\mathcal W$ in the fundamental domain, those at $\tau=i$ and $\tau=\e^{2\pi i/3}$ counted with the weights $\frac12$ and $\frac13$, which is why $\ell$ is a non-negative integer other than one.

\paragraph{The holomorphic MLDE} The form $f=\mathcal W/\eta^{24\sum_j\epsilon'_j}$ is holomorphic of weight $2\ell$ with $f(i\infty)\neq0$; we normalize $f(i\infty)=1$. Multiplying the equation by $f$ gives
\begin{equation}
	f\,D^{d'}\chi-(D_{2\ell}f)\,D^{d'-1}\chi+\sum_{k=2}^{d'}g_k\,D^{d'-k}\chi=0,\qquad f\in M_{2\ell},\quad g_k\in M_{2\ell+2k}.
	\label{eq:mlde}
\end{equation}
Expanded in the monomials $E_4^aE_6^b$, all unknown coefficients enter linearly; there are $\dim M_{2\ell}+\sum_{k=2}^{d'}\dim M_{2\ell+2k}$ of them. Writing the operator as $\sum_{s\ge0}q^s\mathcal L_s(\theta)$, the coefficients of a solution $q^{\epsilon}\sum_ma_mq^m$ obey
\begin{equation}
	\mathcal L_0(\epsilon+m)\,a_m=-\sum_{s=1}^m\mathcal L_s(\epsilon+m-s)\,a_{m-s}.
	\label{eq:mlde-rec}
\end{equation}
When two exponents differ by a positive integer $m$, $\mathcal L_0$ vanishes at order $m$ (a resonance), and the coefficient there is not fixed by the equation.

\paragraph{Check on the sampled vectors}\leavevmode
 For a selected vector we compute
$\Xi P$ to level $\max(30,K+10)$ and retain only the coefficients
through $K$, trying $K=1,2,3,5,8,12,18,25$ in turn. Within each
common exponent grid we row reduce the truncated series over
$\Q$ to obtain distinct leading powers. We impose $f(i\infty)=1$
in~\eqref{eq:mlde} and solve the resulting linear equations.
At the first truncation with no vanishing row and a unique MLDE,
we compare the continuation from~\eqref{eq:mlde-rec} with the
withheld coefficients. Coefficients at resonances are supplied
as initial data and do not count as predictions. If no truncation
determines a unique equation the check is inconclusive. The test
concerns only the vectors sampled. For $c<16$ the full matrix
comparison is given in Appendix~\ref{sec:algorithm}, while for
$16\le c<24$ the construction is direct.

\section{Setup for the Riemann--Hilbert construction}
\label{sec:algorithm}
This appendix describes the construction of Section~\ref{sec:review-rh} as we implement it. Exact arithmetic is over $\Q$ or the cyclotomic field $\Q(\zeta_{N})$ with $N$ the order of $T$; numerical steps use ball arithmetic, in which every number carries a rigorous error bound. The semidefinite programs are solved in floating-point arithmetic of high precision.

\paragraph{Input} The Atlas gives $\hat S=S/S_{00}$ exactly in $\Q(\zeta_{N})$, and the twists. With $\mathcal D^2=\sum_a\hat S_{0a}^2$ we set $S=\hat S/\mathcal D$, and form the reduced matrices $S'$ and $S_{\rm red}$ of~\eqref{eq:reduction} and~\eqref{eq:Sred}. For the chosen $c$ the exponents are $\epsilon_j=h_j-c/24$, with the lowest allowed weights $h_j$ of Section~\ref{sec:sdp}.

\paragraph{The exponent matrix}

We write $\Lambda_i=\epsilon_i-s_i$ with $s_i\in\Z_{\ge0}$.
The trace condition~\eqref{eq:trace} fixes $\sum_i s_i$.
We start with the standard exponents and try the required shifts
in module order, smallest shifts first. Below $c=16$ we accept
the first choice for which the solve on
the arc is consistent and the recognized $\mathcal X$ satisfies
the Riemann--Hilbert equations exactly. We then verify the
modular transformation by the comparison below.

For $16\le c<24$ the enumeration uses the exact Eisenstein
construction of Section~\ref{sec:exact}. We retain a choice of
exponents for which the leading matrix has full rank. Together with the trace
condition this implies bijectivity by Lemma~\ref{lem:bijective}.
In either window the same exponents enter the recursion and the
conditions $(\Xi[n]P)_i=0$ for $0\le n<s_i$.

\paragraph{The solve on the arc} On the unit circle $-1/\tau=-\bar\tau$, so for real coefficients $\Xi(-1/\tau)=\overline{\Xi(\tau)}$, and the relation $\Xi(-1/\tau)=S'\Xi(\tau)$ becomes $S'\,\Xi(\tau)=\overline{\Xi(\tau)}$, which is linear in the unknown coefficients $\Xi[n]_{ij}$, $1\le n\le N_{\rm cut}$, with $N_{\rm cut}=24$. We impose it at points $\tau=\e^{i\psi}$ with $\frac\pi3<\psi<\frac\pi2$; the points $\psi$ and $\pi-\psi$ give conjugate, redundant equations. The system matrix is the same for all columns of $\Xi$, and only the right-hand sides, the leading terms $q^{\Lambda_j}e_j$, differ, so one least-squares solve in ball arithmetic gives every column.

\paragraph{Recognition and the Riemann--Hilbert equations} The entries of $\mathcal X$ are rounded to rational numbers of bounded denominator and then checked exactly. With $\mathcal Y=\mathcal X+[\Lambda,\mathcal X]$, \eqref{eq:connection} becomes, in the variable $j$,
\begin{equation}
	\frac{d\Xi}{dj}=\Xi\Big(\frac{B_3}{j}+\frac{B_2}{j-1728}\Big),\qquad
	B_2=-\frac{744\Lambda+\mathcal Y}{1728},\qquad B_3=\frac{\mathcal Y-984\Lambda}{1728},
\end{equation}
where we used $q\,dj/dq=-E_4^2E_6/\Delta$, $E_4^3=j\Delta$ and $E_6^2=(j-1728)\Delta$. A solution is single-valued and holomorphic in $\tau$ at $\tau=i$, where $j-1728\sim(\tau-i)^2$, and at $\tau=\e^{2\pi i/3}$, where $j\sim(\tau-\e^{2\pi i/3})^3$, only if
\begin{equation}
	B_2\big(B_2-\tfrac12\big)=0,\qquad B_3\big(B_3-\tfrac13\big)\big(B_3-\tfrac23\big)=0,\qquad
	\tr B_2=\frac{a_-}2,\qquad \tr B_3^2=\frac{b_1+4b_2}9 .
\end{equation}
These equations are checked exactly over $\Q$, and a recognized $\mathcal X$ that fails them is rejected. This test determines only the local monodromy data. To identify the
representation we must also check the action of $S'$.
\paragraph{The recursion} With $f=(j-984)\Delta/(E_4E_6)$ and $g=\Delta/(E_4E_6)$ as exact $q$-series, \eqref{eq:connection} reads $\theta\Xi=\Xi(f\Lambda+g\mathcal Y)$, and for $n\ge2$
\begin{equation}
	\big(n+\Lambda_i-\Lambda_j\big)\,\Xi[n]_{ij}=\sum_{m<n}\Big[\Xi[m]\big(f_{n-m}\Lambda+g_{n-m}\mathcal Y\big)\Big]_{ij},
	\label{eq:recursion}
\end{equation}
with $\Xi[0]=1$ and $\Xi[1]=\mathcal X$. At a resonance, $n+\Lambda_i-\Lambda_j=0$, the right-hand side must vanish and $\Xi[n]_{ij}$ is not determined by the recursion; its value is recognized from the solve and stored exactly.

\paragraph{Rational columns from Eisenstein products}
To perform the comparison over $\Q$, we take coefficientwise field
traces of the columns in~\eqref{eq:ex-psi}. Here we explain why
these traces transform under the original representation.
Normalize $G_k$ by multiplying it by $N^k(k-1)!/(2\pi i)^k$,
and denote the corresponding product sum by $\Psi^*$.
For $u\in(\Z/N\Z)^\times$, put $D_u=\diag(1,u)$ and
$\sigma_u(\zeta_N)=\zeta_N^u$. In the unweighted reduced basis
of~\eqref{eq:reduction} we checked
\[
 \sigma_u(\rho(g))=\rho(D_u^{-1}gD_u).
\]
For $T$ this is immediate. For $S$ we verified
$\sigma_u(S')=T^u S'T^{u^{-1}}S'T^u$ in the cyclotomic field
for generators of the unit group, which suffices by composition.
Here $u^{-1}$ is taken modulo $N$.

Conjugation of the normalized series sends the index $(a,b)$
to $(a,ub)$, including at the constant term, as explained
in Appendix~\ref{app:integrality}. Reindexing the sum by
$g'=D_u^{-1}gD_u$ therefore replaces its two indices by the
first row of $g'$ and $u$ times the second row of $g'$.
The proof of~\eqref{eq:ex-psi-tr} applies unchanged.
Thus each column of
\[
 \Delta^{-m}\operatorname{Tr}_{\Q(\zeta_N)/\Q}
       \big(\zeta_N^z\Psi^*\big),\qquad z\in\Z,
\]
is modular for $\rho$ and has rational coefficients.

For each row $i$ we retain all allowed powers through
$q^{\Lambda_i}$, starting strictly above $q^{-m}$. We stack
these coefficients into a matrix with one column per trial
function. A nonzero minor of full row rank lets us impose zero
at all lower powers and the identity at the leading powers
in a single rational solve. For the comparison below we retain
one further coefficient in each row and, where needed, the
coefficient at order two. The choice of columns uses no entries
of the reconstructed characteristic matrix.

\paragraph{An exact comparison of the two constructions}
Let $\Xi_{\rm RH}$ denote the reconstructed matrix. We compare it
with the matrix constructed from Eisenstein series in
Section~\ref{sec:exact}, using the same ordered basis of reduced
characters and the same exponent matrix $\Lambda$ satisfying
\eqref{eq:trace}. Before normalization, the $d$ modular columns
of the latter construction form the matrix
\[
 \widetilde\Xi_{\rm E}
 =q^\Lambda\left(M+M' q+\sum_{n\ge2}M_n q^n\right).
\]
We first check that $\det M\ne0$.
By Lemma~\ref{lem:bijective}, $\Xi_{\rm E}=\widetilde\Xi_{\rm E}M^{-1}$
is a fundamental matrix for the prescribed representation.

By~\eqref{eq:ex-normalize}, equality of the characteristic matrices
is equivalent to the exact identity
\[
 M'=\mathcal X_{\rm RH} M .
\]
If it holds, both matrices satisfy the same differential equation~\eqref{eq:connection}. At order $n\ge2$, once all lower
coefficients agree, subtracting the two recursions~\eqref{eq:recursion}
gives
\[
 (n+\Lambda_i-\Lambda_j)
 \big(\Xi_{\rm RH}[n]-\Xi_{\rm E}[n]\big)_{ij}=0 .
\]
Thus the only additional entries to compare are
\[
 \Xi_{\rm RH}[n]_{ij}=(M_n M^{-1})_{ij}
 \qquad\text{for } n=\Lambda_j-\Lambda_i\in\mathbb Z_{\ge2}.
\]
Induction on $n$ now gives $\Xi_{\rm RH}=\Xi_{\rm E}$ to all
orders. For the standard exponents, $-1<\Lambda_i\le0$, there
are no resonances at $n\ge2$, so after normalization it suffices
to compare the characteristic matrices.

We performed this comparison on the matrices used in the
enumeration, including spaces with no admissible vector.
The last column counts individual entries with $n\ge2$.
\begin{center}
\begin{tabular}{@{}lrrr@{}}
\toprule
Range & Matrices compared & Spaces with resonances & Entries checked\\
\midrule
$1<c\le8$ & 542 & 32 & 36\\
$8<c<16$ & 578 & 49 & 54\\
\midrule
Total & 1,120 & 81 & 90\\
\bottomrule
\end{tabular}
\end{center}
All characteristic matrices agreed exactly, as did all $90$
additional entries. Every additional entry occurred at $n=2$.

\paragraph{Completeness of the parametrization}
For any character vector $\chi$ with the prescribed modular data,
write $\chi=\Xi_{\rm E}P(J)$. The shifts
$s_i=\epsilon_i-\Lambda_i\ge0$ imply that $q^{-\Lambda}\chi$
is bounded at the cusp. Since $q^{-\Lambda}\Xi_{\rm E}=1+O(q)$,
the polynomial vector $P(J)$ is also bounded there and hence
constant. The conditions
\[
  (\Xi_{\rm E}[n]P)_i=0 \qquad (0\le n<s_i)
\]
remove precisely the powers below the lowest allowed weight in
each row. Thus every character vector occurs in $\chi=\Xi_{\rm E}P$.
For $c<16$ the exact comparison also gives $\chi=\Xi_{\rm RH}P$.
The certified bounds and exhaustive enumeration
described below then ensure that the search finds every admissible
character vector.

For example, consider \atlasid{B03-00007} at $c=8/7$ in the order
$h=(0,6/7,2/7)$. For $\Lambda=\diag(-1,-4,-37)/21$ the products
of weights $(4,20)$ and $(3,21)$ at level $21$ give a normalized
matrix with the same characteristic matrix as a separate
Riemann--Hilbert reconstruction. There are no resonances.
Since $s=(0,1,2)$, the vacuum normalization forces $P=e_0$.
The last row of $\Xi_{\rm E}e_0$ contains $q^{-16/21}/11$,
whereas its first allowed power is $q^{5/21}$. This rules out
every character vector in this space, even before imposing positivity.

\paragraph{Numerical consistency check}
At eight points on the unit arc we also tested
$S'\Xi(\tau)=\overline{\Xi(\tau)}$ using a truncation at order
$60$. The partial sums were evaluated in ball arithmetic, with
an estimate for the tail. The largest recorded residual was
$1.794\times10^{-76}$. The proof uses the exact comparison above.

\paragraph{Principal coordinates and constraints}
For $1<c<16$ the principal coordinates are $x_i=a_{i,0}$ on
nonvacuum rows with $\epsilon_i\le0$. We determine the constant
vector $P$ and the constraints on $x$ by imposing
\[
 P_0=1,\qquad (\Xi[n]P)_i=0\quad(0\le n<s_i),\qquad
 x_i=(\Xi[s_i]P)_i\quad(i\ne0,\ \epsilon_i\le0).
\]
For $s_i=0$ the last equality gives $x_i=P_i$ on a principal
row. For $s_i=1$ it gives $x_i=(\mathcal X P)_i$ while $P_i=0$.
The latter case occurs on $32$ principal rows in $29$ spaces.
We checked that these equations give exactly the affine map
and constraints used in each of the $1{,}120$ searches.
The linear constraints on $x$ are kept in Hermite normal form. Before any semidefinite program is solved, a coordinate that they fix is set, and inconsistent constraints, or a fixed value that is not a non-negative integer, show that the space has no character vector.

\paragraph{Bound computations} Each bound on one principal coordinate $x_t$, from above or from below, is computed by the programs of Appendix~\ref{appendix:2}, written in a different basis. On row $i$ the functional is
\begin{equation}
	\begin{gathered}
	\alpha(\tilde F_{i,n})=\mu_i\,\e^{-y}\,p_i(y),\qquad y=2\pi\Big(h_i+n-\frac{c-1}{24}\Big),\\
	p_i(y)=\sum_{m\le M_{\max}}\ \sum_{k\in{\rm piv}(m)}v_{m,k}\Big[\big(1-(-1)^mS_{\rm red}\big)e_k\Big]_i\,\mathcal P_m\big(y,\tfrac14\big),
	\end{gathered}
\end{equation}
where ${\rm piv}(m)$ is a set of linearly independent columns of $1-(-1)^mS_{\rm red}$. These columns span the same space as the orthonormal eigenvectors of Appendix~\ref{appendix:2}, but their entries can be evaluated in exact arithmetic, which the certification below needs. The vacuum block is $\alpha(\tilde F_{0,0})=\e^{-y_0}\big[p_0(y_0)-\e^{-2\pi}p_0(y_0+2\pi)\big]$. The coordinates already fixed, and the lower ends of the intervals of the others, enter $\Phi$. Positivity of every other block is imposed exactly at the levels $n<n_{\rm ex}$, and on the half-line $y\ge y_i(n_{\rm ex})$ above them, where $y_i(n)$ is the value of $y$ at level $n$ of row $i$. Each bound has two passes. The first finds the optimal bound, $b_{\max}$ or $b_{\min}$, and the claim $\lfloor b_{\max}\rfloor$ or $\lceil b_{\min}\rceil$. The second holds the bound within half of its distance to the next integer and maximizes a margin $\kappa$, requiring $p_i(y)\ge\kappa(1+|y|)^{M_{\max}}$ at the exact levels and $p_i(y)\ge\kappa(1+y)^{M_{\max}}$ on the half-line, so that the functional is strictly positive. The pair $(M_{\max},n_{\rm ex})$ climbs the ladder $(15,16)$, $(15,32)$, $(23,32)$, $(31,64)$: a bound that improves moves to the next rung, and one that does not stops. The semidefinite programs are solved with $768$ bits of precision.

\paragraph{Certification} The certificate of a bound does not rely on the accuracy of the numerical solution. The coefficients of the functional of the second pass are read as exact rational numbers, and $S_{\rm red}$ is evaluated in ball arithmetic from the exact $\hat S$.

At the discrete levels we require a strictly positive lower endpoint
for $p_i(y)$ on every block in $\mathcal U$ of~\eqref{eq:bounds}.
For each tail write $t=(y-y_i(n_{\rm ex}))/2\pi\ge0$. Replacing
each coefficient of $p_i$ in this variable by its lower endpoint
gives a rational lower bound on the half-line. We check that its
constant and leading coefficients are positive and use a Sturm
count to rule out positive roots.

For the target we check that the interval enclosing
$\bm\nu\cdot\bm w$ is strictly positive for an upper bound and
strictly negative for a lower bound. Without assuming an exact
unit normalization we enclose
\begin{equation*}
 -\frac{\bm\Phi\cdot\bm w}{\bm\nu\cdot\bm w}.
\end{equation*}
We use the floor of the upper endpoint for an upper bound and
the ceiling of the lower endpoint for a lower bound. A certificate
that fails these checks gives no improvement.

\paragraph{Fallback} When the constraints relate several coordinates, for instance $3x_1+x_2=2$, a single bound program does not see the relation and may leave a coordinate unbounded. A coordinate that the ladder leaves unbounded is therefore bounded by exact linear programs over the constraints, the box, and the non-negativity of every state count and Virasoro multiplicity through the selection depth, accepted only with an exactly verified dual certificate.

\paragraph{The selection} The box is the product of the certified intervals. Its integer points are enumerated lexicographically, the range of each coordinate being cut by linear-programming relaxations over the remaining ones, with every verdict verified exactly. A point $x$ is kept when $\Xi P(x)$ has non-negative integer coefficients and non-negative Virasoro multiplicities at every order for $c<24$.

\paragraph{Automorphisms} An automorphism of the datum permutes the reduced rows and hence the coordinates. Only the lexicographically smallest point of each orbit is kept, and the enumeration skips every prefix that cannot start such a representative: if some automorphism maps a prefix to a lexicographically smaller one, no completion of the prefix is the smallest of its orbit.

For the admissible count in Section~\ref{sec:survey}, a representative $x$ contributes the full orbit size $|{\rm Aut}(S,\Theta)|/|{\rm Stab}(x)|$.
For the candidate and viable counts, each surviving orbit contributes one.

\paragraph{A basis for the weight-two test}
Fix a bijective $\Lambda$ with shifts $s_i\ge0$.
On the reduced rows let $H$ be any weight-two form for $\rho$
holomorphic on $\mathbb H$ with $q^{-\Lambda}H$ bounded at the cusp.
Then, uniquely,
\begin{equation}
 H=\Xi\left(\frac{E_6}{E_4}u+\frac{E_4^2}{E_6}v\right),
 \qquad u\in\operatorname{im}B_3,\quad v\in\operatorname{im}B_2.
 \label{eq:w2-basis}
\end{equation}

Indeed, $-2\pi i\,\Xi^{-1}H\,d\tau$ is an invariant differential
on the $j$-sphere. It has at most a simple pole at the cusp.
By the proof of Lemma~\ref{lem:bijective}, its only other possible
poles are at $j_3=0$ and $j_2=1728$. At the elliptic point of
order $e$, choose $z$ with $z^e=j-j_e$. In a basis diagonalizing
the stabilizer, $\Xi=\diag(z^{r_\ell})A(z^e)$, with
$0\le r_\ell<e$ and $A(0)$ invertible by the exact vanishing order
of $\det\Xi$. In row $\ell$, equivariance of $H\,d\tau$ allows
only powers $z^m\,dz$ with $m\ge0$ and $m+1\equiv r_\ell\bmod e$.
Thus the differential has at most a simple pole, with residue in
\begin{equation*}
 A(0)^{-1}\operatorname{span}\{e_\ell:r_\ell>0\}
 =\operatorname{im} B_e,\qquad
 B_e=\underset{j=j_e}{\operatorname{Res}}\,\Xi^{-1}d\Xi
 =A(0)^{-1}\diag(r_\ell/e)A(0).
\end{equation*}
Conversely these residue spaces cancel the simple poles in $\tau$
upon multiplication by $\Xi$. The two finite residues determine
the residue at infinity by the residue theorem. Since the sphere has
no holomorphic differentials, the differential is uniquely
$u\,dj/j+v\,dj/(j-1728)$. Using $\theta j=-E_4^2E_6/\Delta$ gives~\eqref{eq:w2-basis}.

Choosing bases of the two images gives a basis before imposing
the physical cusp conditions. In fact, the first two coefficients of
$q^{-\Lambda}H$ are $u+v$ and $\mathcal X(u+v)-744u+984v$, which
determine $u$ and $v$. To obtain $M_2(\rho)$ one takes the kernel
of the linear conditions
$[q^{\Lambda_i+m}]H_i=0$ for $0\le m<s_i$.
The remaining order $m$ corresponds to level $n=m-s_i$.

\section{The positivity bound at high levels}
\label{app:highlevels}
We derive the uniform bound~\eqref{eq:ex-bound} of
Section~\ref{sec:exclusion}. Fourier inversion gives
\begin{align}
b_{i,n}&=\int_{-1/2}^{1/2}du\;\eta\chi_i(u+iy)\,\e^{-2\pi it_{i,n}(u+iy)}
\label{eq:ex-coef}
\end{align}
for every $y>0$ and $t_{i,n}\geq 1$. We use $t_{i,n}$ as defined in~\eqref{eq:ex-t}.
Since the integral does not depend on $y$, for later convenience we set $y=y_*$ with
\begin{align}
y_*&=\sqrt{\frac{c-1}{24\,t_{i,n}}}\,.
\label{eq:ex-y}
\end{align}

We now write~\eqref{eq:ex-coef} at $y=y_*$ as a sum of four terms.
For $t_{i,n}\ge4$, one has $y_*<\frac12$ because $c<25$.
We split the interval $|u|\le\frac12$ into the central line $|u|\le y_*$ and the outer lines $y_*\le|u|\le\frac12$.
We add and subtract a function $V_i(\tau)$ on the central line and extend its integral to the whole line.
One finds
\begin{align}
\begin{split}
b_{i,n}&=\int_{-\infty}^{\infty}du\;V_i(u+iy_*)\,\e^{-2\pi it_{i,n}(u+iy_*)}\\
&\quad-\int_{|u|>y_*}du\;V_i(u+iy_*)\,\e^{-2\pi it_{i,n}(u+iy_*)}\\
&\quad+\int_{|u|\le y_*}du\;\big(\eta\chi_i(u+iy_*)-V_i(u+iy_*)\big)\,\e^{-2\pi it_{i,n}(u+iy_*)}\\
&\quad+\int_{y_*\le|u|\le\frac12}du\;\eta\chi_i(u+iy_*)\,\e^{-2\pi it_{i,n}(u+iy_*)}\,,
\end{split}
\label{eq:ex-four}
\end{align}
where
\begin{align}
V_i(\tau)&=S_{i0}\,(-i\tau)^{-1/2}\,\exp\Big(\frac{2\pi i\,(c-1)}{24\,\tau}\Big)\,.
\label{eq:ex-Sterm}
\end{align}
The first term of~\eqref{eq:ex-four} dominates at large $t_{i,n}$.
It is an inverse Laplace transform, and gives rise to the leading term of the Cardy formula~\cite{Cardy:1986},
\begin{align}
\int_{-\infty}^{\infty}du\;V_i(u+iy_*)\,\e^{-2\pi it_{i,n}(u+iy_*)}&=\sqrt{\frac{2}{t_{i,n}}}\,S_{i0}\cosh\Big(4\pi\sqrt{\frac{(c-1)\,t_{i,n}}{24}}\Big)\,.
\label{eq:ex-cardy}
\end{align}
It remains to control the three error terms in~\eqref{eq:ex-four}.
Dividing the sum of their absolute bounds by the positive exponential
prefactor in~\eqref{eq:ex-bound} defines $Q_i(t)$.
To see where $V_i(\tau)$ comes from, note that $y_*$ is small at large $t_{i,n}$.
Hence the central line $|u|\le y_*$ lies close to $\tau=0$.
Near $\tau=0$, the $q$-expansion of $\eta\chi$ converges slowly.
Thus, it is useful to consider the $S$ transformation,
\begin{align}
\eta\chi(\tau)&=(-i\tau)^{-1/2}\,S\,\eta\chi(-1/\tau)\,.
\label{eq:ex-S}
\end{align}
Near $\tau=0$, $S\,\eta\chi(-1/\tau)$ is dominated by the vacuum term, which leads to~\eqref{eq:ex-Sterm}.

The second term of~\eqref{eq:ex-four} is bounded as
\begin{align}
\begin{split}
&\bigg|\int_{|u|>y_*}du\;V_i(u+iy_*)\,\e^{-2\pi it_{i,n}(u+iy_*)}\bigg|\\
&\qquad\le\frac{S_{i0}}{t_{i,n}}\Big(\frac{2}{\pi\,y_*^{1/2}}+\frac{c-1}{18\,y_*^{3/2}}\Big)\exp\Big(2\pi t_{i,n}y_*+\frac{\pi(c-1)}{24\,y_*}\Big)\\
&\qquad=\frac{S_{i0}}{t_{i,n}}\Big(\frac{2}{\pi\,y_*^{1/2}}+\frac{c-1}{18\,y_*^{3/2}}\Big)\exp\Big(3\pi\sqrt{\frac{(c-1)\,t_{i,n}}{24}}\Big)\,.
\end{split}
\label{eq:ex-tailbound}
\end{align}
Indeed, the second term can be written as
\begin{align}
\begin{split}
\int_{|u|>y_*}du\;V_i(u+iy_*)\,\e^{-2\pi it_{i,n}(u+iy_*)}&=\frac{1}{2\pi it_{i,n}}\Big[V_i(\tau)\,\e^{-2\pi it_{i,n}\tau}\Big]_{\tau=-y_*+iy_*}^{\tau=y_*+iy_*}\\
&\quad+\frac{1}{2\pi it_{i,n}}\int_{|u|>y_*}du\;V_i'(u+iy_*)\,\e^{-2\pi it_{i,n}(u+iy_*)}\,,
\end{split}
\label{eq:ex-ibp}
\end{align}
where the prime denotes the derivative with respect to $\tau$,
\begin{align}
V_i'(\tau)&=-\Big(\frac{1}{2\tau}+\frac{2\pi i\,(c-1)}{24\,\tau^2}\Big)\,V_i(\tau)\,.
\label{eq:ex-Vprime}
\end{align}
On the tails $|u|\ge y_*$, one can argue that
\begin{align}
\begin{split}
\big|V_i(u+iy_*)\,\e^{-2\pi it_{i,n}(u+iy_*)}\big|&\le (u^2+y_*^2)^{-1/4}\,S_{i0}\,\exp\Big(2\pi t_{i,n}y_*+\frac{\pi(c-1)}{24\,y_*}\Big)\\
&=(u^2+y_*^2)^{-1/4}\,S_{i0}\,\exp\Big(3\pi\sqrt{\frac{(c-1)\,t_{i,n}}{24}}\Big)\,.
\end{split}
\label{eq:ex-outer}
\end{align}
Applying \eqref{eq:ex-outer} to both terms on the right-hand side of~\eqref{eq:ex-ibp}, one obtains~\eqref{eq:ex-tailbound}.

We next move on to the third term of~\eqref{eq:ex-four}.
On the central line, \eqref{eq:ex-S} gives
\begin{align}
\begin{split}
\eta\chi_i(\tau)-V_i(\tau)&=(-i\tau)^{-1/2}\sum_{\rm light}S_{ij}\,b_{j,m}\,\e^{-2\pi it_{j,m}/\tau}\\
&\quad+(-i\tau)^{-1/2}\big(S\,(\eta\chi)_+(-1/\tau)\big)_i\,,
\end{split}
\label{eq:ex-central}
\end{align}
where the sum runs over the Virasoro primaries with $t_{j,m}\le0$ other than the vacuum and $(\eta\chi)_+$ collects the terms of $\eta\chi$ with positive exponents.
The third term is then bounded as
\begin{align}
\begin{split}
&\bigg|\int_{|u|\le y_*}du\;\big(\eta\chi_i-V_i\big)(u+iy_*)\,\e^{-2\pi it_{i,n}(u+iy_*)}\bigg|\\
&\qquad\le\sum_{\rm light}|S_{ij}|\,|b_{j,m}|\sqrt{\frac{2}{t_{i,n}}}\,\exp\Big(4\pi\sqrt{-t_{j,m}\,t_{i,n}}\Big)\\
&\qquad\quad+\sum_{\rm light}\frac{|S_{ij}|\,|b_{j,m}|}{t_{i,n}}\Big(\frac{2}{\pi\,y_*^{1/2}}-\frac{4\,t_{j,m}}{3\,y_*^{3/2}}\Big)\exp\Big(2\pi t_{i,n}y_*-\frac{\pi\,t_{j,m}}{y_*}\Big)\\
&\qquad\quad+2K_+\,y_*^{1/2}\exp\Big(2\pi t_{i,n}y_*-\frac{\pi\,t_+}{y_*}\Big)\,,
\end{split}
\label{eq:ex-centralbound}
\end{align}
where $t_+$ denotes the smallest positive $t_{j,m}$. 
The constant $K_+$ is
\begin{align}
K_+&=\sup_{\operatorname{Im}\tau\ge\sqrt3/2}\e^{2\pi t_+\operatorname{Im}\tau}\,\big\|(\eta\chi)_+(\tau)\big\|\,,
\label{eq:ex-Kplus}
\end{align}
where the Euclidean norm is taken on the full vector of characters.
Equivalently, on the reduced rows it is the norm of the weighted vector
of Appendix~\ref{app:complex}. We give a finite bound for $K_+$ below.
For the light states, we extend the integrals to the whole line and subtract the tails, as for $V_i(\tau)$. It leads to the first two lines of~\eqref{eq:ex-centralbound} by~\eqref{eq:ex-cardy} and the inequality in~\eqref{eq:ex-tailbound}, with $S_{i0}$ replaced by $S_{ij}b_{j,m}$ and $(c-1)/24$ by $(-t_{j,m})$. 
The last line follows from the unitarity of $S$, from $|\tau|\ge y_*$ and from $\operatorname{Im}(-1/\tau)\ge1/(2y_*)>1$ on the central line.

We finally consider the fourth term of~\eqref{eq:ex-four}.
It is bounded as follows
\begin{align}
\begin{split}
\bigg|\int_{y_*\le|u|\le\frac12}du\;\eta\chi_i(u+iy_*)\,\e^{-2\pi it_{i,n}(u+iy_*)}\bigg|&\le2^{-1/4}K_0\,y_*^{-1/2}\exp\Big(2\pi t_{i,n}y_*+\frac{\pi(c-1)}{24\,y_*}\Big)\\
&=2^{-1/4}K_0\,y_*^{-1/2}\exp\Big(3\pi\sqrt{\frac{(c-1)\,t_{i,n}}{24}}\Big)\,.
\end{split}
\label{eq:ex-outerbound}
\end{align}
Here $K_0$ bounds $\eta\chi$ in the fundamental domain as
\begin{align}
\big\|\eta\chi(z)\big\|&\le K_0\,\exp\Big(\frac{2\pi(c-1)}{24}\operatorname{Im}z\Big)\,,
\label{eq:ex-fund}
\end{align}
with
\begin{align}
K_0&=1+\sum_{\rm light}|b_{j,m}|+K_+\exp\Big(-\sqrt3\,\pi\Big(\frac{c-1}{24}+t_+\Big)\Big)\,.
\label{eq:ex-Kzero}
\end{align}
The constant~\eqref{eq:ex-Kzero} follows from $\operatorname{Im}z\ge\sqrt3/2$ and~\eqref{eq:ex-Kplus}.
On the outer lines, $\operatorname{Im}(-1/\tau)$ can be small, for instance near $\tau=\frac12$.
We therefore map each point $\tau$ to the fundamental domain by a certain modular transformation $\gamma$. Then, one finds 
\begin{align}
\big\|\eta\chi(\tau)\big\|&=\Big(\frac{\operatorname{Im}\gamma\tau}{y_*}\Big)^{1/4}\,\big\|\eta\chi(\gamma\tau)\big\|\,.
\label{eq:ex-gamma}
\end{align}
Since $\operatorname{Im}\gamma\tau\le1/(2y_*)$ and the outer lines have total length less than one, one can obtain the bound~\eqref{eq:ex-outerbound} from~\eqref{eq:ex-gamma} and~\eqref{eq:ex-fund}. Note that the bound uses only the size of $\eta\chi$ and not its phase.

\paragraph{A finite bound on $K_+$}
We bound $K_+$ in~\eqref{eq:ex-Kplus} without assuming
positivity at higher levels. Put $\alpha=(c-1)/24$ and write
$d_{j,m}$ for the coefficient of $q^{t_{j,m}}$ in $\eta\chi_j$.
In particular $d_{0,1}=b_{0,1}-1$.
On the line $\operatorname{Im}\tau=1/2$, a modular image in the
fundamental domain has height at most $2$.
Thus~\eqref{eq:ex-gamma} and~\eqref{eq:ex-fund} give
$\|\eta\chi(\tau)\|\le\sqrt{2}\,\e^{4\pi\alpha}K_0$ there.
Fourier inversion then gives
$|d_{j,m}|\le\sqrt{2}\,\e^{4\pi\alpha+\pi t_{j,m}}K_0$.
For $M\ge2$, summing the absolute values in~\eqref{eq:ex-Kplus}
through level $M-1$ and bounding the tail by a geometric series gives
\begin{equation}
\begin{split}
 K_+&\le A_M+D_M K_0,\\
 A_M&=\sum_{\substack{m<M,\,j\\ t_{j,m}>0}}
       \max_x |d_{j,m}(x)|\,\e^{-\sqrt3\,\pi(t_{j,m}-t_+)},\\
 D_M&=\frac{\sqrt2\,\e^{4\pi\alpha+\sqrt3\,\pi t_+}}
 {1-\e^{-\pi(\sqrt3-1)}}\sum_j\e^{-\pi(\sqrt3-1)t_{j,M}} .
\end{split}
\label{eq:ex-Kfinite}
\end{equation}
We take the maxima over the box and use the same convention for
the light coefficients in~\eqref{eq:ex-Kzero}. Since $D_M\to0$, substituting
\eqref{eq:ex-Kzero} into~\eqref{eq:ex-Kfinite} gives an upper
bound on $K_+$ once $D_M\e^{-\sqrt3\,\pi(\alpha+t_+)}<1$.

For the $c=16$ example, $\alpha=5/8$, $t_+=3/8$ and
$K_0=62+K_+\e^{-\sqrt3\,\pi}$ with the light multiplicities
bounded by $14$ and $47$. The coefficients are affine in $x_1$,
so the two endpoints $0$ and $14$ suffice. Using
\eqref{eq:recursion} gives $A_8<1908.10$ and $D_8<0.0024$.
Solving the resulting inequality gives $K_+<1908.3$.
Using $1908.3$ as the uniform bound in~\eqref{eq:ex-Q} below
reproduces Table~\ref{tab:ex-positivity}(b).

\paragraph{The relative error}
For $1<c<24$ and $t\ge4$, write
$w=\sqrt{\alpha t}$, so that $y_*=\alpha/w$.
For each nonvacuum light term put $r_{j,m}=-t_{j,m}/\alpha$.
Then $0\le r_{j,m}<1$, since $h_j+m>0$.
In particular a term with $t_{j,m}=0$ is included with $r_{j,m}=0$.
Let $B_{j,m}$ bound $|b_{j,m}|$ uniformly over the box, and use
$K_+$ for a uniform upper bound in~\eqref{eq:ex-Kplus}.
In~\eqref{eq:ex-Kzero} we use these same bounds to obtain $K_0$.

For $0\le r\le1$ write the normalized tail bound as
\begin{equation*}
 R(w,r)=\sqrt{2}\left(\frac{2}{\pi\sqrt w}
            +\frac{4r}{3}\sqrt w\right)\e^{-\pi(2-r)w}.
\end{equation*}
Dividing the sum of~\eqref{eq:ex-tailbound},
\eqref{eq:ex-centralbound} and~\eqref{eq:ex-outerbound}
by $S_{i0}\e^{4\pi w}/\sqrt{2t}$ gives
\begin{equation}
\begin{split}
 Q_i(t)={}&R(w,1)\\
 &+\sum_{\rm light}\frac{|S_{ij}|B_{j,m}}{S_{i0}}
 \left[2\e^{-4\pi(1-\sqrt{r_{j,m}})w}+R(w,r_{j,m})\right]\\
 &+\frac{2\sqrt{2w}\,K_+}{S_{i0}}\,\e^{-\pi(2+t_+/\alpha)w}
 +\frac{2^{1/4}K_0\,w^{3/2}}{\alpha S_{i0}}\,\e^{-\pi w}.
\end{split}
\label{eq:ex-Q}
\end{equation}
The denominator is the growing term of the hyperbolic cosine
in~\eqref{eq:ex-cardy}. Discarding the second, positive term
gives the lower bound~\eqref{eq:ex-bound}.

Each term in~\eqref{eq:ex-Q} is a non-negative multiple of
$w^p\e^{-\lambda w}$ with $\lambda>0$. For $p>0$ we have
$p\le3/2$ and $\lambda\ge\pi$. The logarithmic derivative
$p/w-\lambda$ is therefore nonpositive for $w\ge3/(2\pi)$,
and for $p\le0$ it is negative for every $w>0$.
Thus $Q_i(t)$ is nonincreasing for
\begin{equation}
 t\ge\max\left\{4,\frac{54}{\pi^2(c-1)}\right\}.
 \label{eq:ex-range}
\end{equation}
Since $Q_i(t)\to0$ as $t\to\infty$, an integer $t_0$ with
$Q_i(t_0)<1$ exists in this range for every row, as required
in Proposition~\ref{prop:finite-positivity}.

\paragraph{A uniform check for $16\le c<24$}
We checked the overlap of the finite and asymptotic tests independently
for all $613$ spaces. For the exponents from the independent rank
calculation in Section~\ref{sec:exact}, we imposed the vacuum normalization,
the vanishing of all forbidden powers and non-negative state counts
through matrix order ten. On this restricted set, exact rational
dual certificates bound the $4{,}107$ unshifted entries of $P$
and $262$ shifted light coefficients across the survey. We evaluated
the remaining affine coefficients in~\eqref{eq:ex-Kfinite} by interval
arithmetic with $M=10$, counting both members of each conjugate pair.
More explicitly, an upper bound $B$ on a linear functional $\ell(P)$
is certified by expressing $B a_{0,0}-\ell(P)$ as a non-negative
rational combination of the state counts, modulo the vanishing
conditions. For each unshifted coordinate we round its bound up
to an integer and use zero as the lower endpoint.

In~\eqref{eq:ex-Q} we used $1/S_{i0}\le\mathcal D$ and
$|S_{ij}|/S_{i0}\le d_j$. The latter follows because $S_{ij}/S_{i0}$
is an eigenvalue of the fusion matrix of $j$, with spectral radius $d_j$.
Ball arithmetic then gives $Q_i(1993)<0.572$ for every row.
By~\eqref{eq:trace}, $\sum_i s_i$ is independent of the choice of
bijective exponents and is at most seven in this window. Hence
for any such choice with $s_i\ge0$ and any $r>2000$,
\begin{equation*}
 t_{i,r-s_i}\ge 2001-7-\frac{c-1}{24}>1993.
\end{equation*}
Thus for every vector satisfying the initial inequalities the analytic
bound covers all levels beyond the finite check. This argument
uses only necessary inequalities on the character vector, so the
exponents in this check can differ from those in the enumeration.

\section{Proof of the finite integrality test}
\label{app:integrality}

We prove Proposition~\ref{prop:finite-integrality}. We use the
index $I_N$ of~\eqref{eq:ex-IN}, where $N\ge2$ is the order of $T$.
Indeed, $0<c<24$ gives $T_{00}=\e^{-2\pi i c/24}\ne1$.
The argument is based on the Sturm bound~\cite{Sturm:1987}.
We first recall it for $SL(2,\Z)$.
The modular forms of weight $12m$ are the combinations of the products $E_4^{3(m-r)}\Delta^r$ with $0\le r\le m$.
These products have integer coefficients and start with $q^r$.
The first $m+1$ coefficients of a modular form therefore determine all of its coefficients.
For instance, the modular form of weight $12$ that starts with $1+0\cdot q$ is the theta series of the Leech lattice,
\begin{align}
E_4^3-720\,\Delta&=1+196560\,q^2+O(q^3)\,.
\label{eq:ex-leech}
\end{align}
Equivalently, a nonzero form of weight $12m$ vanishes at the cusp to order at most $m$.
The same counting applies to divisibility by a prime $p$.
A form of weight $12m$ with integer coefficients is a combination of the above products with integer coefficients.
If its first $m+1$ coefficients are divisible by $p$, so are the coefficients of the combination, and hence all of its coefficients.

The components of $\chi$ are not modular forms for $SL(2,\Z)$.
However, we can construct such a modular form from $\chi$.
First, $\Delta\chi_i$ has weight $12$ and only positive powers of $q$ since $c<24$.
Second, for $\gamma\in SL(2,\Z)$, the transform $(c_\gamma\tau+d_\gamma)^{-12}\,(\Delta\chi_i)(\gamma\tau)$ is the linear combination $(\rho(\gamma)\,\Delta\chi)_i$ of the components of $\Delta\chi$.
We call it an image of $\Delta\chi_i$.
Since $\rho(\gamma)$ depends on $\gamma$ only modulo $N$, the image is $(\rho(g)\,\Delta\chi)_i$ with $g\in SL(2,\Z_N)$.
Since $-I$ leaves $\tau$ unchanged, the elements $g$ and $-g$ give the same image.
We take one factor for each of the $I_N$ cosets modulo
$\{\pm I\}$, counting coincident images with multiplicity.
A modular transformation permutes these factors. Their product
\begin{align}
\prod_{g}\big(\rho(g)\,\Delta\chi\big)_i
\label{eq:ex-prod}
\end{align}
is therefore a modular form of weight $12I_N$ for $SL(2,\Z)$.
For $N=2$ each coset is a singleton. For every $N\ge2$
the $N$ translations $T^a$, $0\le a<N$, represent distinct cosets.

\paragraph{Rationality from finitely many coefficients}
Write $F=\Delta\chi_i$, $K=\Q(\zeta_N)$ and $B=I_N/N$.
Assume the coefficients of $\chi_i$ through the cutoff~\eqref{eq:ex-cutoff} are integers, so $F$ is integral through $q^B$. The $N$ translates $F(\tau+a)$, $0\le a<N$, are scalar multiples
of $F$ by roots of unity. More generally, if a weight-twelve form
for $\Gamma(N)$ vanishes through $q^B$, all $N$ translates do too.
Its product over the $I_N$ cosets, as in~\eqref{eq:ex-prod},
then vanishes to order greater than $NB=I_N$ at infinity.
The level-one bound forces the product, and hence the form, to vanish.
Here and below the cutoff includes the term at the endpoint.

We first explain why integrality through $q^B$ implies rationality
at every order. After dividing each $G_k^{[v]}$ by $(2\pi i)^k$,
the Eisenstein products have coefficients in $K$ with bounded
denominators at every cusp by~\eqref{eq:ex-eis-tr} and~\eqref{eq:ex-eis-q}.
The projection to the prescribed representation and the conditions
on the leading coefficients are linear over $K$. Thus the system
for each normalized column of $\Xi$ can be solved over $K$, and
bijectivity fixes that column uniquely. Furthermore, $P_i=0$ if
$s_i>0$, and $P_i=a_{i,0}$ if $s_i=0$. Since
$\epsilon_i<1\le I_N/N-1$, the cutoff includes every $a_{i,0}$.
It follows that $\Delta\chi$ has expansions over $K$ with bounded
denominators, since $q/\Delta$ has integral coefficients.
For $\sigma_a(\zeta_N)=\zeta_N^a$, coefficientwise
conjugation of the normalized series replaces $(v_1,v_2)$ by
$(v_1,av_2)$. For the nonconstant terms this is immediate from
\eqref{eq:ex-eis-q}. The constant term is zero unless $v_1=0$. In that case
the partial fraction expansion of $\pi\cot(\pi x)$ gives the
normalized constant term
\[
 \frac{(-1)^k}{N^k(k-1)!}
 \left.\left(z\frac{d}{dz}\right)^{k-1}
 \frac{z}{1-z}\right|_{z=\zeta_N^{v_2}},
\]
which transforms in the same way. The pairs in~\eqref{eq:ex-psi}
are primitive, so $v_2\ne0$ modulo $N$ when $v_1=0$.

Consequently $\sigma_a F$ is again modular of weight twelve for
$\Gamma(N)$. Indeed, in the expansion of $F|_{12}\gamma$ at any
cusp, conjugation replaces the row indices $v\gamma$ by
$v\gamma D_a$, where $D_a=\diag(1,a)$ modulo $N$.
Since $D_a^{-1}\gamma D_a$ lifts to $SL(2,\Z)$, this gives the
expansion of $\sigma_a F$ at the corresponding cusp. In particular
holomorphy at every cusp is preserved. If the coefficients of $F$
through $q^B$ are integers, $F-\sigma_a F$ vanishes through $q^B$
for every $a$ coprime to $N$. The preceding bound gives
$F=\sigma_a F$, so all coefficients of $F$ are rational.

\paragraph{Divisibility at every prime}
Let $M$ be the least positive integer for which $f=MF$ has integral
coefficients. Such a denominator exists by the preceding argument.
If $M>1$, choose a prime $p\mid M$, a prime ideal $\mathfrak p$ of $K$
above $p$, and a uniformizer $\pi$ at $\mathfrak p$. The reduction
of $f$ is nonzero by minimality of $M$, but its coefficients through
$q^B$ vanish modulo $\mathfrak p$.

The other images need not be integral at $\mathfrak p$. For each
factor $f_g=f|_{12}g$ in the product construction, write
\[
 f_g=\sum_{n\ge0}a_g(n)q^{n/N},\qquad
 r_g=\min_n v_{\mathfrak p}(a_g(n)),\qquad
 \widehat f_g=\pi^{-r_g}f_g,
\]
with $v_{\mathfrak p}(\pi)=1$. Bounded denominators and $f_g\ne0$
ensure that the minimum exists. Every $\widehat f_g$ is integral
at $\mathfrak p$ and has nonzero reduction. Thus
\[
 \widehat F=\prod_g\widehat f_g
           =\pi^{-\sum_g r_g}\prod_g f_g
\]
is a level-one form of weight $12I_N$ with nonzero reduction, since
the power series ring over the residue field is an integral domain.
For $g=T^a$ we have $r_g=0$, since roots of unity remain units even
when $p\mid N$. Each of these $N$ factors therefore has order
greater than $B$ after reduction, measured in powers of $q$.
The remaining factors have non-negative order. It follows that
$\widehat F$ has order greater than $NB=I_N$ after reduction.
This contradicts the level-one bound, whose triangular basis argument
applies over the local ring at $\mathfrak p$.

Thus $F$ is integral at every order. Since $\Delta=q+O(q^2)$ and
$q/\Delta$ has integral coefficients, the hypothesis on $F$ is
equivalent to~\eqref{eq:ex-cutoff} for $\chi_i$, and integrality
of $F$ implies integrality of $\chi_i$ at every order.

\section*{Acknowledgements}
YPW would like to thank Jin-Cheng Guu for discussions. YTH and YPW are supported by the National Science and Technology Council (NSTC) of Taiwan, Grant Nos. 112-2628-M-002-003-MY3 and 114-2923-M-002-011-MY5.
SL is grateful to the Center for Advanced Computation at Korea Institute for Advanced Study for help with computing resources. SL is supported by KIAS Individual Grants PG056502.

\section*{Disclosure of AI use}
In preparing this work we used the large language models of the Claude 5 family (Anthropic) through the tool Claude Code. We used them to write and test the code of the survey, to run the computations and maintain the databases of results, to compare the numbers in this paper with those databases, and to draft and edit the text. We used ChatGPT (OpenAI) to develop the finite comparison of the
two fundamental matrices, implement and run the exact Eisenstein
rank checks and matrix comparisons, verify the congruence relations
and principal-coordinate maps, match the rank-two characters to the
classification, check the shifts by eight, derive the
weight-two basis, verify the upper-window positivity bound and revise
the manuscript. The authors take full responsibility for the content of the paper.

\bibliographystyle{unsrt}
\bibliography{reference}
\end{document}